%% file: arxiv.tex
\documentclass[11pt]{article}

\usepackage[a4paper,margin=1in]{geometry}
\usepackage{amsmath,amssymb,amsthm,mathtools}
\usepackage{bm}
\usepackage{booktabs}
\usepackage{array}
\newcolumntype{L}[1]{>{\raggedright\arraybackslash}p{#1}}
\usepackage{graphicx}
\usepackage{microtype}
\usepackage{xcolor}
\usepackage{adjustbox}
\usepackage{longtable}
\usepackage{multirow}
\usepackage{rotating}
\usepackage{placeins}
\usepackage{caption}
\usepackage{subcaption}
\usepackage[round,authoryear]{natbib}
\usepackage{bibunits}
\defaultbibliographystyle{abbrvnat}
\makeatletter
\def\citation#1{\@for\appcite@key:=#1\do{\global\@namedef{appcite@main@\appcite@key}{}}}
\AtBeginDocument{%
  \let\citation\@gobble
  \def\bu@@citex[#1][#2]#3{%
    \@startbibunitorrelax
    \leavevmode
    \@for\appcite@key:=#3\do{%
      \edef\appcite@key{\expandafter\@firstofone\appcite@key\@empty}%
      \@ifundefined{appcite@main@\appcite@key}
        {\if@filesw\immediate\write\@bibunitaux{\string\citation{\appcite@key}}\fi}{}}%
    \begingroup\@fileswfalse\std@@citex[#1][#2]{#3}\endgroup
  }%
}
\makeatother
\usepackage[hidelinks]{hyperref}
\usepackage[capitalise,noabbrev]{cleveref}

\newtheorem{theorem}{Theorem}
\newtheorem{proposition}{Proposition}
\newtheorem{lemma}{Lemma}
\newtheorem{definition}{Definition}

\newcommand{\blind}{1}
\newcommand{\E}{\mathbb{E}}
\newcommand{\KL}{\mathrm{KL}}

\DeclareMathOperator{\Cov}{Cov}
\DeclareMathOperator{\Var}{Var}
\DeclareMathOperator{\arsinh}{arsinh}
\DeclareMathOperator{\diag}{diag}

\title{Neural Vecchia Processes}
\author{Fabio Sigrist}
\date{\today}

\begin{document}
\maketitle

\input{abstract}

\input{main_text}

\section*{Acknowledgments}
I am grateful to Torsten Hothorn for repeatedly encouraging me over the years to free myself of kernels. I tried.
And I would like to thank Simon Broda for asking the right questions at the right time.

\bibliographystyle{abbrvnat}
\bibliography{references}

\clearpage
\appendix
\crefalias{section}{appendix}
\crefalias{subsection}{subappendix}
\counterwithin*{table}{section}
\counterwithin*{figure}{section}
\renewcommand{\thetable}{\thesection.\arabic{table}}
\renewcommand{\thefigure}{\thesection.\arabic{figure}}
\begin{bibunit}
\section*{Appendix}
\input{appendix}
\FloatBarrier
\renewcommand{\refname}{Appendix references}
\putbib[references]
\end{bibunit}

\end{document}

%% file: abstract.tex
\begin{abstract}
Learning non-Gaussian and nonstationary stochastic processes from a single realization is challenging because the dependence structure and distributional shapes must be estimated from the same dependent observations. We introduce neural Vecchia processes (NVPs), a class of scalable models that represent joint densities as products of local univariate conditional densities parameterized by a neural network. For data-efficient learning, we develop residual NVP models that use a Gaussian process as an inductive bias. We derive a decomposition of the expected log score and asymptotic bounds that identify where predictive information is lost through local conditioning, restrictions of the conditional distribution family, and estimation. In addition, we show that maximum likelihood estimation from a single realization is consistent under infill asymptotics for a class of NVP models, and we establish a finite-sample bound on its error. In experiments with simulated and real-world data, NVPs improve on existing baselines in most settings. Residual NVP models require substantially less data than kernel-free NVP models, which catch up as the number of observations grows.
\end{abstract}

%% file: main_text.tex
\section{Introduction}
\label{sec:intro}

Learning the joint distribution of a non-Gaussian and nonstationary stochastic process from a single realization is challenging. Unlike density estimation from repeated independent realizations, the dependence structure and the distributional shapes must be inferred from the same dependent observations. Gaussian processes (GPs) are widely used for probabilistic modeling in this setting \citep{rasmussen2006}. However, many data are non-Gaussian, possibly in ways that GPs cannot represent well.

One way to construct a scalable joint model is to factorize its density into univariate conditional densities and restrict the conditioning sets to nearest neighbors. For GPs, this is the principle of Vecchia approximations \citep{vecchia1988}. These approximations provide a favorable accuracy--runtime trade-off for spatial data \citep{rambelli2026}. In this article, we use such a local factorization and parameterize the conditional densities by a single neural network. We show how such a construction defines valid stochastic processes, which we call neural Vecchia processes (NVPs), and we investigate how NVPs can learn from one realization. A flexible model must learn how the neighbors affect the entire conditional distribution. For some data sets, the conditional mean and variance of a GP given the neighbors, called the kriging mean and variance, can already summarize much of the local dependence. However, they cannot describe non-Gaussian conditional shapes or conditional variances that change with the neighboring responses. The question is how much Gaussian structure should be retained and where additional flexibility should enter: in the information that the model uses about the neighbors, in the conditional mean and variance, or in the shape of the conditional distribution.

Our contributions are the following. We develop residual NVP models that use a Gaussian Vecchia approximation as an inductive bias, and neural networks make bounded corrections to its kriging mean and standard deviation and allow flexible distributional shapes. We show that the bounds control the second moments of the joint distribution relative to those of this Gaussian base model. We further introduce kernel-free NVP models that learn conditional distributions from the neighbors without a covariance function. In addition, we derive a decomposition of the expected log score gap to an oracle full-information predictor. It separates information outside the neighborhood, the approximation gap of the conditional distribution family, and the excess loss of the fitted model. We further establish a finite-sample bound on the error of maximum likelihood estimation from a single realization, which holds also if the data-generating process is not a neural Vecchia process. Finally, we derive asymptotic bounds under infill that show which of the three terms vanish, and we show that, for a class of NVP models, maximum likelihood estimation from a single realization is consistent in this setting.

In experiments with simulated and real-world data sets, we find that neural Vecchia processes improve on GP and other baselines in most settings. Residual NVP models need substantially fewer observations than kernel-free NVP models, even when the data-generating process is not a GP. The kernel-free NVP models catch up as the number of observations grows and are more accurate on some real-world data sets than residual NVP models. With several independent realizations on common locations, however, models with location-specific components can be better on real-world data.

\subsection{Relation to existing work}
\label{sec:related}

Vecchia approximations \citep{vecchia1988} have been studied extensively, including nearest-neighbor GPs, prediction, and extensions to higher-dimensional inputs \citep{datta2016,katzfuss2021,katzfuss2020pred,katzfuss2022scaled,gyger2026vif}. Triangular transport maps also express joint densities through conditional transformations. On Vecchia graphs, \citet{katzfuss2024} place GP priors on the nonlinear components of a transport map and learn them from replicated fields. ShrinkTM \citep{chakraborty2026} shrinks these components toward the Vecchia conditionals of a GP. However, their GP map
components are specific to the locations and share only their hyperparameters,
so that one realization provides one observation per component. Our residual NVP
models instead parameterize the corrections at all locations by one network, so
that it can be learned from a single realization. For prediction at new
locations, the transport maps can therefore use only the prior of the map
components, whereas our models use the learned network. Moreover, the
conditional distributions of our models can have neighbor-dependent skewness and
multimodality, whereas the posterior predictive conditionals of both transport
maps are Student-$t$ distributions.

\citet{cao2026} learn the kriging weights and conditional variances of Gaussian conditionals using permutation-preserving set networks over neighbor locations, \citet{fu2026} propose nearest-neighbor non-Gaussian processes (NNnGP) with nonlinear conditionals, and \citet{zheng2023} construct conditional mixtures of transition kernels from individual neighbors (NNMP). Other non-Gaussian process models include transformed Gaussian fields and fields defined by stochastic partial differential equations (SPDEs) with non-Gaussian noise \citep{wallin2015}. Our NVP construction is also related to autoregressive normalizing flows \citep{papamakarios2021}, but the local factorization used in NVPs alone does not address how flexible conditional distributions can be learned from one dependent realization. Furthermore, \citet{wiemann2026} use flow conditionals with a shared neural conditioner on nearest-neighbor structures as a variational family for a latent-field posterior, whereas in our setting, the conditional model describes the observations themselves.

\section{Neural Vecchia processes}
\label{sec:model}

\subsection{Notation and definition}
\label{sec:triangular}
We observe a realization of a real-valued random field $\{Y(s):s\in\mathcal D\}$ on a domain $\mathcal D\subset\mathbb R^d$ at locations $s_1,\ldots,s_n\in\mathcal D$, and we denote the responses by $y=(y_1,\ldots,y_n)^T\in\mathbb R^n$, $y_i=Y(s_i)$. The locations can be spatial coordinates or other input variables. If additional covariates are available, let $x_i\in\mathbb R^{d_x}$ denote those of observation $i$, and set $d_x=0$ otherwise. We treat the locations and potential additional covariates as fixed and suppress them in the notation of densities. Let the locations be ordered as $1,\ldots,n$, and let $N(i)\subseteq\{1,\ldots,i-1\}$ with $|N(i)|=\min(m,i-1)$ be the conditioning set of location $i$, where $m$ is the number of neighbors. Unless stated otherwise, $N(i)$ are the $\min(m,i-1)$ nearest predecessors of $s_i$ in the ordering. Unlike the locations, the additional covariates $x_i$ do not determine the conditioning sets $N(i)$, but the conditional distributions can depend on them. The chain rule expresses the joint density as a product of
conditional densities given all preceding observations. Restricting
the conditioning to the nearest predecessors gives the local
factorization
\begin{equation}
\label{eq:joint}
p(y)\approx\prod_{i=1}^n p\big(y_i\mid y_{N(i)}\big).
\end{equation}

A neural Vecchia process (NVP) parameterizes all $n$ conditional distributions by one neural network as defined in the following. We write the conditioning set for target location $i$ as
\[
\mathcal C_i=\{(s_j-s_i,\,y_j,\,x_j):j\in N(i)\}\in\mathcal S_m,\quad \mathcal S_m=\textstyle\bigcup_{k=0}^m(\mathbb R^d\times\mathbb R\times\mathbb R^{d_x})^k,
\]
i.e., $\mathcal C_i$ is a set of at most $m$ elements, each consisting of an offset $s_j-s_i$, a response $y_j$, and potential additional covariates $x_j$. A conditioner $h_\eta(\cdot,\cdot,\cdot)$, which is invariant to permutations of its third argument, maps the target location $s_i$, potential additional covariates $x_i$, and its conditioning set to a parameter vector $h_i\in\mathbb R^{d_h}$:
\[
h_i=h_\eta(s_i,x_i,\mathcal C_i),\quad h_\eta:\mathbb R^d\times\mathbb R^{d_x}\times\mathcal S_m\to\mathbb R^{d_h}.
\]
Since $s_j=s_i+(s_j-s_i)$, the conditioner can depend on the absolute locations of the target and of its neighbors. An innovation map $T_\eta(\cdot,\cdot)$ then maps a standard normal innovation and $h_i$ to the response $y_i$:
\begin{equation}
\label{eq:flow}
y_i=T_\eta(z_i;h_i),\quad T_\eta:\mathbb R\times\mathbb R^{d_h}\to\mathbb R,\quad z_1,\ldots,z_n\stackrel{\mathrm{iid}}{\sim}\mathcal N(0,1),\quad h_i=h_\eta(s_i,x_i,\mathcal C_i).
\end{equation}
The conditional distribution of $y_i$ given $\mathcal C_i$ is thus the distribution of $T_\eta(Z;h_i)$ with $Z\sim\mathcal N(0,1)$, and $h_i$ contains its $d_h$ parameters.

We assume that $h_\eta$ and $T_\eta$ are measurable and that, for every $h\in\mathbb R^{d_h}$, $z\mapsto T_\eta(z;h)$ is a continuously differentiable bijection of $\mathbb R$ with a positive derivative. Hence, the conditional distribution of $T_\eta(Z;h)$ with $h=h_\eta(s,x,\mathcal C)$ has the density $q_\eta(y\mid\mathcal C)=\varphi(z)/\partial_zT_\eta(z;h)$ with $z=T_\eta^{-1}(y;h)$, where $\varphi$ denotes the standard normal density. In particular, $y_i$ has the conditional density $q_\eta(y_i\mid\mathcal C_i)$, and $\prod_{i=1}^nq_\eta(y_i\mid\mathcal C_i)$ is a probability density on $\mathbb R^n$. The conditioner $h_\eta$ is parameterized by a neural network, whereas the innovation map $T_\eta$ is a fixed parametric family of increasing functions of $z$. The vector $\eta\in\mathbb R^P$ contains all parameters of $h_\eta$ and $T_\eta$ such as network weights of $h_\eta$ and global parameters of $T_\eta$.

This joint density concerns the values at a given, ordered set of locations. As for Gaussian Vecchia approximations, the densities on different sets of locations or for different orderings are, in general, not marginals of each other. Following the construction of nearest-neighbor GPs \citep{datta2016}, an NVP model nevertheless defines a valid stochastic process on $\mathcal D$ once a reference set of locations is fixed.

\begin{definition}[Neural Vecchia process]
\label{def:process}
Let $S=(s_1,\ldots,s_n)$ be an ordered reference set of distinct locations in $\mathcal D$ with conditioning sets $N(i)\subseteq\{1,\ldots,i-1\}$. For a location $s\in\mathcal D\setminus S$, let $N(s)\subseteq\{1,\ldots,n\}$ contain the indices of the $m$ nearest reference locations of $s$ (ties broken by a fixed rule), and let $\mathcal C(s)=\{(s_j-s,\,y_j):j\in N(s)\}$. A neural Vecchia process $\{Y(s):s\in\mathcal D\}$ is a random field with the following two properties: (i) the values $Y_S=(Y(s_1),\ldots,Y(s_n))^T$ at the reference locations have the density $\prod_{i=1}^nq_\eta(y_i\mid\mathcal C_i)$; (ii) given $Y_S=y_S$, the values at locations outside $S$ are conditionally independent, and $Y(s)$ has the density $q_\eta(\cdot\mid\mathcal C(s))$.
\end{definition}

\begin{proposition}[Neural Vecchia processes are stochastic processes]
\label{prop:process}
For every ordered reference set $S$ of distinct locations in $\mathcal D$ with conditioning sets $N(i)\subseteq\{1,\ldots,i-1\}$, there exists a stochastic process $\{Y(s):s\in\mathcal D\}$ that satisfies (i) and (ii) of \cref{def:process}. Its finite-dimensional distributions have the densities \eqref{eq:fidi} in \cref{app:proofs}.
\end{proposition}

A proof of \cref{prop:process} can be found in \cref{app:proofs}. We state this for data without additional covariates ($d_x=0$). If $d_x>0$, \cref{def:process,prop:process} apply to distinct pairs $(s,x)\in\mathcal D\times\mathbb R^{d_x}$ in place of distinct locations, so that several observations can share a location. In this article, the reference set consists of the observed training locations, $S=O$, except for joint prediction (\cref{sec:prediction}). The fact that the product of the conditional densities is a valid joint density does not control the second moments of the responses: if the conditional scale can grow with the conditioning responses, the second moments can grow along the ordering, e.g., geometrically, or even be infinite. \Cref{sec:kernelfree,sec:semiparametric} give conditions under which they are bounded.

Flexibility can be introduced at three places: (i) in the information about the neighbors that the conditioner $h_\eta$ uses, i.e., in the number of neighbors $m$ and in whether $h_\eta$ depends on the conditioning set $\mathcal C_i$ only through a summary, such as the kriging mean and standard deviation, or on all its elements; (ii) in the function by which $h_\eta$ maps this information and the potential additional covariates $x_i$ to the parameters $h$ of $T_\eta$; and (iii) in the innovation map $T_\eta$, which determines the family of the conditional distributions. A Gaussian Vecchia approximation is the special case with an affine innovation map, $T_\eta(z;h_i)=M_i+S_iz$, where $M_i$ and $S_i$ are the kriging mean and standard deviation. The kriging mean is affine in the neighboring responses, and the kriging standard deviation depends on the locations but not on the responses. If $M_i$ or $S_i$ depends on the neighboring responses in another way, the joint distribution is non-Gaussian even though every conditional distribution is Gaussian (\cref{prop:affine} in \cref{app:proofs}).

Non-Gaussian conditional shapes require a non-affine innovation map. We use innovation maps of the form
\begin{equation}
\label{eq:family}
T_\eta(z;h)=M+S\,u_\theta(z),\quad h=(M,\log S,\theta)\in\mathbb R^{2+d_\theta},
\end{equation}
where the shape transformation $u_\theta:\mathbb R\to\mathbb R$, $\theta\in\mathbb R^{d_\theta}$, is a strictly increasing function that is standardized, $\E\{u_\theta(Z)\}=0$ and $\Var\{u_\theta(Z)\}=1$ for $Z\sim\mathcal N(0,1)$, so that $M\in\mathbb R$ and $S>0$ are the conditional mean and standard deviation. Every choice of $u_\theta$ defines a family of conditional distributions. The Gaussian family uses $u(z)=z$, and the normal mixture family $u(z)=F^{-1}(\Phi(z))$, where $F$ is the distribution function of a standardized mixture of $K$ normal distributions ($d_\theta=3K$) and $\Phi$ the standard normal one. \Cref{app:families} gives their parameterizations.

\subsection{Kernel-free NVP models}
\label{sec:kernelfree}
We call an NVP model kernel-free if its conditioner $h_\eta$ is a neural network whose definition involves no covariance function. In our main kernel-free model (NVP-kernel-free), the conditioner is a transformer network that maps the conditioning set $\mathcal C_i$ and potential additional covariates $x_i$ to $h_i=(M_i,\log S_i,\theta_i)$, and the innovation map $T_\eta$ uses the normal mixture family. The network receives for every neighbor $j$ its offset $s_j-s_i$, its distance $\|s_j-s_i\|$ and log distance $\log(\|s_j-s_i\|+10^{-3}\delta_0)$, its response $y_j$, and, where available, its additional covariates $x_j$. Here, $\delta_0$ is the median nearest-neighbor distance of the training locations, and the constant $10^{-3}\delta_0$ keeps the log distance finite at repeated inputs, where the distance is zero. A multilayer perceptron embeds these features, two self-attention layers \citep{vaswani2017} let the embeddings of the neighbors interact, and an attention pooling with a learned query reduces them to one vector, from which a multilayer perceptron computes $h_i$, with $x_i$ as further inputs. \Cref{app:kernelfree-models} defines the network precisely. \Cref{app:transformer} compares this model with two simpler variants: one replaces the transformer with a Deep Sets conditioner \citep{zaheer2017}, which averages separate embeddings of the neighbors, and the other replaces the normal mixture family with the Gaussian family. As an extension, the nearest neighbors and the conditioning sets $\mathcal C_i$ can be computed from scaled inputs $\mathrm{diag}(a)s$, where $a\in(0,\infty)^d$ is learned together with the network.

The second moments of the responses, which can, in general, grow along the ordering (\cref{sec:triangular}), are bounded for the NVP-kernel-free model (\cref{prop:kernelfree} in \cref{app:proofs}). Its network models the conditional distribution of the standardized response $(y_i-\mu_y)/\sigma_y$, where $\mu_y$ and $\sigma_y$ are the mean and the standard deviation of the training responses. Since the attention pooling averages linear maps of layer-normalized embeddings and the log standard deviation is clipped (\cref{app:kernelfree-models}), $|M_i-\mu_y|\le c\,\sigma_y$ with a constant $c$ that depends on the weights but not on the responses, and $e^{-8}\sigma_y\le S_i\le e^{4}\sigma_y$. This bound also has a downside: the conditional mean stays within $\mu_y\pm c\,\sigma_y$ even for neighboring responses far outside the range of the training responses.

\subsection{Residual NVP models}
\label{sec:semiparametric}

Residual NVP models use a Gaussian Vecchia approximation as a base model, which serves as an inductive bias. Neural networks learn corrections to its
conditional distribution rather than learning the entire
conditional distribution. Let $M_i^0\in\mathbb R$ and $S_i^0>0$ denote the kriging mean and standard deviation of $y_i$ given $y_{N(i)}$ under the GP of the base model:
\begin{equation}
\label{eq:backbone}
M_i^0=\mu_i+\sum_{j\in N(i)}A_{ij}(y_j-\mu_j),\quad (S_i^0)^2=k_{ii}-k_{i,N(i)}K_{N(i)}^{-1}k_{N(i),i},
\end{equation}
where $A_{i,N(i)}=k_{i,N(i)}K_{N(i)}^{-1}\in\mathbb R^{1\times|N(i)|}$ are the kriging weights, $k_{i,N(i)}\in\mathbb R^{1\times|N(i)|}$ contains the covariances of the GP between location $i$ and its neighbors $N(i)$, $K_{N(i)}\in\mathbb R^{|N(i)|\times|N(i)|}$ is the covariance of the neighbors and $k_{ii}$ the variance at location $i$, both including a nugget, and $\mu_i=\beta_0+x_i^T\beta$, $\beta_0\in\mathbb R$, $\beta\in\mathbb R^{d_x}$, is a linear regression term if there are additional covariates. A residual NVP model keeps the base model and adds the following corrections:
\begin{equation}
\label{eq:semiparametric}
\begin{gathered}
y_i=M_i+S_iu_i,\quad u_i=u_{\theta_i}(z_i),\quad M_i=M_i^0+\lambda S_i^0d_i,\quad S_i=S_i^0r_i,\\
r_i=\exp\{b_S\tanh(g_i/b_S)\},\quad d_i=b_M\tanh(e_i/b_M),\quad (e_i,g_i,\theta_i)=f_\eta(\xi_i),
\end{gathered}
\end{equation}
where $f_\eta:\mathbb R^{d_\xi}\to\mathbb R^{2+d_\theta}$ is a multilayer perceptron that maps an input vector $\xi_i\in\mathbb R^{d_\xi}$, defined below, to a mean output $e_i\in\mathbb R$, a scale output $g_i\in\mathbb R$, and the shape parameters $\theta_i\in\mathbb R^{d_\theta}$ of a family \eqref{eq:family}. The indicator $\lambda\in\{0,1\}$ switches the mean correction off or on. The scale multiplier $r_i>0$ and the mean departure $d_i\in(-b_M,b_M)$ are bounded transformations of the network outputs. In the notation of \eqref{eq:flow}, the conditioner $h_\eta$ of a residual NVP model first computes the kriging mean $M_i^0$ and standard deviation $S_i^0$ from $s_i$, $x_i$, and $\mathcal C_i$ by \eqref{eq:backbone}. It then forms the input $\xi_i$, e.g., \eqref{eq:mixture-input}, and combines the network outputs $f_\eta(\xi_i)$ with $(M_i^0,S_i^0)$ by \eqref{eq:semiparametric} to $h_i=(M_i,\log S_i,\theta_i)$.

The network $f_\eta$ corrects the distribution of the standardized kriging residual $(y_i-M_i^0)/S_i^0=\lambda d_i+r_iu_i$, which is standard normal under the base model. Since the corrections of the mean and standard deviation are proportional to $S_i^0$, they are small where the kriging distribution is narrow, e.g., where the neighbors are close to the target location, and can be larger where it is wide. The network therefore need not learn how $S_i^0$ varies between locations. The scaled hyperbolic tangents bound the corrections, $r_i\in[e^{-b_S},e^{b_S}]$ and $|M_i-M_i^0|<b_MS_i^0$ with $b_S,b_M>0$. We use $b_M=1$ and $b_S=2$. These bounds control the second moments relative to those of the base model (\cref{prop:bounded} below). Other values of $b_M$, larger values of $b_S$, or no bounds yield similar accuracy in our experiments (\cref{app:robustness}). However, without a bound on the scale correction, fields simulated from fitted models can diverge (\cref{app:recursive}).

The input vector $\xi_i\in\mathbb R^{d_\xi}$ determines what a correction can see. Our main residual NVP model (NVP-mixture) combines the base-model summary with a Deep Sets network over all neighbors. Its input is
\begin{equation}
\label{eq:mixture-input}
\begin{aligned}
\xi_i&=\big(M_i^0,\,\log S_i^0,\,\omega_i,\,x_i\big),\quad \omega_i=\frac1{|N(i)|}\sum_{j\in N(i)}\phi_\eta(v_{ij}),\\
v_{ij}&=\Big(s_j-s_i,\,\|s_j-s_i\|,\,\log(\|s_j-s_i\|+10^{-3}\delta_0),\,(y_j-M_i^0)/S_i^0,\,|A_{ij}|,\,x_j\Big),
\end{aligned}
\end{equation}
where $\delta_0$ is defined in \cref{sec:kernelfree} and $\phi_\eta:\mathbb R^{d+4+d_x}\to\mathbb R^H$ is a multilayer perceptron whose output dimension $H$ is the width of the networks. The NVP-mixture model uses the mean correction ($\lambda=1$) and the normal mixture family and thus corrects the mean, the scale, and the shape of the kriging distribution. Where available, the additional covariates $x$ act linearly on the mean of the base model and nonlinearly on the conditional mean, scale, and shape. 

\Cref{app:models} defines further residual NVP models, which differ from the NVP-mixture model in the set network, the input, or the innovation family. For instance, the NVP-mixture-T model replaces the Deep Sets network with the transformer network described in \cref{sec:kernelfree} over the same features $v_{ij}$. In our experiments, NVP-mixture-T is practically as good as NVP-mixture on the simulated processes and better on several of the larger real-world data sets, at a higher computational cost (\cref{sec:exp-real,app:transformer}). We therefore use NVP-mixture as the default residual NVP model and NVP-mixture-T as an alternative for large data sets.

The following proposition quantifies how the bounded corrections in \eqref{eq:semiparametric} control the second moments of residual NVP models.

\begin{proposition}[Second moments of residual NVP models]
\label{prop:bounded}
Consider a residual NVP model \eqref{eq:semiparametric} with inputs $\xi_i$ that are arbitrary measurable functions of the predecessors $y_1,\ldots,y_{i-1}$. Let $A\in\mathbb R^{n\times n}$ be the strictly lower triangular matrix with $A_{ij}$ at the positions $(i,j)$ with $j\in N(i)$ and zeros elsewhere, $L=I-A$, $D_0=\diag((S_1^0)^2,\ldots,(S_n^0)^2)$, and $\Sigma_0=L^{-1}D_0L^{-T}$ the covariance matrix of the Gaussian base model.
\begin{enumerate}
\item[(a)] Without a mean correction ($\lambda=0$),
\[
\E(y)=\mu,\quad \Cov(y)=L^{-1}\diag\big((S_i^0)^2\,\E(r_i^2)\big)L^{-T},\quad e^{-2b_S}\,\Sigma_0\preceq\Cov(y)\preceq e^{2b_S}\,\Sigma_0,
\]
where $(S_i^0)^2\,\E(r_i^2)=\E\{\Var(y_i\mid y_1,\ldots,y_{i-1})\}$ and $\preceq$ denotes the Loewner order, i.e., $B\preceq C$ if $C-B$ is positive semidefinite.
\item[(b)] With the bounded mean correction ($\lambda=1$), for every location $i$,
\[
\E\big\{(y_i-M_i^0)^2\mid y_1,\ldots,y_{i-1}\big\}\le(b_M^2+e^{2b_S})(S_i^0)^2,\quad \E\big\{(y-\mu)^T\Sigma_0^{-1}(y-\mu)\big\}\le(b_M^2+e^{2b_S})\,n,
\]
whereas $\E\{(y-\mu)^T\Sigma_0^{-1}(y-\mu)\}=n$ for the Gaussian base model.
\end{enumerate}
\end{proposition}

A proof of \cref{prop:bounded} can be found in \cref{app:proofs}. Part (a) applies to all residual NVP models without a mean correction, whatever their inputs and network, e.g., to the NVP-scale model of \cref{app:models}, which corrects only the scale of the kriging distribution. For these models, the covariance matrix of the joint distribution is bounded from below and above by $e^{-2b_S}$ and $e^{2b_S}$ times that of the Gaussian base model. Part (b), which applies to the NVP-mixture model, is weaker: a mean correction shifts the mean and couples the kriging residuals $y_i-M_i^0$ of different locations, so that the covariance matrix need not be bounded by a multiple of $\Sigma_0$ that does not depend on $n$.

\subsection{Estimation}
\label{sec:estimation}

NVP models are estimated by maximizing the log-likelihood $\sum_{i=1}^n\log q_\eta(y_i\mid\mathcal C_i)$ of the training data. The parameters of the base model of a residual NVP model are estimated jointly with the networks, starting from a fit of the base model alone (\cref{app:base-models}). For inputs other than spatial coordinates, the base model has one range parameter per input, and the kernel-free models learn one scale parameter per input (\cref{sec:kernelfree}). The conditioning sets of these models, the nearest neighbors in the scaled inputs, are recomputed with the estimated scales: for the residual NVP models in one training run after the epochs $1,2,4,8,\ldots$, and for the kernel-free models between three consecutive training rounds (\cref{app:kernelfree-models,app:base-models}; \cref{app:scalerounds} compares alternatives). In our experiments, we use the AdamW optimizer with mini-batches of factors $q_\eta(y_i\mid\mathcal C_i)$ and early stopping based on the validation log score. The output layers of all networks are initialized with small random weights and zero biases, so that a residual NVP model starts close to its fitted base model (\cref{app:networks}). The networks receive the locations divided by the median nearest-neighbor distance $\delta_0$ of the training locations, and the responses and potential additional covariates are standardized with the training means and standard deviations. All multilayer perceptrons have two hidden layers of width $H=32$ (\cref{app:models}), and all NVP models are trained with the same settings and optimization budget (\cref{app:density}). The results change little under most variations of the optimization settings, the network architecture, and the initialization, also when the learning rate and the network width are chosen per fit on validation data (\cref{app:robustness,app:init,app:hpo}).

\subsection{Prediction}
\label{sec:prediction}

For a new location $i$, we use the learned conditional distribution given the $m$ nearest observed locations $N(i)\subset O$ and call this one-step prediction. By \cref{prop:process}, it gives the exact predictive distribution of the neural Vecchia process with the observed locations as reference set.
For this process, unobserved values are conditionally independent given the observed values, and their joint predictive distribution is the product of the one-step predictive distributions. However, an NVP model also yields a joint predictive distribution with dependence: that of the neural Vecchia process whose reference set contains the new locations after the observed ones (\cref{def:process}), in which every unobserved value conditions on its $m$ nearest predecessors. Hence, the joint predictive density can be evaluated exactly, and exact joint draws are obtained by drawing the unobserved values one after another. Since the observed locations come first, this process has the same distribution at the observed locations as the model that was fitted to the observed values.

\subsection{Computational complexity}
\label{sec:complexity}

Fitting an NVP model costs $O(n)$ operations and memory for fixed $m$ and network width $H$ and a bounded number of epochs, i.e., of passes over the $n$ factors of the log-likelihood. In addition, the neighbor search costs $O(mn\log n)$ operations in expectation with a $k$-d tree for a random ordering and fixed $d$. One-step prediction at $n_p$ new locations costs $O(n_p)$ operations plus $O(mn_p\log n)$ operations for the neighbor search. \Cref{app:density} gives the costs of one epoch and of joint prediction, and \cref{sec:exp-cost} reports fit times.

\section{Information loss, estimation error, and consistency}
\label{sec:decomposition}

A fitted model whose predictions condition on the $m$ nearest observations (\cref{sec:prediction}) can be less accurate than the best possible predictor because of local conditioning, the restriction to a family of conditional distributions, and estimation. To separate their contributions, we decompose the difference between the expected log scores of these two predictors, similar to decompositions of proper scores in forecast verification \citep{brocker2009,allen2023}. \Cref{sec:information} presents this decomposition, whose terms we compute numerically for known data-generating processes in \cref{sec:exp-gap}. \Cref{sec:single-realization} uses it to bound the error of maximum likelihood estimation from a single realization, and \cref{sec:infill} gives asymptotic bounds and a consistency result.

\subsection{Decomposition of the expected log score}
\label{sec:information}

Consider a test location $i$, a set of observed locations $O$, and a conditioning set $N=N(i)\subset O$ of the $m$ nearest observed locations of $i$. The full-information predictor $p(y_i\mid y_O)$ is the conditional distribution of the data-generating process given all observed values. It is the best possible predictive distribution in terms of the expected log score. The local predictor $p(y_i\mid y_N)$ is the conditional distribution given the $m$ nearest values only, i.e., the best predictor that uses $y_N$ alone. Moreover, for a family $\mathcal F$ of univariate distributions, the pointwise family oracle $q^\star_{\mathcal F}(\cdot\mid y_N)=\arg\min_{q\in\mathcal F}\KL(p(\cdot\mid y_N)\,\|\,q)$, where $\KL$ denotes the Kullback--Leibler divergence, is the best member of the family for every value of $y_N$ separately. We denote by $q(\cdot\mid y_N)$ a predictor that is a density for every $y_N$, for instance, a fitted NVP model. \Cref{prop:decomposition} splits the difference between the expected log scores of $q$ and of the full-information predictor into the losses between these predictors.

\begin{proposition}[Decomposition of the expected log score]
\label{prop:decomposition}
Assume that all conditional distributions have densities, that all expected log scores are finite, and that the pointwise family oracle $q^\star_{\mathcal F}(\cdot\mid y_N)$ exists and is measurable in $y_N$, and let the locations be fixed. All expectations are taken with respect to the joint distribution of \(Y_i\) and \(Y_O\) under the data-generating process.

(a) Let $q(\cdot\mid y_N)$ be a fixed predictor, i.e., a predictor that does not depend on the field that is predicted, for instance, because it is fitted on other, independent fields. Then
\begin{equation}
\label{eq:decomposition}
\E\Big[\log\frac{p(Y_i\mid Y_O)}{q(Y_i\mid Y_N)}\Big]
=\underbrace{I(Y_i;Y_{O\setminus N}\mid Y_N)}_{\text{locality gap}}
+\underbrace{\E[\KL(p(\cdot\mid Y_N)\,\|\,q(\cdot\mid Y_N))]}_{\text{model gap}},
\end{equation}
where $I(A;B\mid C)=\E[\log\{p(A\mid B,C)/p(A\mid C)\}]$ denotes conditional mutual information, and both terms are non-negative. For $q\in\mathcal F$, the model gap splits further into the family approximation gap and the excess loss relative to the pointwise family oracle,
\[
\E\big[\KL\big(p\,\|\,q\big)\big]=\underbrace{\E\big[\KL\big(p\,\|\,q^\star_{\mathcal F}\big)\big]}_{\text{family approx. gap}}+\underbrace{\E\big[-\log q(Y_i\mid Y_N)\big]-\E\big[-\log q^\star_{\mathcal F}(Y_i\mid Y_N)\big]}_{\text{excess loss}},
\]
where both terms are non-negative.

(b) Let $q(\cdot\mid y_N,\hat\eta)$ be fitted on the field that is predicted, i.e., its parameters $\hat\eta$ are a measurable function of $y_O$, but not of $y_i$, and possibly of randomness of the fitting algorithm that is independent of the data. Then \eqref{eq:decomposition} holds with the model gap replaced by $\Delta=\E[\log p(Y_i\mid Y_N)-\log q(Y_i\mid Y_N,\hat\eta)]$, and
\begin{equation}
\label{eq:same-field}
\Delta=-I(Y_i;\hat\eta\mid Y_N)+\E\big[\KL\big(p(\cdot\mid Y_N,\hat\eta)\,\big\|\,q(\cdot\mid Y_N,\hat\eta)\big)\big],
\end{equation}
where $p(\cdot\mid y_N,\hat\eta)$ denotes the conditional distribution of $Y_i$ given $Y_N=y_N$ and the value of $\hat\eta$. The second term is non-negative, and the first satisfies $I(Y_i;\hat\eta\mid Y_N)\le I(Y_i;Y_{O\setminus N}\mid Y_N)$, whereas $\Delta$ itself can be negative, since $\hat\eta$ carries information about $Y_i$ from observations outside $N$. For $q(\cdot\mid y_N,\hat\eta)\in\mathcal F$, $\Delta$ splits as in (a) into the family approximation gap and the excess loss $\E[-\log q(Y_i\mid Y_N,\hat\eta)]-\E[-\log q^\star_{\mathcal F}(Y_i\mid Y_N)]$, which can also be negative.
\end{proposition}

A proof of \cref{prop:decomposition} can be found in \cref{app:proofs}. In most of our experiments, a model is fitted on the field that is predicted, so that part (b) applies. The excess loss is then due to estimation from finite data and to restrictions of the model class within the family, e.g., by the inputs and the architecture of the conditioner.

\subsection{Maximum likelihood estimation from a single realization}
\label{sec:single-realization}

The decomposition of \cref{prop:decomposition} also shows what maximum likelihood estimation approximates if the data-generating process is not a neural Vecchia process. Let $p$ denote the density of the responses $Y=(Y_1,\ldots,Y_n)^T$ at the ordered training locations, $Y_{<i}=(Y_1,\ldots,Y_{i-1})^T$ the responses at the predecessors of location $i$, and $q_\eta(y)=\prod_{i=1}^nq_\eta(y_i\mid\mathcal C_i)$ the density of an NVP model with fixed parameters $\eta$. Applying \eqref{eq:decomposition} to every factor of $q_\eta$, with the predecessors $\{1,\ldots,i-1\}$ as observed locations and $q_\eta(\cdot\mid\mathcal C_i)$ as fixed predictor, and summing over $i$ gives
\begin{equation}
\label{eq:joint-kl}
\KL(p\,\|\,q_\eta)=\sum_{i=1}^nI\big(Y_i;Y_{<i}\mid Y_{N(i)}\big)+\sum_{i=1}^n\E\big[\KL\big\{p(\cdot\mid Y_{N(i)})\,\big\|\,q_\eta(\cdot\mid\mathcal C_i)\big\}\big].
\end{equation}
For fixed conditioning sets, the first sum, the locality gaps of the training locations, does not depend on the model. Since $\E\{\log q_\eta(Y)\}=\E\{\log p(Y)\}-\KL(p\,\|\,q_\eta)$, maximizing the expected log-likelihood thus amounts to jointly approximating the conditional distributions \(p(\cdot\mid y_{N(i)})\) by \(q_\eta(\cdot\mid\mathcal C_i)\).

The following bound quantifies the error of maximum likelihood estimation from a single realization (\cref{prop:ml-bound} in \cref{app:proofs} gives the precise statement). Let $\hat\eta$ maximize the log-likelihood over a compact set $\Theta\subseteq[-R,R]^P$ of parameter values, and let $\mathrm H^2(f,g)=1-\int\{f(y)g(y)\}^{1/2}\,\mathrm dy\in[0,1]$ denote the squared Hellinger distance between two densities $f$ and $g$. Under Lipschitz conditions on the conditional densities $q_\eta(\cdot\mid\mathcal C_i)$ in $\eta$ with an average Lipschitz constant $\bar\Lambda$,
\begin{equation}
\label{eq:ml-bound}
\begin{aligned}
\E\Big[\frac1n\sum_{i=1}^n\mathrm H^2\big\{p(\cdot\mid Y_{<i}),\,q_{\hat\eta}(\cdot\mid\mathcal C_i)\big\}\Big]
\le{}&\frac{P\log(1+2Rn)+\bar\Lambda}n+\frac1{2n}\sum_{i=1}^nI\big(Y_i;Y_{<i}\mid Y_{N(i)}\big)\\
&+\frac1{2n}\inf_{\eta\in\Theta}\sum_{i=1}^n\E\big[\KL\big\{p(\cdot\mid Y_{N(i)})\,\big\|\,q_\eta(\cdot\mid\mathcal C_i)\big\}\big].
\end{aligned}
\end{equation}

For this bound, the data-generating process does not need to be Gaussian, stationary, ergodic, or satisfy mixing conditions. The bound has the following implications.
First, the estimation error bound, the first term on the right-hand side of \eqref{eq:ml-bound}, is $O(P\log(n)/n)$ if $R$ and $\bar\Lambda$ are bounded independently of $n$. Since all conditional distributions share the parameters,
it becomes small when the number of training locations
is sufficiently large relative to the model complexity.
Second, provided that the estimation error bound is small,
the other two terms identify two sufficient conditions for
accurately learning the conditional distributions from a single
realization. The average locality gap is small if the $m$ nearest
predecessors carry most of the information that all predecessors
carry about a response. The last term is small if a single
parameter vector jointly approximates the local conditional
distributions well, i.e., if these can be approximated by
a common function of the conditioner's inputs that is parameterized by
the neural network of the model. This condition plays
a role analogous to that of stationarity in GPs, but it is weaker,
since nonstationary processes can also satisfy it.

\subsection{Infill asymptotics}
\label{sec:infill}

The decomposition of \cref{prop:decomposition} holds for given numbers of observations and neighbors. Asymptotics in which the locations become dense in a fixed domain are classical for kriging \citep{stein1999} and have been derived for Gaussian Vecchia approximations with growing conditioning sets \citep{kang2024}. We study the shape of the conditional distributions of non-Gaussian processes instead, for processes that consist of a latent random field and observations that are conditionally independent given this field. Several of the processes in our experiments are of this form (\cref{sec:experiments}). We say that a predictor $q(\cdot\mid y_O)$ belongs to a family $\mathcal F$ of univariate distributions if $q(\cdot\mid y_O)\in\mathcal F$ for every $y_O$, and we call it Gaussian if $\mathcal F$ is the Gaussian family.

\begin{proposition}[Bounds under infill]
\label{prop:infill}
Consider a process that consists of a latent random field $W=\{W(s):s\in\mathcal D\}$, which can be vector-valued, and observations that are conditionally independent given $W$, where $Y(s)$ has the conditional density $p(\cdot\mid W(s))$ with finite entropy and finite variance $v(W(s))=\Var(Y(s)\mid W(s))$. Let $Y(s)$ be the value at a new location $s$, $y_O$ the observed values at other locations, $J_{\mathcal F}(w)=\inf_{q\in\mathcal F}\KL(p(\cdot\mid w)\,\|\,q)$ the approximation gap of a family $\mathcal F$ for $p(\cdot\mid w)$, with $J=J_{\mathcal F}$ for the Gaussian family, and $L^\star=\E[-\log p(Y(s)\mid W(s))]$ the expected log score of the predictor that knows the latent value $W(s)$, i.e., the conditional entropy of $Y(s)$ given $W(s)$, which we call the noise floor. Assume that $L^\star$, $\E[v(W(s))]$, and $\E[\log v(W(s))]$ are finite.
\begin{enumerate}
\item[(a)] Every predictor $q(\cdot\mid y_O)$ satisfies $\E[-\log q(Y(s)\mid Y_O)]\ge L^\star$, and every predictor that belongs to a family $\mathcal F$ satisfies $\E[-\log q(Y(s)\mid Y_O)]\ge L^\star+\E[J_{\mathcal F}(W(s))]$. A Gaussian predictor whose variance depends on $y_O$ only through a statistic $\Upsilon$ satisfies
\[
\E[-\log q(Y(s)\mid Y_O)]\ge L^\star+\E[J(W(s))]+\tfrac12\E\big[\log\E\{v(W(s))\mid \Upsilon\}-\E\{\log v(W(s))\mid \Upsilon\}\big],
\]
where the third term on the right-hand side is non-negative by Jensen's inequality and zero if and only if $v(W(s))$ is almost surely a function of $\Upsilon$.
\item[(b)] Let $W=(W_\mu,W_v)$ consist of two random fields with $p(\cdot\mid W(s))=\mathcal N(W_\mu(s),W_v(s))$, $0<v_-\le W_v(s)\le v_+<\infty$, $\E[\{W_\mu(s)-W_\mu(t)\}^2]\le c_\mu\|s-t\|^{2\alpha_\mu}$, and $\E[\{W_v(s)-W_v(t)\}^2]\le c_v\|s-t\|^{2\alpha_v}$ for all $t\in\mathcal D$ with constants $c_\mu,c_v\ge0$ and $\alpha_\mu,\alpha_v\in(0,1]$. Let the $m$ nearest observed locations $N$ of $s$ lie within distance $r$ of $s$, and let $\widehat W_\mu=m^{-1}\sum_{j\in N}Y_j$ and $\widehat W_v=\min[v_+,\max\{v_-,m^{-1}\sum_{j\in N}(Y_j-\widehat W_\mu)^2\}]$ be the mean and the clipped variance of the observed values $Y_j$ at these locations. Then the Gaussian predictor $q=\mathcal N(\widehat W_\mu,\widehat W_v)$ satisfies
\[
\E\big[-\log q(Y(s)\mid Y_N)\big]-L^\star\le\Big(\frac1{2v_-}+\frac{2v_+}{v_-^2}\Big)c_\mu\,r^{2\alpha_\mu}+\frac{v_+}{2v_-^3}\,c_v\,r^{2\alpha_v}+\Big(\frac{v_+}{2v_-}+\frac{v_+^2}{v_-^2}\Big)\frac1m .
\]
For homoscedastic noise with a known variance, $W_v(s)=\tau^2$, the predictor $q=\mathcal N(\widehat W_\mu,\tau^2)$ satisfies this inequality with the right-hand side $c_\mu\,r^{2\alpha_\mu}/(2\tau^2)+1/(2m)$. In both cases, the right-hand side of this inequality also bounds the expected approximation gap of the Gaussian family for the local predictor $p(\cdot\mid y_N)$. Hence, if $m\to\infty$ and $r\to0$ when the locations become dense, the expected log score of the full-information predictor $p(\cdot\mid y_O)$ converges to $L^\star$.
\end{enumerate}
\end{proposition}

A proof of \cref{prop:infill} can be found in \cref{app:proofs}. In (b), the two fields can depend on each other in any way, for instance, $W_v(s)=v(W_\mu(s))$ with a Lipschitz continuous function $v$. The proposition has the following implications. First, with Gaussian noise, the locality gap of \cref{prop:decomposition} vanishes if $m\to\infty$ and $r\to0$, since the local predictor then approaches the noise floor. Second, the family of conditional distributions that is needed depends on the noise and not on the latent field. With Gaussian noise, a Gaussian predictor can approach the noise floor as $m\to\infty$ and $r\to0$, so that the advantage of non-Gaussian conditional distributions vanishes even if the latent field is far from Gaussian. For a fixed number of neighbors, however, the local predictor $p(\cdot\mid y_N)$ need not become Gaussian, even with homoscedastic Gaussian noise, although the noise makes it closer to Gaussian than the conditional distribution of the latent value $W_\mu(s)$ given $y_N$ (\cref{app:proofs} gives a bound). With non-Gaussian noise, every predictor that belongs to a family $\mathcal F$, in particular every Gaussian predictor, remains at least $\E[J_{\mathcal F}(W(s))]$ above the noise floor. Third, with heteroscedastic Gaussian noise, the variance of a Gaussian predictor must depend on the responses. Such predictors, e.g., a Gaussian kernel-free model, can approach the noise floor, whereas a Gaussian predictor whose variance does not depend on the responses (constant $\Upsilon$) remains at least the positive amount $\frac12[\log\E\{v(W(s))\}-\E\{\log v(W(s))\}]$ above it. The latter holds for a Gaussian Vecchia approximation with fixed covariance parameters. With estimated parameters, the bound in (a) holds with the estimates as $\Upsilon$.

The following theorem shows how close models that are fitted to a single realization by maximum likelihood come to the noise floor, also for non-Gaussian noise. Consider the process of \cref{prop:infill}(b) with a general noise distribution,
\begin{equation}
\label{eq:location-scale}
Y(s)=W_\mu(s)+W_v(s)^{1/2}\,\varepsilon(s),
\end{equation}
where the noise variables $\varepsilon(s)$ at different locations are independent of each other and of $W$ and have a common density $p_\varepsilon$ with mean zero, variance one, finite entropy, and $\E\{|\varepsilon(s)|^\gamma\}<\infty$ for a $\gamma>2$. Through their variances $W_v(s)$, the noise terms $W_v(s)^{1/2}\varepsilon(s)$ can be nonstationary and depend on each other and on $W_\mu$. Let $\mathcal F_K$ denote the family of the mixtures of $K$ normal distributions. Since this family is closed under shifts and scalings, its approximation gap for the process \eqref{eq:location-scale} does not depend on the latent values, $J_{\mathcal F_K}(W(s))=J_K$ with $J_K=\inf_{q\in\mathcal F_K}\KL(p_\varepsilon\,\|\,q)$. For the Gaussian family, $J_1=\KL(p_\varepsilon\,\|\,\mathcal N(0,1))$, and $J_K$ decreases to zero as $K$ grows (\cref{lem:mixture} in \cref{app:proofs}).

The theorem concerns NVP models that add corrections to a predictive mean $\widetilde M_i^0$ and standard deviation $\widetilde S_i^0>0$ that do not depend on the model parameters $\eta$,
\begin{equation}
\label{eq:sieve}
\begin{aligned}
q_\eta(\cdot\mid\mathcal C_i)&=\sum_{k=1}^K\pi_{\eta,k}(z_{\eta,i})\,\mathcal N\big(\widetilde M_i^0+\widetilde S_i^0f_{\eta,k}(z_{\eta,i}),\,(\widetilde S_i^0)^2\exp\{2g_{\eta,k}(z_{\eta,i})\}\big),\\
z_{\eta,i}&=(\widetilde M_i^0,\log\widetilde S_i^0,\bar\phi_{\eta,i}),\quad\bar\phi_{\eta,i}=\frac1{|N(i)|}\sum_{j\in N(i)}\phi_\eta\Big(s_j-s_i,\frac{y_j-\widetilde M_i^0}{\widetilde S_i^0}\Big),
\end{aligned}
\end{equation}
where a network $\phi_\eta:\mathbb R^d\times\mathbb R\to\mathbb R^{d_\phi}$ embeds the offset and the standardized residual of every neighbor, and networks $\pi_{\eta,k},f_{\eta,k},g_{\eta,k}:\mathbb R^{2+d_\phi}\to\mathbb R$ give the weights, which are positive and sum to one, and the corrections of the means and log standard deviations of the mixture components. We consider two choices of $\widetilde M_i^0$ and $\widetilde S_i^0$. First, with $\widetilde M_i^0=M_i^0$ and $\widetilde S_i^0=S_i^0$, the kriging mean and standard deviation \eqref{eq:backbone} of a mean-zero GP with fixed covariance parameters, \eqref{eq:sieve} is a residual NVP model \eqref{eq:semiparametric} with the normal mixture family, written in terms of its mixture components, with bounds $b_M$ and $b_S$ that can grow with $n$ and a Deep Sets network as in the NVP-mixture model. Second, with $\widetilde M_i^0=\widehat W_{\mu,i}$, the mean of the responses in the conditioning set $\mathcal C_i$, and $\widetilde S_i^0=1$, it is a kernel-free model with a Deep Sets conditioner.

\begin{theorem}[Consistency under infill]
\label{thm:consistency}
Consider the process \eqref{eq:location-scale} with the conditions of \cref{prop:infill}(b) on $W_\mu$ and $W_v$ for all $s,t\in\mathcal D$ and with $\sup_{s\in\mathcal D}\E[W_\mu(s)^2]<\infty$. Let the $n$ training locations, which are ordered at random, and a new location $s$ be independent of each other and of $W$ with a common density on $\mathcal D=[0,1]^d$ that is bounded away from zero. Let the responses $Y_i$ at the training locations and $Y(s)$ be of the form \eqref{eq:location-scale} with noise variables that are independent of each other, of $W$, and of all locations. Expectations are also over the locations, and $p(\cdot\mid Y_{<i})$ denotes the conditional density of $Y_i$ given $Y_{<i}$ and the training locations. For the residual NVP models, assume that the covariance function $k_0(\cdot,\cdot)$ of the latent process and the nugget $\tau_0^2>0$ of the base model satisfy the following conditions, which \cref{lem:base} in \cref{app:proofs} states precisely: (B1) $k_0$ is bounded, (B2) it satisfies the H\"older condition of $W_\mu$ ($k_0(s,s)+k_0(t,t)-2k_0(s,t)\le c_\mu\|s-t\|^{2\alpha_\mu}$), and (B3) it dominates the second moments of $W_\mu$. Let $\hat\eta$ maximize the log-likelihood of the model \eqref{eq:sieve} with $K=K_n$ components over a compact parameter set $\Theta_n\subseteq[-R_n,R_n]^{P_n}$, where $K_n$ is non-decreasing in $n$ with limit $K\le\infty$, and let $J_\infty=0$. For (a) and (b), let $m=m_n\to\infty$ with $m/n\to0$, and assume that the sets $\Theta_n$ satisfy the following conditions, which \cref{prop:mixture-bounds} in \cref{app:proofs} states precisely: (C1) the embedding $\phi_\eta$ is bounded at the origin and Lipschitz continuous in its arguments and in $\eta$ with constants that do not depend on $n$, (C2) the functions $f_{\eta,k}$ and $g_{\eta,k}$ are bounded and, like $\log\pi_{\eta,k}$, Lipschitz continuous in their arguments and in $\eta$, (C3) these bounds and Lipschitz constants, $R_n$, and $P_n$ grow sufficiently slowly, and (C4) the sets $\Theta_n$ are rich enough to attain the approximation gap of the mixture family asymptotically, $\inf_{\eta\in\Theta_n}\E[\KL\{p(\cdot\mid W(s))\,\|\,q_\eta(\cdot\mid\mathcal C(s))\}]-J_{K_n}\to0$.
\begin{enumerate}
\item[(a)] The fitted conditional distributions at the training locations satisfy
\[
\limsup_{n\to\infty}\frac1n\sum_{i=1}^n\E\big[\mathrm H^2\big\{p(\cdot\mid Y_{<i}),\,q_{\hat\eta}(\cdot\mid\mathcal C_i)\big\}\big]\le\frac{J_K}2 .
\]
\item[(b)] The expected log score at the new location satisfies
\[
\lim_{n\to\infty}\E\big[-\log q_{\hat\eta}(Y(s)\mid\mathcal C(s))\big]=L^\star+J_K .
\]
\item[(c)] Assume that $p_\varepsilon=\mathcal N(0,1)$, $W_v(s)=v(W_\mu(s))$ with $|v(w)-v(w')|\le\ell|w-w'|$ for all $w,w'$, $K_n=1$, and the sets $\Theta_n$ satisfy the conditions (i) to (iv) of \cref{prop:rate} in \cref{app:proofs}. Let $\rho_n=(m/n)^{\min(1,2\alpha/d)}+1/m$ with $\alpha=\min(\alpha_\mu,\alpha_v)$, where the first term is multiplied by $1+\log(n/m)$ if $2\alpha=d$. Then there is a constant $C$ that does not depend on $n$ and $m$ such that, for all $n\ge3$ and $1\le m\le n$, the average in (a) and the difference $\E[-\log q_{\hat\eta}(Y(s)\mid\mathcal C(s))]-L^\star$ are at most $C\{\rho_n+(\log n/n)^{1/2}+P_n\log(n)/n\}$. The conditions hold with $P_n$ of order $(n/\log n)^{1/2}$ for a mean-input model, in which $f_{\eta,1}$ and $g_{\eta,1}$ are piecewise linear functions of $\widetilde M_i^0$ alone.
\item[(d)] If the Lipschitz constant of the embedding in its arguments can grow with $n$, (a) does not imply (b). There are a process of this class and, for $m=\lfloor n^{1/2}\rfloor$, sets $\Theta_n$ of Gaussian kernel-free models \eqref{eq:sieve} for which the average in (a) tends to zero, whereas the expected log score in (b) tends to $L^\star+1/2$.
\end{enumerate}
\end{theorem}

A proof of \cref{thm:consistency} can be found in \cref{app:proofs}. The theorem has the following implications. First, for kernel-free and residual NVP models of this form, maximum likelihood estimation from a single realization gives consistent predictive distributions on the same field up to the approximation gap of the family of the conditional distributions. The latent fields do not need to be Gaussian, stationary, ergodic, or satisfy mixing conditions. Part (a) shows that, on average over the training locations, the fitted conditional distributions approach the conditional distributions given all predecessors up to this gap, although the models condition on $m$ neighbors only. Part (b) shows that the expected log score at new locations converges to $L^\star+J_K$, the lower bound of \cref{prop:infill}(a) for all predictors that belong to $\mathcal F_K$. Hence, models with normal mixtures attain the noise floor for every shape of the noise if the number of components grows. Since the difference between the expected log score and $L^\star$ is $\E[\KL\{p(\cdot\mid W(s))\,\|\,q_{\hat\eta}(\cdot\mid\mathcal C(s))\}]$, the fitted predictive density of a model that attains the noise floor converges to $p(\cdot\mid W(s))$ in this divergence and thus also in expected squared Hellinger and total variation distance. Second, the covariance parameters of the base model of a residual NVP model need not be those of the data-generating process (examples follow \cref{lem:base} in \cref{app:proofs}), and the corrections reduce the gap of the base model to the noise floor (\cref{prop:infill}(a)) to $J_K$. Third, for Gaussian noise and the mean-input model of (c) with $2\alpha<d$ and $m\asymp n^{2\alpha/(2\alpha+d)}$, the expected log score at new locations converges to the noise floor at the rate $O(n^{-2\alpha/(2\alpha+d)})$. For a design with $r\le c'(m/n)^{1/d}$, the bound in \cref{prop:infill}(b) is of order $(m/n)^{2\alpha/d}+1/m$, which gives the same rate for this choice of $m$. For a fixed number of neighbors, as in our experiments, the bound in (c) tends to $C/m$ for this model. \cref{prop:mixture-bounds} in \cref{app:proofs} gives bounds for finite $n$ and $m$ that do not require the additional assumptions of (c) but are less sharp. Fourth, the reason for (d) is that, under a random ordering, most training locations have more distant predecessors than the neighbors of a new location, and the likelihood does not control how a conditioner that is sensitive to the offsets behaves on conditioning sets that are rare among the training locations. Note that the models \eqref{eq:sieve} differ from those in our experiments, for instance, in the fixed covariance parameters of their base models and the Lipschitz continuity of their networks. \Cref{app:proofs} describes these differences after the proof of \cref{thm:consistency}. Without (C4), the expected log score of the fitted model at new locations is asymptotically at most that of the best model in $\Theta_n$ (\cref{prop:mixture-bounds} in \cref{app:proofs}), so that (C4) only determines the limit in (b). An example in \cref{app:proofs} shows that parameter sets $\Theta_n$ that satisfy (C1) to (C4) exist for every sequence $m_n\to\infty$ with $m_n/n\to0$.

\section{Experiments using simulated data}
\label{sec:experiments}

In the following, we conduct experiments using simulated data. The code to reproduce all experiments of this article, including the download of the real-world data, is available at \if1\blind\url{https://github.com/fabsig/nvp_experiments}\else\texttt{BLINDED\_URL}\fi.

\subsection{Experimental setting}
\label{sec:design}

\paragraph{Simulated data.} Unless stated otherwise, a simulated data set consists of $n=10{,}000$ locations sampled uniformly from $[0,2]^2$, and every setting is repeated for 20 independently simulated data sets. We use the following eight simulated processes: (i) a GP observed with Gaussian noise as a control (simulated Gaussian process), (ii, iii) two GPs observed with noise whose variance (heteroscedastic) or skewness (state-dependent shape) depends on the level of the field, (iv) an exponentially transformed GP observed with Gaussian noise (warped Gaussian process), (v) a regime process, which chooses between two covariance functions by the sign of the average of neighbors, (vi) a kriging-departure process, whose conditional mean, scale, and shape depart from a kriging distribution, (vii) an attention-average process, whose conditional mean is an attention-weighted average of neighbors, and (viii) a bimodal process, a mixture of two normal distributions whose weights depend on neighbors. \Cref{tab:generators} in \cref{app:processes} defines them precisely, and \cref{fig:generators} shows one realization of each of them. All processes except the bimodal process consist of a latent field that is observed with independent measurement error. The signal-to-noise ratio is approximately 10. Processes (v) to (viii) are sequential, i.e., every value is drawn given its neighbors.

\paragraph{Data splits.} The locations of every data set are split into a training set $O\subset\{1,\ldots,n\}$, a validation set that is used for early stopping and model selection, and a test set. Random splits assign 60\%, 20\%, and 20\% of the locations to these sets. Blocked splits partition the domain into square cells of side length $1/6$ and assign 20\% of the cells to the test set and 20\% to the validation set, so that many test locations are far from all training locations (\cref{fig:generators} in \cref{app:processes}). Unless stated otherwise, we consider prediction on the field to which the model is fitted.

\paragraph{Accuracy measures.} Our main score is the log score (LS), i.e., the negative log predictive density averaged over the test set $\mathcal T$, $\mathrm{LS}=-|\mathcal T|^{-1}\sum_{i\in\mathcal T}\log q(y_i\mid\cdot)$, where $q$ is the predictive density. The log score is a proper scoring rule that evaluates the entire predictive distribution \citep{gneiting2007}. We further report the coverage of central $90\%$ predictive intervals and the root mean squared error (RMSE) of the predictive mean in \cref{app:extra}. Results are averages over the simulated data sets, reported with $\pm2$ standard errors.

\paragraph{Methods.} Unless stated otherwise, the models with nearest-neighbor conditioning sets use $m=20$ neighbors, the training locations are ordered at random, and in prediction, every test location conditions on its $m$ nearest training locations. The results of the residual NVP models change little with other numbers of neighbors $m\ge10$ or with a maximin ordering, and those of the kernel-free models change somewhat more (\cref{app:neighbors}). The GP baselines are a Vecchia approximation (`GP Vecchia'), an exact GP, a Vecchia-inducing-points full-scale approximation (`GP VIF'; \citealp{gyger2026vif}), and a heteroscedastic GP, all with a Mat\'ern covariance function with $\nu=3/2$ (for the real-world data in \cref{sec:exp-real}, $\nu$ is chosen on validation data), a nugget, and a constant mean. The other baselines are the neural kriging model of \citet{cao2026} (`neural kriging'), NNnGP \citep{fu2026}, the nearest-neighbor mixture process (NNMP) of \citet{zheng2023}, a two-layer deep GP \citep{sauer2023}, a Mat\'ern stochastic partial differential equation (SPDE) field driven by normal-inverse Gaussian noise (`NIG SPDE'; \citealp{wallin2015}), and natural gradient boosting (NGBoost; \citealp{duan2020}) with the $m$ nearest training locations and their responses as inputs (\cref{app:baselines} describes all baselines). The residual NVP models use as base model a Vecchia approximation with the covariance function, nugget, and mean of the GP Vecchia baseline. For the normal mixture family, we use $K=3$ components (\cref{app:family-size} reports results with other $K$).

\paragraph{Software and hardware.} The NVP models, their base model, and the neural kriging model are implemented in the open-source Python package \texttt{nvp} (version 0.1.0, \if1\blind\url{https://github.com/fabsig/nvp}\else\texttt{BLINDED\_URL}\fi), which uses \texttt{PyTorch} version 2.14.0. The GP baselines are computed with \texttt{GPBoost} version 1.9.0 \citep{sigrist2022}, and the other baselines run with their authors' code (\cref{app:baselines} lists their software). Fitted alone, the base model in \texttt{nvp} reproduces the log scores of GP Vecchia in \texttt{GPBoost} on the simulated processes (\cref{app:base-models}). Unless stated otherwise, every fit, including the prediction, is limited to four hours (\cref{app:baselines} lists the hardware), and a result is reported only if all fits of a model on a data set and split finish within this limit (marked by ``$>4$\,h'' otherwise).

\subsection{Comparison of NVP models and baselines}
\label{sec:exp-main}

\begin{figure}[ht!]
\centering
\includegraphics[width=\linewidth]{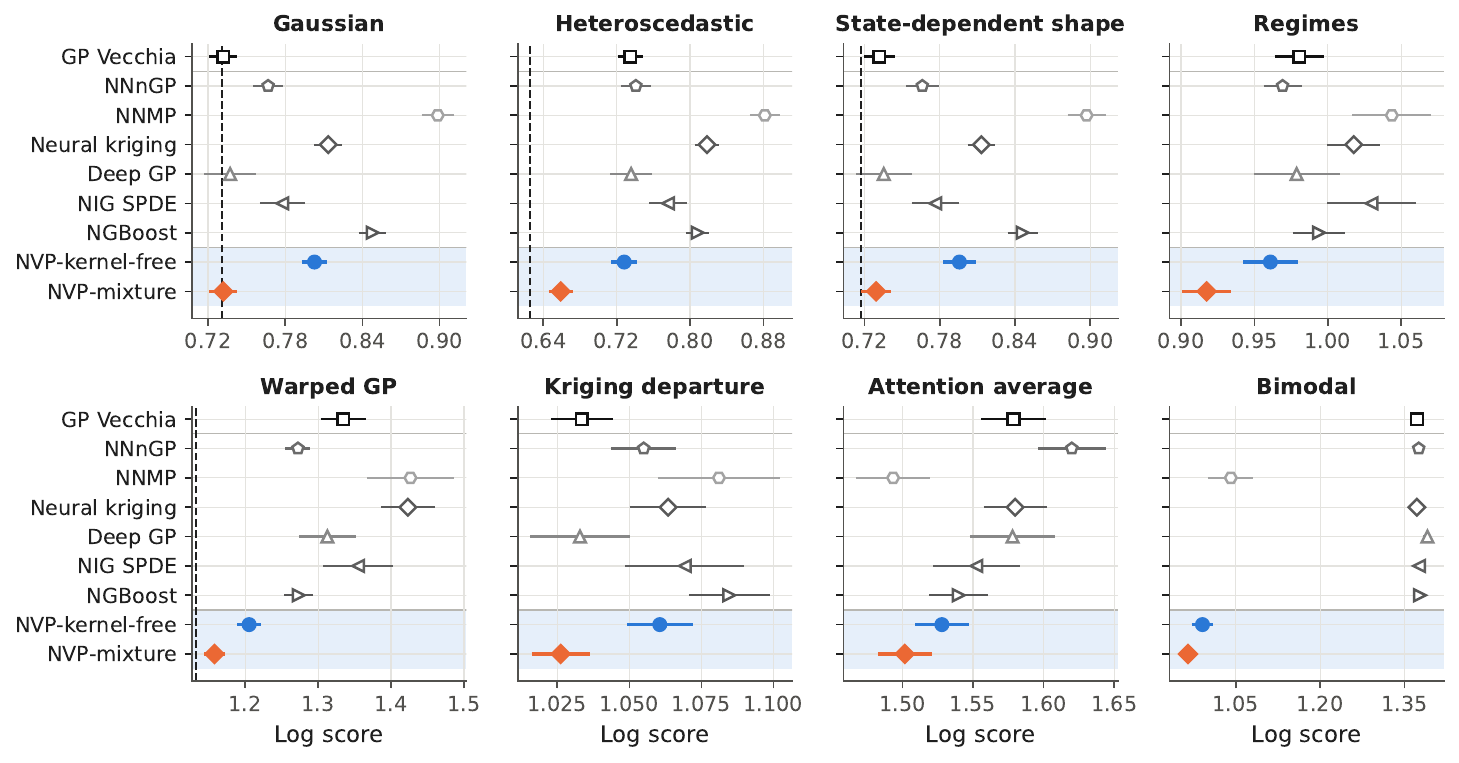}
\caption{Log scores (lower = better) for random splits with $n=10{,}000$ and $m=20$ (mean $\pm2$ standard errors over 20 simulated data sets; NNMP, the deep GP, and the NIG SPDE: 10 data sets). Shaded: neural Vecchia processes; above: baselines. Dashed lines: full-information predictor.}
\label{fig:main}
\end{figure}

\Cref{fig:main} shows the log scores of the models for random splits, and \cref{tab:main-random,tab:main-blocked} in \cref{app:extra} report them for all models and both types of splits. We observe the following. First, on the simulated Gaussian process, NVP-mixture is as good as GP Vecchia. On the other seven processes, NVP-mixture, which is not tailored to any of them, can improve considerably on GP Vecchia, e.g., from $1.37$ to $0.97$ on the bimodal process, and it is close to the best model on almost all simulated processes for both splits. Second, for random splits, NVP-kernel-free is worse than NVP-mixture on all eight processes and better than GP Vecchia on five of them. Since NVP-kernel-free has the same conditioning sets, the same normal mixture family, and the same training as NVP-mixture, but no Gaussian base model, the high accuracy of NVP-mixture is not due to flexible conditional distributions alone but also to its base model. NGBoost, a conditional density estimator outside our model family with the same neighbors, leads to the same conclusion: it is worse than NVP-mixture on all processes and both splits. Third, NNnGP, NNMP, the neural kriging model, the deep GP, and the NIG SPDE are worse than NVP-mixture on almost all processes and splits. Further, the neural kriging model is worse than GP Vecchia on most processes: learning the kriging weights from one realization costs more than estimating a covariance function. Finally, the improvements of NVP-mixture on GP Vecchia are not due to the Vecchia approximation: the exact GP has log scores within $0.002$ of those of GP Vecchia.

As a reference, the dashed lines in \cref{fig:main} show the log scores of the full-information predictor of \cref{sec:information} under the law from which the fields are simulated, which no fitted model knows. We compute it for the four processes for which this is feasible with $n=10{,}000$ locations (\cref{app:oracle}). On these four processes, the best fitted models are within about $0.03$ of the full-information predictor for both splits.

An ablation of the NVP-mixture model in \cref{app:ablation} shows that, on the simulated processes, most of its improvement comes from the base-model summary and the mixture family. Information about the neighbors beyond this summary improves the log score on the three processes whose conditional distributions depend on the neighbors through more than the kriging mean and variance, i.e., the regime, the attention-average, and the kriging-departure process. For random splits of the larger real-world data sets, this additional information, which the NVP-mixture model receives through its Deep Sets network, accounts for a substantial part of the improvement.

\subsection{Learning curves, joint prediction, higher-dimensional inputs, and computational cost}
\label{sec:exp-learning}

\paragraph{Learning curves.} We analyze how the accuracy of the models changes with the amount of data under infill, i.e., with more locations in a fixed domain. For each of the eight simulated processes, we simulate fields with $n\in\{1{,}000,\allowbreak\,2{,}500,\allowbreak\,10{,}000,\allowbreak\,25{,}000,\allowbreak\,50{,}000,\allowbreak\,100{,}000,\allowbreak\,1{,}000{,}000\}$ locations on $[0,2]^2$, of which 60\% are training and 20\% validation locations, chosen at random. The $10{,}000$ test values are drawn conditionally on the field, independently of each other given the latent values at the nearest training locations, so that the true conditional distribution of a test value given these latent values is available as a reference. For the processes with measurement error, no model can attain the expected log score of the true conditional distribution, which is at least the noise floor $L^\star$ (\cref{sec:infill}). We use fewer than 20 simulated data sets for some models and $n$ because of computational costs (\cref{app:learning} describes the setting in detail).

\begin{figure}[ht!]
\centering
\includegraphics[width=\linewidth]{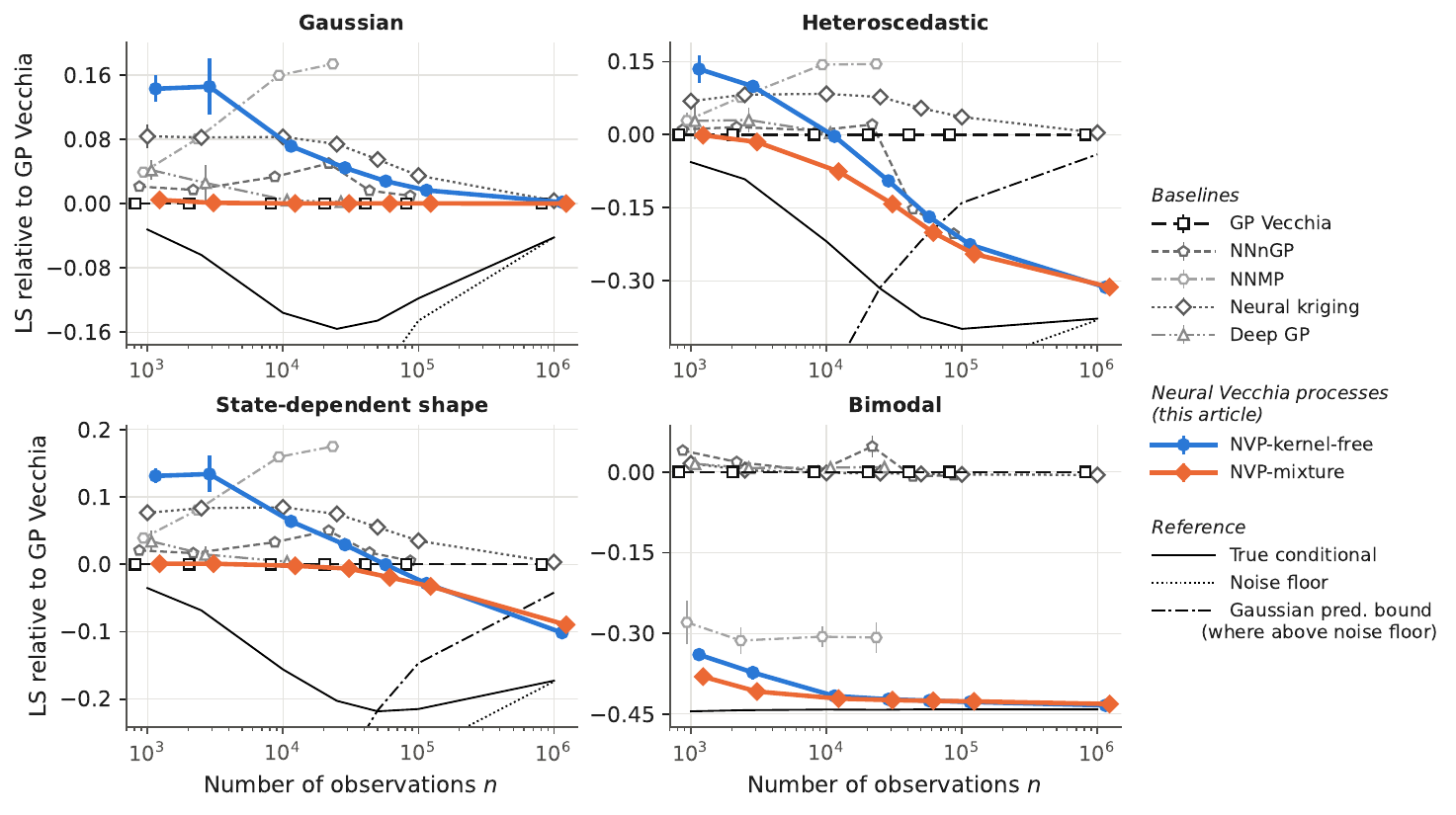}
\caption{Log score, shown as the difference to the log score of GP Vecchia on the same data set (lower = better), against the number of observations $n$ (mean $\pm2$ standard errors of the differences). NNMP, NNnGP, and the deep GP are shown for the $n$ for which their fits finish within four hours. Thin solid black lines: true conditional distribution of a test value given the latent field (reference). Dotted lines: noise floor $L^\star$; dash-dotted lines: lower bounds for Gaussian predictors (\cref{prop:infill}). Markers are shifted horizontally to reduce overlap.}
\label{fig:learning}
\end{figure}

\Cref{fig:learning} shows the log scores for prediction on the same field relative to GP Vecchia, so that differences between the models remain visible across $n$, for four processes. \Cref{fig:learning-more,fig:learning-all} in \cref{app:learning} show the other four processes and the absolute log scores of all models. We observe the following. First, most models improve with $n$. For all processes with measurement error except the attention-average process, the true conditional distribution comes close to the noise floor for large $n$ (dotted lines in \cref{fig:learning,fig:learning-all}). With a fixed number of neighbors, a gap to the noise floor can remain, in line with the term of order $1/m$ in the bound of \cref{prop:infill}(b). Second, NVP-kernel-free learns more slowly than the residual NVP models, but it catches up with them under infill and also under an increasing domain, i.e., with a constant density of the locations on a domain that grows with $n$ (\cref{fig:learning-domain} in \cref{app:learning}). Third, the advantage of the residual NVP models over GP Vecchia shrinks under infill where the non-Gaussianity is in the latent field, e.g., almost to zero on the warped Gaussian process, but it grows on the heteroscedastic process, whose noise variance depends on the level of the field. This is in line with \cref{prop:infill}. The dash-dotted lines in \cref{fig:learning} show the lower bounds of \cref{prop:infill}(a) for Gaussian predictors whose variance does not depend on the responses (heteroscedastic process) and for all Gaussian predictors (state-dependent shape process). On the heteroscedastic process, GP Vecchia approaches its bound, whereas the NVP models are better than this bound for large $n$. On the state-dependent shape process, the NVP models are even better than every Gaussian predictor for $n=1{,}000{,}000$. Fourth, NNMP, NNnGP, and the neural kriging model are worse than NVP-mixture for all $n$ on all processes. In addition, the NVP models fitted on one field transfer to new fields of the same design without refitting (\cref{fig:learning-newfield} in \cref{app:learning}). Finally, the comparisons of the NVP models with GP Vecchia also hold when the test values are drawn jointly with the simulated field, as in \cref{sec:exp-main}, instead of conditionally on it, both under infill (\cref{fig:learning-designs} in \cref{app:learning}) and under an increasing domain (results not shown).

\paragraph{Joint prediction.}\label{sec:exp-joint} Next, we evaluate the joint predictive distribution with dependence of \cref{sec:prediction} and compare it with the product of the one-step predictive distributions, under which the test values are conditionally independent given the training values. For both types of splits, we group the test values by the square cells that define the blocked splits and predict the values in each cell jointly, using the first 10 fields with $n=10{,}000$ locations of every process. \Cref{app:joint} describes the setting in detail, and \cref{tab:joint-ls,tab:joint-es} report the joint log score per location and the energy score \citep{gneiting2007} for the NVP models, GP Vecchia, NNnGP, and the neural kriging model. For all NVP models, the joint predictive distribution with dependence has a much lower joint log score than the product on most processes for blocked splits, where the held-out cells contain no training locations, and a slightly lower one for random splits. The NVP models improve the joint predictions of GP Vecchia where they improve its one-step predictions.

\paragraph{Higher-dimensional inputs.}\label{sec:exp-dim} To see whether the findings of \cref{sec:exp-main} carry over to higher-dimensional inputs, we simulate the eight processes at $n=10{,}000$ locations in $[0,1]^d$ with $d$ up to 100 and input relevances that decrease with the index of the input (\cref{app:dim} describes the setting). GP Vecchia and the base models of the residual NVP models use automatic relevance determination (ARD) with one range parameter per input (\cref{app:base-models}), and NVP-kernel-free and the neural kriging model learn one scale per input (\cref{app:kernelfree-models}). The results reported in \cref{app:dim} show that the advantages of the residual NVP models over GP Vecchia (ARD) persist for all $d$. NVP-kernel-free, which learns its input scales without a base model, falls further behind the residual NVP models as $d$ grows on most processes. With other $m$, the log scores change more than for two-dimensional locations, but the comparison of the models hardly changes, and a maximin ordering has little effect (\cref{app:neighbors}).

\paragraph{Computational cost.}\label{sec:exp-cost} With a GPU, fitting NVP-mixture and NVP-kernel-free on simulated data takes about 35 and 70 seconds for $n=100{,}000$ and less than 2 and about 11 minutes for $n=1{,}000{,}000$, respectively (\cref{tab:runtime} in \cref{app:cost}). Fitting the base model Vecchia approximation of NVP-mixture alone in \texttt{nvp} takes about 2 seconds for $n=100{,}000$ and about 12 seconds for $n=1{,}000{,}000$. Of the baselines, only GP Vecchia and the neural kriging model are faster than NVP-mixture for $n=100{,}000$. Without a GPU, fitting NVP-mixture with $n=10{,}000$ takes about 40 seconds and its base model alone about 2 seconds. GP Vecchia in \texttt{GPBoost} runs on the CPU and, with four threads, takes less than one second for $n=10{,}000$, about 4 seconds for $n=100{,}000$, and about 2 minutes for $n=1{,}000{,}000$.

\subsection{Replicated fields}
\label{sec:exp-replicates}

Some applications provide several independent realizations of a process, e.g., daily fields of a meteorological variable. For such data, we compare the NVP models and GP Vecchia with two transport maps, the Bayesian transport map of \citet{katzfuss2024} (`transport map') and ShrinkTM \citep{chakraborty2026}. We evaluate all models on the task for which the transport maps are designed, the joint density of new realizations. The training data consist of $D\in\{1,5,20\}$ realizations of the Gaussian, the heteroscedastic, and the warped Gaussian simulated processes on 900 or 10{,}000 common locations. Most simulation settings of \citet{katzfuss2024} use 900 locations.

\Cref{tab:shrinktm} in \cref{app:replicates} reports the results. NVP-mixture is better than both transport maps for all $D$, processes, and numbers of locations. With one realization on 10{,}000 locations, the negative log density of NVP-mixture is within $0.02$ of that with 20 realizations, whereas the transport maps, whose map components are specific to the locations, are much worse with one realization and improve strongly with $D$. With one or five realizations on 900 locations, ShrinkTM is better than or similar to NVP-kernel-free in most settings, whereas NVP-kernel-free is more accurate than ShrinkTM with 20 realizations or 10{,}000 locations and more accurate than the transport map of \citet{katzfuss2024} in all settings. As under infill (\cref{sec:exp-learning}), NVP-kernel-free needs more data than the residual NVP models. On real-world data, in contrast, the transport maps are better with several realizations (\cref{sec:exp-real}). Since the generating rules of the simulated processes are the same at all locations, this advantage likely comes from features of the real-world data that are specific to the locations.

\subsection{Decomposition of the expected log score}
\label{sec:exp-gap}

In the following, we analyze where predictive information is lost by computing the terms of the decomposition of \cref{prop:decomposition} for simulated processes. Since the full-information predictor of most processes requires MCMC over all latent values of a field, we use smaller fields with $n=1{,}000$ locations at the same density as in \cref{sec:exp-main}, for six processes, among them two noise-free processes. Residual models with the normal mixture family and the NVP-kernel-free model are fitted on the field that is predicted (\cref{prop:decomposition}(b)), and NVP-mixture and NVP-kernel-free also on 16 independent fields of the same process, which gives fixed predictors (\cref{prop:decomposition}(a)). \Cref{app:oracle} describes the setting and the computations, and \cref{fig:decomposition} and the tables in \cref{app:gap} report the results.

For $m=20$ and random splits, we observe the following. First, locality is not the bottleneck. The locality gap is small on all processes and close to zero on most of them, i.e., the $m$ nearest neighbors carry almost all predictive information. Second, restricting the conditional distribution to a parametric family costs little. The normal mixture family loses practically nothing relative to the local predictor, and the Gaussian family itself loses little. It loses more for blocked splits, where many test locations are far from the data, and for the warped Gaussian process with a shorter range or less noise, whereas the normal mixture family loses little also in these cases. Third, with measurement error, the excess loss of the corrections fitted on the field that is predicted is small for random splits, except on the regime process, whose reported excess loss is likely due in large part to its hidden generating ordering (\cref{app:oracle}). NVP-kernel-free has a much larger excess loss. Training it on 16 independent fields removes half to three quarters of this loss, so that it is mainly estimation error, in line with its slower learning in \cref{sec:exp-learning}. Fourth, of the first two moments of the local predictor, the fitted models miss mainly the mean: the corrections reduce the loss due to the variance substantially, whereas they recover only a small part of the deviation of the conditional mean from the kriging mean.

\section{Real-world applications}
\label{sec:exp-real}

We apply the models to 16 real-world data sets described in \cref{tab:realdata} in \cref{app:realdata}. Eight of them are spatial data sets with between $359$ and $434{,}874$ observations, and eight are higher-dimensional data sets with $8{,}192$ to $583{,}250$ observations and between 5 and 90 input variables. For the spatial data sets, we use random 60/20/20 splits and blocked splits, which hold out cells of a grid, and for the MODIS temperature data, the observed pixels inside a cloud mask as the test set. For the higher-dimensional data sets, we use random 60/20/20 splits (\cref{app:realdata} describes all splits). The models treat the inputs as in \cref{sec:exp-dim}, with automatic relevance determination. The GP baselines and the NVP models with a Mat\'ern covariance function choose the smoothness parameter $\nu$ for every split among $\nu\in\{1/2,3/2,5/2\}$ by the validation log score (see \cref{app:realdata}). Additional covariates, where available, enter the mean function of all models that have one through a linear regression term that is estimated jointly with the other parameters, and nonlinearly through the networks that receive them as inputs.

\Cref{tab:real-main} reports the log scores of the models of the main text for random splits of the spatial and higher-dimensional data sets and the cloud mask of the MODIS data. \Cref{tab:real-ls,tab:real-metrics,tab:real-runtime} in \cref{app:extra} report all models and splits, further scores, and the fit times. We observe the following. First, NVP-mixture improves on GP Vecchia for all types of splits on all data sets with $n>1{,}000$, except on the Puma32H data, where the two are practically equal. The improvements are large for random splits, but within two standard errors for blocked splits of the PRISM data and for the cloud mask of the MODIS data. As on the simulated data, NVP-kernel-free is worse than NVP-mixture on most data sets, but it improves on GP Vecchia for random splits of almost all data sets with $n>1{,}000$. Second, on the two smallest data sets, the NVP models improve little on GP Vecchia or are worse. Third, on the data sets with $n>1{,}000$, no baseline is better than NVP-mixture by more than two standard errors, except for GP VIF on the Kin40K and Puma32H data. Where NNnGP, NNMP, the deep GP, the NIG SPDE, and NGBoost yield results, they are worse than NVP-mixture by more than two standard errors for random splits of all or most data sets with $n>1{,}000$. NNnGP and NGBoost improve on GP Vecchia by more than two standard errors for random splits of several data sets, but for no blocked split. On the two largest data sets, Song and Buzz, all baselines except the neural kriging model exceed the time limit, run out of memory, or fail. Fourth, the transformer network of NVP-mixture-T pays off on several of the larger data sets: for random splits and the cloud mask of the MODIS data, NVP-mixture-T improves on NVP-mixture by more than two standard errors on six of the twelve data sets with $n>10{,}000$ and is worse only on one (see also \cref{tab:transformer}), whereas the two are within two standard errors on the smaller data sets.
\begin{table}[ht!]
\centering\small
\setlength{\tabcolsep}{4pt}
\caption{Real-world data: log score (lower = better; mean $\pm2$ standard errors) for random splits (for the MODIS data, the cloud mask), with the number of observations $n$ and the input dimension $d$. The best mean is in bold. ``--'': not run (GP VIF). $^\dagger$: GP Vecchia exceeds the time limit, and the base model of the residual NVP models, the same model fitted with our implementation, is given instead.}
\label{tab:real-main}
\adjustbox{max width=\linewidth}{\input{tables/real_main.tex}}
\end{table}

\begin{figure}[ht!]
\centering
\includegraphics[width=\linewidth]{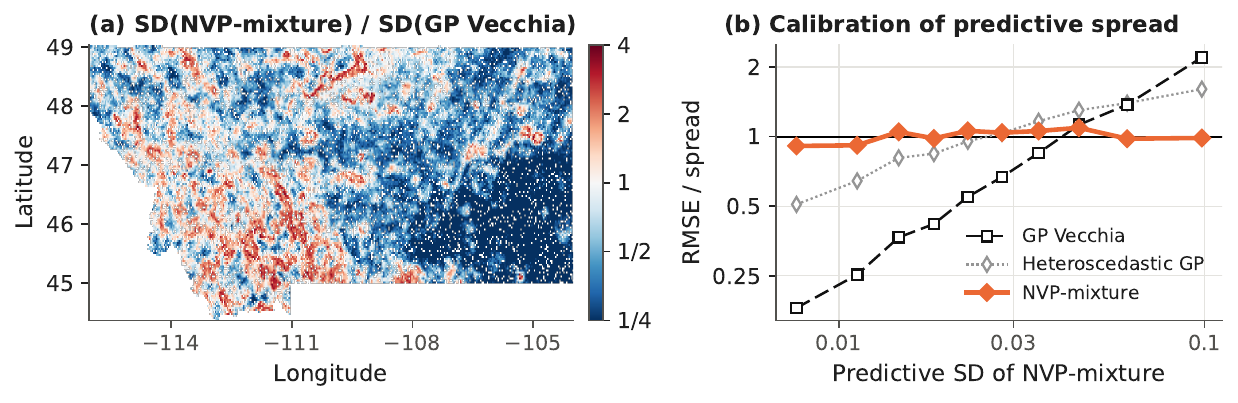}
\caption{PRISM Montana data. (a) Ratio of the predictive standard deviations of NVP-mixture and GP Vecchia at the test cells (geometric mean over the splits). (b) Conditional calibration of predictive spread: ratio of RMSE to the root mean predictive variance (spread) in ten equally sized groups of test cells formed by the predictive standard deviation of NVP-mixture, using the same groups for all models. A ratio of one indicates calibrated spread.}
\label{fig:prism}
\end{figure}

\paragraph{Precipitation anomalies in Montana.} Among the spatial data sets, NVP-mixture improves most on GP Vecchia for random splits of the PRISM Montana data, which contain standardized anomalies of log precipitation \citep{fu2026}. GP Vecchia and NVP-mixture have practically the same RMSE (\cref{tab:real-metrics}), so that the improvement of the log score by $0.63$ comes mainly from the spread and the shape of the predictive distributions. \Cref{fig:prism}(a) shows that NVP-mixture predicts much narrower distributions than GP Vecchia in the eastern plains and wider ones in parts of the western mountains. \Cref{fig:prism}(b) checks the conditional calibration of the predictive spreads, i.e., whether the spread matches the RMSE in groups of test cells with similar predictive uncertainty. The predictive standard deviation of GP Vecchia varies little, so that it is much too large in some groups and much too small in others, whereas the spread of NVP-mixture matches the RMSE in all groups. This is consistent with a local variability of the field that differs strongly over the domain. A stationary GP cannot represent this, but the corrections of the NVP-mixture model see the local variability in the values of the neighbors. In line with this, a residual NVP model with the Gaussian family achieves most of the improvement of NVP-mixture if it has the same Deep Sets network, but little if its only input is the base-model summary (\cref{tab:ablation}). A heteroscedastic GP, whose log noise variance is a second GP, achieves half of the improvement of NVP-mixture, but it takes hours per split instead of minutes (fitted without the time limit, \cref{tab:real-ls}).

\Cref{app:replicates} also applies the models to three replicated real-world data sets (\cref{tab:realdata}). For the density of new realizations on common locations (\cref{sec:exp-replicates}), the two transport maps \citep{katzfuss2024,chakraborty2026}, which can learn location-specific features of the temperature and ozone data from the replicates, are better than the NVP models with four or more realizations, but not with one. For prediction at unobserved stations, which the transport maps do not directly provide, the kernel-free models gain most from more realizations, and NVP-mixture or NVP-kernel-free is the best model with 16 or more realizations on two of the three data sets.

\section{Conclusion}
\label{sec:conclusion}

We present neural Vecchia processes, which use local conditional densities parameterized by a shared neural network and can be learned from a single realization. Residual NVP
models combine this construction with a GP inductive
bias. In experiments with
simulated and real-world data, we find that residual NVP
models improve probabilistic prediction over GP models and other baselines in most settings. Residual NVP models learn non-Gaussian conditional
distributions from substantially less data than kernel-free NVP
models. Kernel-free models catch up as more locations are observed
and are better on some real-world data sets. Further, our decomposition of the expected log score shows that, on the simulated processes, the nearest neighbors contain most predictive information. Close
to observed locations, the small remaining loss is mainly due to
deviations of the conditional mean from the GP predictive mean, of which the
residual NVP models recover only a small part. Farther from the data,
flexible conditional shapes become more important.

A limitation concerns
nonstationarity. Most of the models in this article use only relative locations
as inputs of their networks. Variation over the domain that is not apparent from
the conditioning set then requires further location-dependent inputs or
model components. Absolute locations as additional inputs hardly
improve our models on the simulated processes, whose generating rules
are the same at all locations, but improve them on several
spatial real-world data sets (\cref{app:absloc}). On replicated real-world
data, transport maps with
location-specific components give better densities of new
realizations than our models, also when NVP models use absolute
locations (\cref{app:replicates,app:absloc}).

%% file: appendix.tex
\section{Proofs and further theoretical results}
\label{app:proofs}

\paragraph{Proof of \cref{prop:process}.} Let $U=\{u_1,\ldots,u_k\}\subset\mathcal D$ be a finite set of distinct locations and $y_U=(y(u_1),\ldots,y(u_k))^T$, where $y(u)=y_i$ if $u=s_i\in S$, and let
\begin{equation}
\label{eq:fidi}
q_U(y_U)=\int\prod_{i=1}^nq_\eta(y_i\mid\mathcal C_i)\prod_{u\in U\setminus S}q_\eta\big(y(u)\mid\mathcal C(u)\big)\,\mathrm dy_{S\setminus U},
\end{equation}
where $y_{S\setminus U}$ contains the values at the reference locations that are not in $U$. We show that $q_U$ is a probability density on $\mathbb R^k$ and that the family $\{q_U\}$ is consistent under permutations of $U$ and under marginalization, so that there exists a stochastic process $\{Y(s):s\in\mathcal D\}$ whose finite-dimensional distributions have the densities $q_U$, and that this process satisfies (i) and (ii) of \cref{def:process}. Fix $U$, and let $V=U\setminus S$ contain the non-reference locations of $U$. The integrand $f(y_S,y_V)=\prod_{i=1}^nq_\eta(y_i\mid\mathcal C_i)\prod_{u\in V}q_\eta(y(u)\mid\mathcal C(u))$ is a probability density on $\mathbb R^{n+|V|}$. Indeed, by the change of variables $y=T_\eta(z;h)$, every factor is a density in its response for fixed $h$, where $h$ is a measurable function of $y_{N(i)}$ for the factor of $y_i$ and of $y_S$ for the factor of $y(u)$, $u\in V$. Integrating out $y_V$ and then $y_n,y_{n-1},\ldots,y_1$ one after another therefore gives one. Hence, $q_U$ is the marginal density of $(y_{S\cap U},y_V)$ under $f$ and a probability density on $\mathbb R^k$. The density $q_U$ does not depend on the order in which the locations of $U$ are listed, which gives consistency under permutations. For marginalization, let $U'=U\cup\{v\}$ with $v\notin U$. If $v\notin S$, integrating $q_{U'}$ over $y(v)$ integrates the factor $q_\eta(y(v)\mid\mathcal C(v))$, which gives one since $\mathcal C(v)$ depends only on $y_S$, and the result is $q_U$. If $v\in S$, integrating $q_{U'}$ over $y(v)$ adds $y(v)$ to the variables that are integrated out, which again gives $q_U$. Kolmogorov's extension theorem \citep[Theorem~36.2]{billingsley1995} thus yields a stochastic process whose finite-dimensional distributions have the densities $q_U$. Finally, $q_S$ is the density in (i) of \cref{def:process}, and for a finite set $V\subset\mathcal D\setminus S$, $q_{S\cup V}(y_S,y_V)=q_S(y_S)\prod_{u\in V}q_\eta(y(u)\mid\mathcal C(u))$, which is (ii). \hfill$\square$

\begin{proposition}[Affine innovation maps]
\label{prop:affine}
If the innovation map is affine, $T_\eta(z;h_i)=M_i+S_iz$, the joint distribution of $y$ is Gaussian if and only if every $M_i$ is an affine function and every $S_i$ a constant function of the conditioning responses $y_{N(i)}$ almost everywhere.
\end{proposition}

\paragraph{Proof of \cref{prop:affine}.} The joint density $\prod_{i=1}^n\varphi\{(y_i-M_i)/S_i\}/S_i$, with the standard normal density $\varphi$, does not change when $M_i$ and $S_i$ are changed on a null set of values of $y_{N(i)}$. If every $M_i$ is affine and every $S_i$ constant in $y_{N(i)}$ almost everywhere, we can therefore take them affine and constant everywhere, and then $y=c+By+Dz$ with a vector $c$, a strictly lower triangular matrix $B$, and $D=\diag(S_1,\ldots,S_n)$, so that $y=(I-B)^{-1}(c+Dz)$ is Gaussian. Conversely, since $y_i=M_i+S_iz_i$ with $z_i\sim\mathcal N(0,1)$ independent of $y_1,\ldots,y_{i-1}$, and $M_i$ and $S_i$ depend only on $y_{N(i)}$, $\mathcal N(M_i,S_i^2)$ is the conditional distribution of $y_i$ given $y_1,\ldots,y_{i-1}$. If $y$ is Gaussian, this conditional distribution has a mean that is affine in $y_1,\ldots,y_{i-1}$ and a variance that does not depend on them, so that $M_i$ is affine and $S_i$ constant in $y_{N(i)}$ (almost everywhere). Hence, if some $M_i$ is not affine or some $S_i$ is not constant in $y_{N(i)}$ on a set of positive measure, $y$ is not Gaussian. \hfill$\square$

The following proposition shows that the network of an NVP-kernel-free model (\cref{sec:kernelfree}) bounds the second moments.

\begin{proposition}[Second moments of the kernel-free models]
\label{prop:kernelfree}
Consider an NVP model with the conditioner of the NVP-kernel-free model and any values of its weights and of $\mu_y$ and $\sigma_y$, and let the standardized additional covariates be absent or bounded in norm by $b_x$. There is a constant $c<\infty$ that depends on the weights and on $b_x$, but not on the responses, the number of locations, or the ordering, such that for every location $i$ and every conditioning set $\mathcal C_i$
\[
|M_i-\mu_y|\le c\,\sigma_y,\quad e^{-8}\sigma_y\le S_i\le e^{4}\sigma_y.
\]
Consequently, $\E\{(y_i-\mu_y)^2\mid\mathcal C_i\}\le(c^2+e^{8})\,\sigma_y^2$, and hence $\E\{(y_i-\mu_y)^2\}\le(c^2+e^{8})\,\sigma_y^2$, for every location $i$.
\end{proposition}

\paragraph{Proof of \cref{prop:kernelfree}.} We use the notation of \cref{app:kernelfree-models}. A layer normalization maps $x\in\mathbb R^H$ to $\gamma_{\mathrm{LN}}\odot v+\beta_{\mathrm{LN}}$, where $\odot$ denotes the componentwise product and $v$ has entries with mean zero and variance at most one, so that $\|v\|\le\sqrt H$. Hence, $\|\mathrm{LN}(x)\|\le\ell=\sqrt H\,\|\gamma_{\mathrm{LN}}\|_\infty+\|\beta_{\mathrm{LN}}\|$ for every $x$. In the attention pooling $\mathrm{MHA}_3(\chi^T,\mathrm{LN}_3(E^{(2)}))$, the attention weights of every head are non-negative and sum to one, so that every head returns a convex combination of the rows of $\mathcal A^V_r(\mathrm{LN}_3(E^{(2)}))$, whose norms are at most $\|W^V_r\|\ell+\|c^V_r\|$, with the weight matrix $W^V_r$ and the bias vector $c^V_r$ of $\mathcal A^V_r$. The pooled vector, and hence $\omega_i$, is therefore bounded by a constant that depends only on the weights and not on the embeddings $E^{(2)}$ and thus not on the responses. Without neighbors, $\omega_i=0$. The output $o_i$ is a continuous function of $(\omega_i,k/m,\tilde x_i)$, which lie in a bounded set, so that $|o_{i1}|\le c$ for a constant $c$, and $M_i=\mu_y+\sigma_yo_{i1}$ gives the first bound. The bounds on $S_i$ follow from the clipping of $o_{i2}$ to $[-8,4]$. Finally, since the shape transformation is standardized, $\E(y_i\mid\mathcal C_i)=M_i$ and $\Var(y_i\mid\mathcal C_i)=S_i^2$, so that $\E\{(y_i-\mu_y)^2\mid\mathcal C_i\}=(M_i-\mu_y)^2+S_i^2\le(c^2+e^8)\,\sigma_y^2$. \hfill$\square$

\paragraph{Proof of \cref{prop:bounded}.} (a) Put $\varepsilon_i=y_i-M_i^0=S_i^0r_iu_i$, so that $y-\mu=L^{-1}\varepsilon$ by \eqref{eq:backbone} and \eqref{eq:semiparametric} with $\lambda=0$. Since $z_i$ is independent of $y_{<i}=(y_1,\ldots,y_{i-1})^T$, $\theta_i$ is a function of $y_{<i}$, and $u_\theta$ is standardized for every $\theta$, $\E[u_i\mid y_{<i}]=0$ and $\E[u_i^2\mid y_{<i}]=1$. Because $r_i$ is a function of $y_{<i}$ and $\E[u_i\mid y_{<i}]=0$, $\E[\varepsilon_i\mid y_{<i}]=0$. Hence, $\E[\varepsilon_i]=0$ and $\E[y]=\mu$. For $j<i$, $\E[\varepsilon_i\varepsilon_j]=\E[\varepsilon_j\,\E[\varepsilon_i\mid y_{<i}]]=0$ because $\varepsilon_j$ is a function of $y_{<i}$. So $\Cov(\varepsilon)=\diag(\E[\varepsilon_i^2])=\diag((S_i^0)^2\E[r_i^2])$ by $\E[u_i^2\mid y_{<i}]=1$, and $\Cov(y)=L^{-1}\Cov(\varepsilon)L^{-T}$. The bounds follow from $e^{-2b_S}\le\E[r_i^2]\le e^{2b_S}$ and the monotonicity of $D\mapsto L^{-1}DL^{-T}$ in the Loewner order.
(b) With $\lambda=1$, the kriging residuals are $\varepsilon_i=y_i-M_i^0=(y_i-\mu_i)-\sum_{j\in N(i)}A_{ij}(y_j-\mu_j)=S_i^0(d_i+r_iu_i)$, i.e., $L(y-\mu)=\varepsilon$. Since $d_i$ and $r_i$ are functions of $y_{<i}$, $\E[u_i\mid y_{<i}]=0$, and $\E[u_i^2\mid y_{<i}]=1$, we have $\E[\varepsilon_i^2\mid y_{<i}]=(S_i^0)^2(d_i^2+r_i^2)\le(S_i^0)^2(b_M^2+e^{2b_S})$ because $|d_i|<b_M$ and $r_i\le e^{b_S}$. Further, $\Sigma_0^{-1}=L^TD_0^{-1}L$, so that $(y-\mu)^T\Sigma_0^{-1}(y-\mu)=\varepsilon^TD_0^{-1}\varepsilon=\sum_{i=1}^n\varepsilon_i^2/(S_i^0)^2$, whose expectation is at most $(b_M^2+e^{2b_S})n$. For the Gaussian base model, $\varepsilon_i/S_i^0$ are independent standard normal variables, and the expectation equals $n$. \hfill$\square$

For sequential processes (\cref{sec:design}), the full-information predictor $p(y_i\mid y_O,G)$ also conditions on the generating graph $G$, i.e., the ordering and the conditioning sets, which a learner does not know. With expectations also over $G$, \eqref{eq:decomposition} then holds with the locality gap $I(Y_i;Y_{O\setminus N}\mid Y_N,G)$ and the additional non-negative term $I(Y_i;G\mid Y_N)$, the graph information, whose sum bounds $I(Y_i;\hat\eta\mid Y_N)$ in \cref{prop:decomposition}(b).

\paragraph{Proof of \cref{prop:decomposition}.} We prove the form for sequential processes with a generating graph $G$. Without a generating graph, $G$ is omitted throughout. (a) Write $Y_R=Y_{O\setminus N}$. Pointwise,
\[
\log\frac{p(y_i\mid y_O,G)}{q(y_i\mid y_N)}=\log\frac{p(y_i\mid y_N,y_R,G)}{p(y_i\mid y_N,G)}+\log\frac{p(y_i\mid y_N,G)}{p(y_i\mid y_N)}+\log\frac{p(y_i\mid y_N)}{q(y_i\mid y_N)} .
\]
Taking expectations under the joint law of $(Y_i,Y_O,G)$, the first term gives the conditional mutual information $I(Y_i;Y_R\mid Y_N,G)\ge0$, the second $I(Y_i;G\mid Y_N)\ge0$ \citep{cover2006}, and the third, after conditioning on $Y_N$, $\E_{Y_N}\KL(p(\cdot\mid Y_N)\,\|\,q(\cdot\mid Y_N))\ge0$. This uses that $q$ is a fixed predictor. If $G$ is a function of the locations (which are fixed) or absent, the second term is zero. In the split of the model gap, the excess loss is non-negative because $q^\star_{\mathcal F}$ minimizes the divergence pointwise in $y_N$ over $\mathcal F$, which contains $q(\cdot\mid y_N)$. (b) The pointwise identity holds with $q(y_i\mid y_N,\hat\eta)$ in place of $q(y_i\mid y_N)$, the first two expectations are unchanged, and the expectation of the third term is $\Delta$ by definition. Pointwise,
\[
\log\frac{p(y_i\mid y_N)}{q(y_i\mid y_N,\hat\eta)}=\log\frac{p(y_i\mid y_N)}{p(y_i\mid y_N,\hat\eta)}+\log\frac{p(y_i\mid y_N,\hat\eta)}{q(y_i\mid y_N,\hat\eta)} .
\]
The expectation of the first term is $-I(Y_i;\hat\eta\mid Y_N)$, and that of the second, after conditioning on $(Y_N,\hat\eta)$, is $\E[\KL(p(\cdot\mid Y_N,\hat\eta)\,\|\,q(\cdot\mid Y_N,\hat\eta))]\ge0$. Since $\hat\eta$ is a function of $(Y_N,Y_R)$, the chain rule gives $I(Y_i;\hat\eta\mid Y_N)+I(Y_i;Y_R\mid Y_N,\hat\eta)=I(Y_i;Y_R\mid Y_N)+I(Y_i;\hat\eta\mid Y_N,Y_R)=I(Y_i;Y_R\mid Y_N)$, so that $I(Y_i;\hat\eta\mid Y_N)\le I(Y_i;Y_R\mid Y_N)\le I(Y_i;Y_R,G\mid Y_N)=I(Y_i;Y_R\mid Y_N,G)+I(Y_i;G\mid Y_N)$ \citep[Chapter~2]{cover2006}. If $\hat\eta$ also depends on randomness $U$ of the fitting algorithm that is independent of $(Y_i,Y_O,G)$, the same argument with $(Y_R,U)$ in place of $Y_R$ applies, and $I(Y_i;Y_R,U\mid Y_N)=I(Y_i;Y_R\mid Y_N)$. \hfill$\square$

In our experiments, the early-stopping epoch of a model fitted on the field that is predicted also depends on the validation values, so that the bound on $I(Y_i;\hat\eta\mid Y_N)$ in \cref{prop:decomposition}(b) holds with the validation locations added to $O$.

The following proposition states the bound \eqref{eq:ml-bound} on the error of maximum likelihood estimation of \cref{sec:single-realization} with its conditions. We use the notation of that section.

\begin{proposition}[Error of maximum likelihood estimation]
\label{prop:ml-bound}
Let $\hat\eta\in\mathbb R^P$ maximize the log-likelihood $\sum_{i=1}^n\log q_\eta(Y_i\mid\mathcal C_i)$ over a compact set $\Theta\subseteq[-R,R]^P$ of parameter values, and let $\mathrm H=(\mathrm H^2)^{1/2}$ denote the Hellinger distance. Assume that there are non-negative random variables $\Lambda_i$ and $B_i$ with finite expectations such that, for all $\eta,\eta'\in\Theta$ and $i=1,\ldots,n$,
\[
\big|\log q_\eta(Y_i\mid\mathcal C_i)-\log q_{\eta'}(Y_i\mid\mathcal C_i)\big|\le\Lambda_i\|\eta-\eta'\|_\infty,\quad\mathrm H\big\{q_\eta(\cdot\mid\mathcal C_i),\,q_{\eta'}(\cdot\mid\mathcal C_i)\big\}\le B_i\|\eta-\eta'\|_\infty,
\]
where $\|\cdot\|_\infty$ denotes the maximum norm, and let $\bar\Lambda=n^{-1}\sum_{i=1}^n\E(\Lambda_i/2+\sqrt2\,B_i)$. Then the bound \eqref{eq:ml-bound} holds.
\end{proposition}

This bound extends an argument of \citet{barron1991} for independent observations to dependent observations. \citet{aubert2027} use a similar argument for model selection by penalized maximum likelihood with dependent and nonstationary data. The proof of \cref{prop:ml-bound} uses the following proposition, whose part (a) requires no conditions on the model and which we also use in the proof of \cref{thm:consistency}.

\begin{proposition}[Finite parameter sets and covering numbers]
\label{prop:ml-covering}
\leavevmode
\begin{enumerate}
\item[(a)] Let $\hat\eta$ maximize the log-likelihood $\sum_{i=1}^n\log q_\eta(Y_i\mid\mathcal C_i)$ over a finite set $\{\eta_1,\ldots,\eta_K\}$ of parameter values. Then
\begin{equation}
\label{eq:ml-finite}
\E\Big[\frac1n\sum_{i=1}^n\mathrm H^2\big\{p(\cdot\mid Y_{<i}),\,q_{\hat\eta}(\cdot\mid\mathcal C_i)\big\}\Big]\le\frac{\log K}n+\frac1{2n}\min_{k=1,\ldots,K}\KL(p\,\|\,q_{\eta_k}).
\end{equation}
\item[(b)] Let $\hat\eta$ maximize the log-likelihood over a compact set $\Theta\subset\mathbb R^P$ on which the Lipschitz conditions of \cref{prop:ml-bound} hold, and let $N(\varepsilon)$ denote the smallest number of balls of radius $\varepsilon$ in the maximum norm with centers in $\Theta$ that cover $\Theta$. Then, for every $\varepsilon>0$,
\begin{equation}
\label{eq:ml-covering}
\E\Big[\frac1n\sum_{i=1}^n\mathrm H^2\big\{p(\cdot\mid Y_{<i}),\,q_{\hat\eta}(\cdot\mid\mathcal C_i)\big\}\Big]\le\frac{\log N(\varepsilon)}n+\frac1{2n}\inf_{\eta\in\Theta}\KL(p\,\|\,q_\eta)+\frac\varepsilon n\sum_{i=1}^n\E\Big(\frac{\Lambda_i}2+\sqrt2\,B_i\Big).
\end{equation}
\item[(c)] The bounds \eqref{eq:ml-finite} and \eqref{eq:ml-covering} also hold if $p(\cdot\mid Y_{<i})$ is replaced by the conditional density $p(\cdot\mid Y_{<i},V)$ given a further random element $V$, on which the models may depend, and $\KL(p\,\|\,q_\eta)$ by $\sum_{i=1}^n\E[\KL\{p(\cdot\mid Y_{<i},V)\,\|\,q_\eta(\cdot\mid\mathcal C_i)\}]$.
\end{enumerate}
\end{proposition}

\paragraph{Proof of \cref{prop:ml-covering}.} (a) Write $p_i=p(\cdot\mid Y_{<i})$ and $q_{k,i}=q_{\eta_k}(\cdot\mid\mathcal C_i)$, which depend on the responses only through $Y_{<i}$, and let $A_{k,i}=\int\{p_i(y)q_{k,i}(y)\}^{1/2}\,\mathrm dy=1-\mathrm H^2(p_i,q_{k,i})$. Since $q_{k,i}$ is positive on $\mathbb R$ (\cref{sec:triangular}), $A_{k,i}>0$. For $k=1,\ldots,K$, let
\[
M_k=\prod_{i=1}^n\frac{\{q_{k,i}(Y_i)/p_i(Y_i)\}^{1/2}}{A_{k,i}} .
\]
Given $Y_{<i}$, $Y_i$ has the density $p_i$, so that $\E[\{q_{k,i}(Y_i)/p_i(Y_i)\}^{1/2}\mid Y_{<i}]=A_{k,i}$, and conditioning successively on $Y_{<n},Y_{<n-1},\ldots,Y_{<2}$ gives $\E(M_k)=1$. Hence, $\E(\max_kM_k)\le\sum_{k=1}^K\E(M_k)=K$, and $\E(\log\max_kM_k)\le\log K$ by Jensen's inequality. Let $\hat\eta=\eta_{\hat k}$. Since $\hat\eta$ maximizes the log-likelihood, $\sum_{i=1}^n\log q_{\hat k,i}(Y_i)\ge\sum_{i=1}^n\log q_{k,i}(Y_i)$ for every $k$, and therefore
\[
-\sum_{i=1}^n\log A_{\hat k,i}=\log M_{\hat k}+\frac12\sum_{i=1}^n\log\frac{p_i(Y_i)}{q_{\hat k,i}(Y_i)}\le\log\max_{k'}M_{k'}+\frac12\sum_{i=1}^n\log\frac{p_i(Y_i)}{q_{k,i}(Y_i)} .
\]
Since $p$ and $q_{\eta_k}$ are the products of the conditional densities $p_i$ and $q_{k,i}$, respectively, the expectation of the last sum is $\KL(p\,\|\,q_{\eta_k})$. Taking expectations, using $\mathrm H^2(p_i,q_{\hat k,i})=1-A_{\hat k,i}\le-\log A_{\hat k,i}$, minimizing over $k$, and dividing by $n$ gives \eqref{eq:ml-finite}.

(b) Let $\eta_1,\ldots,\eta_N$ with $N=N(\varepsilon)$ be the centers of such a cover, and let $\eta_{\tilde k}$ be the center closest to $\hat\eta$, so that $\|\eta_{\tilde k}-\hat\eta\|_\infty\le\varepsilon$. We use the notation of (a) for the centers, so that $\E(\log\max_kM_k)\le\log N$. For every $\eta\in\Theta$, $\sum_i\log q_{\tilde k,i}(Y_i)\ge\sum_i\log q_{\hat\eta}(Y_i\mid\mathcal C_i)-\varepsilon\sum_i\Lambda_i\ge\sum_i\log q_\eta(Y_i\mid\mathcal C_i)-\varepsilon\sum_i\Lambda_i$, and the arguments of (a) give $\sum_i\E\{\mathrm H^2(p_i,q_{\tilde k,i})\}\le\log N+\frac12\KL(p\,\|\,q_\eta)+\frac\varepsilon2\sum_i\E(\Lambda_i)$. For densities $f$, $g$, and $h$, the Cauchy--Schwarz inequality gives $|\mathrm H^2(f,g)-\mathrm H^2(f,h)|=|\int f^{1/2}(h^{1/2}-g^{1/2})\,\mathrm dy|\le\sqrt2\,\mathrm H(g,h)$, so that $\mathrm H^2\{p_i,q_{\hat\eta}(\cdot\mid\mathcal C_i)\}\le\mathrm H^2(p_i,q_{\tilde k,i})+\sqrt2\,B_i\varepsilon$. Taking the infimum over $\eta$ and dividing by $n$ gives \eqref{eq:ml-covering}.

(c) The arguments of (a) and (b) apply conditionally on $V$ with $p_i=p(\cdot\mid Y_{<i},V)$. \hfill$\square$

\paragraph{Proof of \cref{prop:ml-bound}.} For $\Theta\subseteq[-R,R]^P$, a comparison of volumes gives $N(\varepsilon)\le(1+2R/\varepsilon)^P$. The bound \eqref{eq:ml-bound} thus follows from \eqref{eq:ml-covering} with $\varepsilon=1/n$ and from \eqref{eq:joint-kl}, whose first sum does not depend on $\eta$. \hfill$\square$

For a residual NVP model with fixed base-model parameters, the base-model summary $\Psi_i=(M_i^0,\log S_i^0)$ is a function of $y_N$, and the summary predictor $p(y_i\mid\Psi_i)$ is the best predictor that uses $\Psi_i$ alone.

\begin{proposition}[Summary gap]
\label{prop:summary}
Let $q$ in \cref{prop:decomposition}(a) depend on $y_N$ only through the base-model summary $\Psi_i$, with fixed base-model parameters. Then its model gap splits into
\begin{equation}
\label{eq:summary}
\E\big[-\log q(Y_i\mid\Psi_i)\big]-\E\big[-\log p(Y_i\mid Y_N)\big]=\underbrace{I(Y_i;Y_N\mid\Psi_i)}_{\text{summary gap}}+\underbrace{\E\big[\KL\big(p(\cdot\mid\Psi_i)\,\big\|\,q(\cdot\mid\Psi_i)\big)\big]}_{\text{model gap given the summary}},
\end{equation}
and both terms are non-negative. The summary gap is zero if and only if $p(\cdot\mid y_N)$ depends on $y_N$ only through $\Psi_i$, e.g., for a GP with the covariance function, the nugget, and the mean of the base model.
\end{proposition}

\paragraph{Proof of \cref{prop:summary}.} Since $\Psi_i$ is a function of $Y_N$, $p(y_i\mid y_N)$ is also the conditional density given $(Y_N,\Psi_i)$, and pointwise
\[
\log\frac{p(y_i\mid y_N)}{q(y_i\mid\Psi_i)}=\log\frac{p(y_i\mid y_N)}{p(y_i\mid\Psi_i)}+\log\frac{p(y_i\mid\Psi_i)}{q(y_i\mid\Psi_i)} .
\]
The expectation of the first term is $I(Y_i;Y_N\mid\Psi_i)\ge0$, and that of the second, after conditioning on $\Psi_i$, is $\E[\KL(p(\cdot\mid\Psi_i)\,\|\,q(\cdot\mid\Psi_i))]\ge0$. The first term is zero if and only if $Y_i$ and $Y_N$ are conditionally independent given $\Psi_i$, i.e., if $p(\cdot\mid y_N)$ depends on $y_N$ only through $\Psi_i$, for almost all $y_N$. For a GP with the covariance function, the nugget, and the mean of the base model, $p(\cdot\mid y_N)=\mathcal N(M_i^0,(S_i^0)^2)$ is a function of $\Psi_i$. \hfill$\square$

A fixed predictor whose corrections have only the input $\Psi_i$ cannot recover the summary gap, however flexible and well estimated they are, whereas corrections that also see the neighbors can. Hence, \eqref{eq:summary} separates the value of further information about the neighborhood from the value of a more flexible family, which the ablation in \cref{app:ablation} varies separately. The summary gap is determined by the data-generating process, the design, and the base-model summary, including its covariance parameters. If the base-model parameters of a residual NVP model or the correction are fitted on the field that is predicted, \eqref{eq:summary} holds conditionally on the fitted parameters $\hat\eta$, with $p(\cdot\mid Y_N,\hat\eta)$ in place of $p(\cdot\mid Y_N)$, and the comparison with the local predictor contains the term $-I(Y_i;\hat\eta\mid Y_N)$ of \eqref{eq:same-field}.

\paragraph{Information about the variance factor of the Student-$t$ process.} By \cref{prop:decomposition}(b), a model fitted on the field that is predicted can predict better than the local predictor. In the following, we quantify this for a Student-$t$ process with $\kappa$ degrees of freedom. Let $y=V^{1/2}f$, where $f$ is a zero-mean GP with correlation function $k$ and $V$ is independent of $f$ with an inverse gamma distribution with shape and scale $\kappa/2$, and let $|N|=m$. A single realization of this process has one random variance factor $V$, which a Gaussian model fitted on the whole field estimates from all observations, whereas the local predictor $p(y_i\mid y_N)$ must infer it from $m$ values. The information about $V$ that the $m$ neighbors lack is
\begin{equation}
\label{eq:t-information}
I(Y_i;V\mid Y_N)=\log\Gamma(a)-\log\Gamma(a+\tfrac12)+(a+\tfrac12)\,\psi(a+\tfrac12)-a\,\psi(a)-\tfrac12\approx\frac1{2(\kappa+m)},\quad a=\frac{\kappa+m}2,
\end{equation}
where $\psi$ denotes the digamma function. This information depends neither on the locations nor on the covariance function. For $\kappa=5$, it is $0.034$, $0.020$, and $0.011$ for $m=10$, $20$, and $40$. Since $I(Y_i;\hat\eta\mid Y_N)\le I(Y_i;V\mid Y_N)+I(Y_i;Y_R\mid Y_N,V)$, where $Y_R=Y_{O\setminus N}$ and the second term is the locality gap of the GP $f$ (shown below), a fitted model, e.g., a Gaussian model whose variance parameter estimates $V$, can predict better than the local predictor by at most the sum of these two terms. For $m=20$ and a fit that depends on the training values only, i.e., with $O$ the training locations and without the early stopping on the validation values, this sum is approximately $0.0215$ for the Student-$t$ process of \cref{app:oracle} ($\kappa=5$).

To derive \eqref{eq:t-information}, note that, given $V$, $Y_i\mid Y_N,V\sim\mathcal N(\hat f_i,V\sigma_i^2)$ with the kriging mean $\hat f_i=k_{iN}K_N^{-1}Y_N$ and variance $\sigma_i^2=1-k_{iN}K_N^{-1}k_{Ni}$ of $f$. With $Q=Y_N^TK_N^{-1}Y_N$ and $a=(\kappa+m)/2$, $V\mid Y_N$ has an inverse gamma distribution with shape $a$ and scale $(\kappa+Q)/2$, so that $\E(\log V\mid Y_N)=\log\{(\kappa+Q)/2\}-\psi(a)$, and $Y_i\mid Y_N$ follows a Student-$t$ distribution with $2a$ degrees of freedom, location $\hat f_i$, and scale $\{\sigma_i^2(\kappa+Q)/(2a)\}^{1/2}$. The entropy of a Student-$t$ distribution with $2a$ degrees of freedom and scale $\varsigma$ is $\log\varsigma+(a+\frac12)\{\psi(a+\frac12)-\psi(a)\}+\log\{(2a)^{1/2}B(a,\frac12)\}$, where $B$ denotes the beta function, and that of $\mathcal N(\hat f_i,V\sigma_i^2)$ is $\frac12\log(2\pi eV\sigma_i^2)$. Hence, $I(Y_i;V\mid Y_N)=\E\{h(Y_i\mid Y_N)-h(Y_i\mid Y_N,V)\}$, where $h$ denotes the conditional entropy given the conditioning values, and the terms in $\sigma_i$ and $Q$ cancel. With $B(a,\frac12)=\Gamma(a)\Gamma(\frac12)/\Gamma(a+\frac12)$, this gives \eqref{eq:t-information}, and the approximation follows from the expansions $\psi(x)=\log x-1/(2x)-1/(12x^2)+O(x^{-4})$ and $\log\Gamma(x)=(x-\frac12)\log x-x+\frac12\log(2\pi)+1/(12x)+O(x^{-3})$, which give $I(Y_i;V\mid Y_N)=1/(4a)+1/(48a^2)+O(a^{-3})$. Further, since $\hat\eta$ is a function of $(Y_N,Y_R)$, $I(Y_i;\hat\eta\mid Y_N)\le I(Y_i;Y_R\mid Y_N)\le I(Y_i;Y_R,V\mid Y_N)=I(Y_i;V\mid Y_N)+I(Y_i;Y_R\mid Y_N,V)$, and given $V$, $y$ is a GP whose locality gap $I(Y_i;Y_R\mid Y_N,V)$ is that of $f$, since mutual information is invariant under the scaling by $V^{1/2}$. Similarly, the locality gap of $y$ is $I(Y_i;Y_R\mid Y_N)=I(Y_i;V\mid Y_N)+I(Y_i;Y_R\mid Y_N,V)-I(Y_i;V\mid Y_O)$. \hfill$\square$

\paragraph{Mean and variance losses of Gaussian predictors.} Let $p$ be a distribution on $\mathbb R$ with mean $\mu^\star$, variance $v^\star$, and finite entropy, e.g., the local predictor $p(\cdot\mid y_N)$, and let $q=\mathcal N(\mu,\sigma^2)$. With the moment-matched Gaussian distribution $g^\star=\mathcal N(\mu^\star,v^\star)$, which is the best Gaussian approximation of $p$ \citep{cover2006}, the divergence can be written as
\begin{equation}
\label{eq:gaussian-split}
\KL(p\,\|\,q)=\KL\big(p\,\big\|\,\mathcal N(\mu^\star,v^\star)\big)+\underbrace{\frac{(\mu^\star-\mu)^2}{2\sigma^2}}_{\text{mean loss}}+\underbrace{\frac12\Big(\frac{v^\star}{\sigma^2}-1-\log\frac{v^\star}{\sigma^2}\Big)}_{\text{variance loss}} .
\end{equation}
The first term is the approximation gap of the Gaussian family, and the remaining two terms split the excess loss of a fixed Gaussian predictor (\cref{prop:decomposition}(a)) into an error of its mean and an error of its variance.

\emph{Derivation.} Since $\log g^\star$ and $\log q$ are quadratic in $y$, $\E_p[\log g^\star(Y)-\log q(Y)]$ depends on $p$ only through its first two moments and equals $\E_{g^\star}[\log g^\star-\log q]=\KL(g^\star\,\|\,q)$. Hence, $\KL(p\,\|\,q)=\KL(p\,\|\,g^\star)+\KL(g^\star\,\|\,q)$, and
\[
\KL(g^\star\,\|\,q)=\frac12\log\frac{\sigma^2}{v^\star}+\frac{v^\star+(\mu^\star-\mu)^2}{2\sigma^2}-\frac12=\frac{(\mu^\star-\mu)^2}{2\sigma^2}+\frac12\Big(\frac{v^\star}{\sigma^2}-1-\log\frac{v^\star}{\sigma^2}\Big).
\]
\hfill$\square$

\paragraph{Proof of \cref{prop:infill}.} (a) Given $W$, the value $Y(s)$ is independent of the observed values and has the density $p(\cdot\mid W(s))$, which depends on $W$ only through $W(s)$. Hence, given $(W(s),Y_O)$, $Y(s)$ has the density $p(\cdot\mid W(s))$, and for every predictor, $\E[-\log q(Y(s)\mid Y_O)\mid W(s),Y_O]=h\{p(\cdot\mid W(s))\}+\KL\{p(\cdot\mid W(s))\,\|\,q(\cdot\mid Y_O)\}$, where $h$ denotes the entropy. The divergence is non-negative, and it is at least $J_{\mathcal F}(W(s))$ for a predictor that belongs to $\mathcal F$. Taking expectations gives the first two bounds. Let $\bar\mu(w)$ denote the mean of $p(\cdot\mid w)$. Since the minimum in $J(w)$ is attained at the mean $\bar\mu(w)$ and the variance $v(w)$ of $p(\cdot\mid w)$ \citep{cover2006}, $h\{p(\cdot\mid w)\}+J(w)=\frac12\log\{2\pi e\,v(w)\}$. For a Gaussian predictor $\mathcal N(\mu,\sigma^2)$ with $\mu$ and $\sigma^2$ functions of $y_O$,
\[
\E\big[-\log q(Y(s)\mid Y_O)\mid W(s),Y_O\big]=\frac12\log(2\pi\sigma^2)+\frac{v(W(s))+\{\bar\mu(W(s))-\mu\}^2}{2\sigma^2} .
\]
If the variance $\sigma^2$ is a function of $\Upsilon$, conditioning on $\Upsilon$ gives
\[
\E[-\log q\mid \Upsilon]\ge\frac12\log(2\pi\sigma^2)+\frac{\E\{v(W(s))\mid \Upsilon\}}{2\sigma^2}\ge\frac12\log[2\pi e\,\E\{v(W(s))\mid \Upsilon\}],
\]
and subtracting $L^\star+\E[J(W(s))]=\frac12\E[\log\{2\pi e\,v(W(s))\}]$ gives the bound with $\Upsilon$. Its third term is the expectation of the non-negative variable $\log\E\{v(W(s))\mid\Upsilon\}-\E\{\log v(W(s))\mid\Upsilon\}$. Since the logarithm is strictly concave, this variable is zero almost surely if and only if $v(W(s))=\E\{v(W(s))\mid\Upsilon\}$ almost surely, i.e., if and only if $v(W(s))$ is almost surely a function of $\Upsilon$.
(b) Write $W_{\mu,s}=W_\mu(s)$, $W_{v,s}=W_v(s)$, $W_{\mu,j}=W_\mu(s_j)$, and $W_{v,j}=W_v(s_j)$ for $j\in N$, and $Y(s_j)=W_{\mu,j}+W_{v,j}^{1/2}\varepsilon_j$, where the noise variables $\varepsilon_j$ are independent of each other and of $W$ and standard normal. Since the cross term has expectation zero,
\begin{equation}
\label{eq:mean-error}
\begin{aligned}
\E[(\widehat W_\mu-W_{\mu,s})^2]&=\E\Big[\Big\{\frac1m\sum_{j\in N}(W_{\mu,j}-W_{\mu,s})\Big\}^2\Big]+\frac1{m^2}\sum_{j\in N}\E(W_{v,j})\\
&\le\frac1m\sum_{j\in N}\E[(W_{\mu,j}-W_{\mu,s})^2]+\frac{v_+}m\le c_\mu\,r^{2\alpha_\mu}+\frac{v_+}m .
\end{aligned}
\end{equation}
For the variance, let $X_j=W_{\mu,s}+W_{v,s}^{1/2}\varepsilon_j$, $j\in N$. These variables combine the latent values of $s$ with the noise of the neighbors. Since $|v^{1/2}-v'^{1/2}|\le|v-v'|/(2v_-^{1/2})$ for $v,v'\ge v_-$,
\begin{equation}
\label{eq:coupling}
\E[\{Y(s_j)-X_j\}^2]=\E[(W_{\mu,j}-W_{\mu,s})^2]+\E[(W_{v,j}^{1/2}-W_{v,s}^{1/2})^2]\le D_r,\quad D_r=c_\mu\,r^{2\alpha_\mu}+\frac{c_v\,r^{2\alpha_v}}{4v_-} .
\end{equation}
For $x\in\mathbb R^m$, let $T(x)$ denote the variance of $x_1,\ldots,x_m$ with the divisor $m$, clipped to $[v_-,v_+]$, so that $\widehat W_v=T(Y_N)$. The standard deviation with the divisor $m$ is the norm of the centered vector divided by $m^{1/2}$ and thus Lipschitz continuous in $x$ with constant $m^{-1/2}$, and $t\mapsto\min\{v_+,\max(v_-,t^2)\}$ is Lipschitz continuous on $[0,\infty)$ with constant $2v_+^{1/2}$. Hence, $|T(y)-T(x)|^2\le4v_+\|y-x\|^2/m$, and $\E[\{T(Y_N)-T(X_N)\}^2]\le4v_+D_r$ by \eqref{eq:coupling}. The variance of the $X_j$ with the divisor $m$ equals $W_{v,s}\chi/m$, where $\chi$ is independent of $W$ and has a chi-squared distribution with $m-1$ degrees of freedom, so that $\E\{(\chi/m-1)^2\}=(2m-1)/m^2$. Since clipping to $[v_-,v_+]$ does not increase the distance to $W_{v,s}$, $\E[\{T(X_N)-W_{v,s}\}^2]\le v_+^2(2m-1)/m^2$, and therefore
\[
\E[(\widehat W_v-W_{v,s})^2]\le8v_+D_r+\frac{4v_+^2}m .
\]
For $\sigma_1^2,\sigma_2^2\ge\sigma_-^2>0$ and $x=\sigma_1^2/\sigma_2^2$, a second-order expansion of $x-1-\log x$ in $\sigma_1^2$ around $\sigma_2^2$ gives
\begin{equation}
\label{eq:normal-kl}
\begin{aligned}
\KL\big\{\mathcal N(\mu_1,\sigma_1^2)\,\big\|\,\mathcal N(\mu_2,\sigma_2^2)\big\}&=\frac{(\mu_1-\mu_2)^2}{2\sigma_2^2}+\frac12(x-1-\log x)\\
&\le\frac{(\mu_1-\mu_2)^2}{2\sigma_-^2}+\frac{(\sigma_1^2-\sigma_2^2)^2}{4\sigma_-^4}.
\end{aligned}
\end{equation}
Given $(W(s),Y_N)$, $Y(s)\sim\mathcal N(W_{\mu,s},W_{v,s})$, and $q$ depends only on $Y_N$, so that $\E[-\log q(Y(s)\mid Y_N)]-L^\star=\E[\KL\{\mathcal N(W_{\mu,s},W_{v,s})\,\|\,\mathcal N(\widehat W_\mu,\widehat W_v)\}]$, which is at most $\E[(\widehat W_\mu-W_{\mu,s})^2]/(2v_-)+\E[(\widehat W_v-W_{v,s})^2]/(4v_-^2)$ by \eqref{eq:normal-kl}. Together, these give the bound. For $W_v(s)=\tau^2$ and $q=\mathcal N(\widehat W_\mu,\tau^2)$, the divergence is $(\widehat W_\mu-W_{\mu,s})^2/(2\tau^2)$, and \eqref{eq:mean-error} with $v_+=\tau^2$ gives the bound for homoscedastic noise. The expected approximation gap of the Gaussian family is at most $\E[\KL(p(\cdot\mid Y_N)\,\|\,q(\cdot\mid Y_N))]=\E[-\log q(Y(s)\mid Y_N)]-\E[-\log p(Y(s)\mid Y_N)]$, which is at most $\E[-\log q(Y(s)\mid Y_N)]-L^\star$ by (a). Finally, since $q$ uses only observed values, (a) and the optimality of the full-information predictor give
\[
0\le\E[-\log p(Y(s)\mid Y_O)]-L^\star\le\E[-\log q(Y(s)\mid Y_N)]-L^\star,
\]
and the bound on the right-hand side tends to zero if $m\to\infty$ and $r\to0$. \hfill$\square$

\paragraph{Approximation gap for a fixed number of neighbors.} Let $W_v(s)=\tau^2$ in \cref{prop:infill}(b), and let the conditional distribution of $W_\mu(s)$ given $Y_N=y_N$ have a density with finite variance $V_N$ and finite entropy. Then the Kullback--Leibler divergence of $p(\cdot\mid y_N)$ from the Gaussian distribution with the same mean and variance, i.e., the approximation gap of the Gaussian family for given $y_N$, is at most $J_{W_\mu}(y_N)\,V_N/(V_N+\tau^2)$, where $J_{W_\mu}(y_N)$ is the Kullback--Leibler divergence of this conditional distribution of $W_\mu(s)$ from the Gaussian distribution with the same mean and variance. By \cref{prop:infill}(b), this gap is, in expectation, at most $1/(2m)$ for $r\to0$. \emph{Proof.} Write $\varepsilon$ for the noise of the observation at $s$, which is $\mathcal N(0,\tau^2)$ and independent of $W$ and of the other observations. Given $Y_N=y_N$, $Y(s)=W_\mu(s)+\varepsilon$ is the sum of two independent variables, $W_\mu(s)$ with its conditional distribution given $y_N$ and $\varepsilon$. For a variable $X$ with variance $\sigma^2$ and a density, let $P(X)=\exp\{2h(X)\}/(2\pi e)$ denote its entropy power, so that its Kullback--Leibler divergence from the Gaussian distribution with the same mean and variance is $\frac12\log\{\sigma^2/P(X)\}$. By the entropy power inequality $P(X+Z)\ge P(X)+P(Z)$ for independent $X$ and $Z$ \citep[Chapter~17]{cover2006}, the conditional entropy power of $Y(s)$ given $y_N$ is at least $V_N\exp\{-2J_{W_\mu}(y_N)\}+\tau^2$. With $\rho=V_N/(V_N+\tau^2)$, the divergence of $p(\cdot\mid y_N)$ from the Gaussian distribution with the same mean and variance $V_N+\tau^2$ is thus at most $-\frac12\log[\rho\exp\{-2J_{W_\mu}(y_N)\}+1-\rho]\le\rho J_{W_\mu}(y_N)$ by the concavity of the logarithm. \hfill$\square$

The remainder of this section proves \cref{thm:consistency}. \Cref{lem:mixture} shows that the approximation gaps $J_K$ of the normal mixture families vanish as $K$ grows, \cref{lem:charfun} that bounded functions of the responses identify the variance of the process \eqref{eq:location-scale} without knowledge of its mean, and \cref{lem:base} that the kriging mean and variance of a GP with fixed covariance parameters converge to the latent mean and to the nugget under infill. \Cref{prop:mixture-bounds} then gives the bounds for (a) and (b) of the theorem, and \cref{prop:rate} those for (c).

\begin{lemma}[Approximation by normal mixtures]
\label{lem:mixture}
Let $p$ be a density on $\mathbb R$ with finite variance and finite entropy, let $\mathcal F_K$ denote the family of the mixtures of $K$ normal distributions, and let $J_K=\inf_{q\in\mathcal F_K}\KL(p\,\|\,q)$. Then $J_K$ is finite and non-increasing in $K$, and $J_K\to0$ as $K\to\infty$.
\end{lemma}

\paragraph{Proof of \cref{lem:mixture}.} Since $\mathcal F_K\subseteq\mathcal F_{K+1}$, $J_K$ is non-increasing in $K$. Further, $J_1\le\KL(p\,\|\,\varphi)<\infty$ for the standard normal density $\varphi$, since $p$ has finite entropy and variance. Let $X$ have the density $p$, let $X_j$, $j\ge1$, be variables with finitely many values that converge to $X$ in distribution, and let $\varphi_h$ denote the density of $\mathcal N(0,h^2)$. For $h>0$, the density $k_{h,j}(x)=\E\{\varphi_h(x-X_j)\}$ is a finite normal mixture, and since $\varphi_h$ is bounded and continuous, $k_{h,j}(x)\to\E\{\varphi_h(x-X)\}=(p*\varphi_h)(x)$ for every $x$ as $j\to\infty$, and hence in $L^1$ by Scheff\'e's lemma. Since $p*\varphi_h\to p$ in $L^1$ as $h\to0$, there are finite normal mixtures $k_l$, $l\ge1$, with $\int|k_l-p|\,\mathrm dx\le2^{-l}$, which thus converge to $p$ almost everywhere. For $0<\epsilon<1$, $q_l=(1-\epsilon)k_l+\epsilon\varphi$ is a finite normal mixture with $q_l\ge\epsilon\varphi$, so that $p\log(p/q_l)\le p\log\{p/(\epsilon\varphi)\}$, which is integrable. Fatou's lemma, applied to the differences of the two sides, therefore gives
\[
\limsup_{l\to\infty}\KL(p\,\|\,q_l)\le\int p\log\frac p{(1-\epsilon)p+\epsilon\varphi}\,\mathrm dx\le-\log(1-\epsilon).
\]
Since $\epsilon$ is arbitrary and $J_K$ is non-increasing, $J_K\to0$. \hfill$\square$

\begin{lemma}[Identification of the variance]
\label{lem:charfun}
Let $\varepsilon$ be a random variable with mean zero and variance one and the characteristic function $\chi(t)=\E\{\exp(\mathrm it\varepsilon)\}$, and let $0<v_-\le v_+<\infty$. There is an $\omega\in(0,1]$ such that $r(v)=|\chi(\omega v^{1/2})|$ is differentiable with $\omega^2/4\le-r'(v)\le\omega^2$ for $v\in[v_-,v_+]$. For $Y=w+v^{1/2}\varepsilon$ with $w\in\mathbb R$ and $v\in[v_-,v_+]$, the vector $\E\{(\cos\omega Y,\sin\omega Y)\}$ has the norm $r(v)$.
\end{lemma}

\paragraph{Proof of \cref{lem:charfun}.} Let $\varepsilon'$ be an independent copy of $\varepsilon$ and $\Delta=\varepsilon-\varepsilon'$, so that $\E(\Delta^2)=2$ and $F(t)=|\chi(t)|^2=\E\{\cos(t\Delta)\}$. Then $F(t)\ge1-t^2$ because $\cos x\ge1-x^2/2$, and $F'(t)=-\E\{\Delta\sin(t\Delta)\}$ with $F'(t)/t\to-2$ as $t\to0$ by dominated convergence, since $|\Delta\sin(t\Delta)/t|\le\Delta^2$. Hence, there is a $t_0\in(0,1/2]$ such that $-3t\le F'(t)\le-t$ and $3/4\le F(t)\le1$ for $0<t\le t_0$. Let $\omega=\min(1,t_0/v_+^{1/2})$. For $v\in[v_-,v_+]$, $t=\omega v^{1/2}\le t_0$ and $r'(v)=\omega^2F'(t)/\{4tF(t)^{1/2}\}$, which lies between $-3^{1/2}\omega^2/2$ and $-\omega^2/4$. Finally, $\E\{\exp(\mathrm i\omega Y)\}=\exp(\mathrm i\omega w)\,\chi(\omega v^{1/2})$ has the absolute value $r(v)$. \hfill$\square$

\begin{lemma}[Kriging mean and variance of the base model]
\label{lem:base}
Consider the process \eqref{eq:location-scale} with $W_v\le v_+$, a location $s\in\mathcal D$, and $m\ge1$ further locations $s_j\in\mathcal D$, $j\in N$, within distance $r$ of $s$. Let $k_0(\cdot,\cdot)$ be a covariance function on $\mathcal D$ and $\tau_0>0$ such that the following holds with the constants $c_\mu$ and $\alpha_\mu$ of \cref{prop:infill}(b) and a constant $C_0$.
\begin{enumerate}
\item[(B1)] $\sup_{t\in\mathcal D}k_0(t,t)<\infty$.
\item[(B2)] $k_0(t,t)+k_0(t',t')-2k_0(t,t')\le c_\mu\|t-t'\|^{2\alpha_\mu}$ for all $t,t'\in\mathcal D$.
\item[(B3)] For every finite set $\mathcal T\subset\mathcal D$ of locations, $(\E\{W_\mu(t)W_\mu(t')\})_{t,t'\in\mathcal T}\preceq C_0\,(k_0(t,t'))_{t,t'\in\mathcal T}$ in the Loewner order.
\end{enumerate}
Let $M^0=A_{sN}Y_N$ and $(S^0)^2=\tau_0^2+k_0(s,s)-A_{sN}k_{Ns}$ be the kriging mean and variance \eqref{eq:backbone} of $Y(s)$ given the responses $Y_N$ at the locations $s_j$, $j\in N$, under a GP with mean zero, the covariance function $k_0$, and the nugget $\tau_0^2$, i.e., with the kriging weights $A_{sN}=k_{sN}K_N^{-1}$, $K_N=(k_0(s_j,s_l))_{j,l\in N}+\tau_0^2I$, and $k_{sN}=k_{Ns}^T=(k_0(s,s_j))_{j\in N}$. Then
\[
\begin{aligned}
0\le(S^0)^2-\tau_0^2&\le\min\Big\{k_0(s,s),\,c_\mu\,r^{2\alpha_\mu}+\frac{\tau_0^2}m\Big\},\\
\E\big[\{M^0-W_\mu(s)\}^2\big]&\le\max\Big(C_0,\frac{v_+}{\tau_0^2}\Big)\big\{(S^0)^2-\tau_0^2\big\}.
\end{aligned}
\]
\end{lemma}

\paragraph{Proof of \cref{lem:base}.} Let $Z$ be a random field with mean zero and the covariance function $k_0$, and for $b\in\mathbb R^{1\times m}$, let $\Gamma(b)=\E[\{Z(s)-bZ_N\}^2]+\tau_0^2\|b\|^2$, the mean squared error of the prediction $b(Z_N+e)$ of $Z(s)$ with noise $e$ of variance $\tau_0^2I$ that is independent of $Z$. The kriging weights $A_{sN}$ minimize $\Gamma$, and the minimum is the kriging variance $(S^0)^2-\tau_0^2$ of $Z(s)$. With equal weights $1/m$, $\Gamma$ is at most $m^{-1}\sum_{j\in N}\E[\{Z(s)-Z(s_j)\}^2]+\tau_0^2/m\le c_\mu\,r^{2\alpha_\mu}+\tau_0^2/m$ by Jensen's inequality and (B2), and $\Gamma(0)=k_0(s,s)$. Further, $M^0-W_\mu(s)=A_{sN}W_{\mu,N}-W_\mu(s)+\sum_{j\in N}A_{sj}W_v(s_j)^{1/2}\varepsilon(s_j)$ with $W_{\mu,N}=(W_\mu(s_j))_{j\in N}$. Since the noise variables are independent of $W$ and of each other with mean zero and variance one, (B3) for the locations $s$ and $s_j$, $j\in N$, gives
\[
\begin{aligned}
\E\big[\{M^0-W_\mu(s)\}^2\big]&=\E\big[\{W_\mu(s)-A_{sN}W_{\mu,N}\}^2\big]+\sum_{j\in N}A_{sj}^2\,\E\{W_v(s_j)\}\\
&\le C_0\,\E\big[\{Z(s)-A_{sN}Z_N\}^2\big]+v_+\|A_{sN}\|^2,
\end{aligned}
\]
which is at most $\max(C_0,v_+/\tau_0^2)\,\Gamma(A_{sN})$. \hfill$\square$

Condition (B3) holds with $C_0=1$ for $k_0(t,t')=\E\{W_\mu(t)W_\mu(t')\}$, regardless of the distribution of $W_\mu$. It also holds if $W_\mu$ is stationary with mean zero and a spectral density that is at most $C_0$ times that of a stationary covariance function $k_0$, since the quadratic forms of the two matrices are the integrals of the same non-negative function with respect to these spectral densities. For Mat\'ern covariance functions, the ratio of the spectral densities is bounded for all ranges and variances if the smoothness $\nu_0$ of $k_0$ is at most that of the covariance function of $W_\mu$, and (B2) holds with $\alpha_\mu=\min(\nu_0,1)$ if $\nu_0\ne1$.

In the following, we write $C$ for constants that do not depend on $n$, $m$, and the number of components and can differ between occurrences, $S$ for the training locations, $\varepsilon_i$ for the noise variable of $Y_i$, $\rho_n$ for the quantity defined in \cref{thm:consistency}(c), $\alpha=\min(\alpha_\mu,\alpha_v)$, $\beta=2\alpha/d$, $m_i=\min(m,i-1)$, $W_{\mu,i}=W_\mu(s_i)$, $W_{v,i}=W_v(s_i)$, $W_{\mu,s}=W_\mu(s)$, and $W_{v,s}=W_v(s)$ for the new location $s$, $P_{w,v}$ for the distribution of $w+v^{1/2}\varepsilon$ with $\varepsilon\sim p_\varepsilon$, $P_i^W=P_{W_{\mu,i},W_{v,i}}$, $P_s^W=P_{W_{\mu,s},W_{v,s}}$, and
\[
Q_\eta(u,\sigma,z)=\sum_{k=1}^K\pi_{\eta,k}(z)\,\mathcal N\big(u+\sigma f_{\eta,k}(z),\,\sigma^2\exp\{2g_{\eta,k}(z)\}\big),\quad u\in\mathbb R,\ \sigma>0,\ z\in\mathbb R^{2+d_\phi},
\]
so that $q_\eta(\cdot\mid\mathcal C_i)=Q_\eta(\widetilde M_i^0,\widetilde S_i^0,z_{\eta,i})$. We use the same symbol for a distribution and its density. For the kernel-free models, let $\tau_0=\tau_+=1$, and for the residual models, let $\tau_+^2=\tau_0^2+\sup_{t\in\mathcal D}k_0(t,t)$, so that $\tau_0\le \widetilde S_i^0\le\tau_+$ by \cref{lem:base}. Let $\bar\phi_\eta(v)=\E\{\phi_\eta(0,v^{1/2}\varepsilon/\tau_0)\}$ with $\varepsilon\sim p_\varepsilon$ denote the mean embedding of a neighbor without offset whose standardized residual is $v^{1/2}\varepsilon/\tau_0$, and let $\bar z_\eta(w,v)=(w,\log\tau_0,\bar\phi_\eta(v))$, $\bar z_{\eta,i}=\bar z_\eta(W_{\mu,i},W_{v,i})$, and $\bar z_{\eta,s}=\bar z_\eta(W_{\mu,s},W_{v,s})$. Further, $\widetilde M_s^0$, $\widetilde S_s^0$, and $z_{\eta,s}$ denote the values of $\widetilde M_i^0$, $\widetilde S_i^0$, and $z_{\eta,i}$ for the conditioning set $\mathcal C(s)$ of the new location. For the first location, whose conditioning set is empty, $\widetilde M_1^0=0$ and $\bar\phi_{\eta,1}=0$. The independence of $W$ from the locations and the noise variables in \cref{thm:consistency} is understood as follows: $W(t)=w(U,t)$ with a jointly measurable function $w$ and a random element $U$ that is independent of the locations and the noise variables, and conditioning on $W$ means conditioning on $U$.

\begin{proposition}[Bounds for models with normal mixtures]
\label{prop:mixture-bounds}
Consider the process, the training locations, the new location, $\widetilde M_i^0$ and $\widetilde S_i^0$, and the maximizer $\hat\eta$ of the log-likelihood of \cref{thm:consistency} for $n\ge2$, $1\le m\le n$, and kernel-free or residual models \eqref{eq:sieve} with $K$ components. Assume that there are constants $F$ and $L$, which do not depend on $n$, and $F_n$, $g_{n,-}\le g_{n,+}$, and $L_n$ such that the following holds for all $\eta\in\Theta_n$ and $k=1,\ldots,K$.
\begin{enumerate}
\item[(C1)] $\|\phi_\eta(0,0)\|\le F$, the embedding $\phi_\eta$ is Lipschitz continuous in its arguments with constant $L$ with respect to the Euclidean norm, and $\phi_\eta(u,y)$ is Lipschitz continuous in $\eta$ with constant $L$ with respect to the maximum norm for all $u$ and $y$.
\item[(C2)] $|f_{\eta,k}|\le F_n$ and $g_{n,-}\le g_{\eta,k}\le g_{n,+}$, and $\log\pi_{\eta,k}$, $f_{\eta,k}$, and $g_{\eta,k}$ are Lipschitz continuous in their argument with constant $L_n$ with respect to the Euclidean norm and, for every value of the argument, in $\eta$ with constant $L_n$ with respect to the maximum norm.
\end{enumerate}
Let $D_n=1+|g_{n,-}|+|g_{n,+}|+(1+F_n^2)\exp(-2g_{n,-})$, $T_n=(1+L_n)D_n$, $e_n=\{1+P_n\log(1+2R_nnT_n)\}/n$, and let
\[
a_n=\inf_{\eta\in\Theta_n}\E\big[\KL\big\{P_s^W\,\big\|\,Q_\eta\big(W_{\mu,s},\tau_0,\bar z_{\eta,s}\big)\big\}\big]
\]
denote the approximation error of the models when $\widetilde M_i^0$, $\widetilde S_i^0$, and the inputs of the networks are replaced by their limits under infill. There is a constant $C$ that does not depend on $n$, $m$, $K$, and, given $F$ and $L$, the sets $\Theta_n$ such that, if $\rho_n\le1$ and $e_n\le1$,
\begin{align}
\frac1n\sum_{i=1}^n\E\big[\mathrm H^2\big\{p(\cdot\mid Y_{<i}),\,q_{\hat\eta}(\cdot\mid\mathcal C_i)\big\}\big]&\le\frac{a_n}2+C\big(T_n\rho_n^{1/2}+e_n\big),\label{eq:mix-train}\\
J_K\le\E\big[-\log q_{\hat\eta}(Y(s)\mid\mathcal C(s))\big]-L^\star&\le a_n+C\,T_n\big(\rho_n^{1/2}+e_n^{1/2}+e_n^{1-2/\gamma}\big),\label{eq:mix-new}
\end{align}
and $a_n\ge J_K$. Consequently, (a) and (b) of \cref{thm:consistency} hold for $K=K_n$ and $m=m_n$ under the following two conditions.
\begin{enumerate}
\item[(C3)] $T_n\,(\rho_n^{1/2}+e_n^{1/2}+e_n^{1-2/\gamma})\to0$.
\item[(C4)] $a_n-J_{K_n}\to0$.
\end{enumerate}
\end{proposition}

\paragraph{Proof of \cref{prop:mixture-bounds}.} \emph{Conditioning sets.} Let $r_i$ denote the largest distance from $s_i$ to a location of its conditioning set, $i\ge2$. The bound \eqref{eq:mean-error} uses only that the noise has mean zero and variance one. Given $S$, this bound for the kernel-free models and \cref{lem:base} for the residual models give $\E\{(\widetilde M_i^0-W_{\mu,i})^2\mid S\}+(\widetilde S_i^0-\tau_0)^2\le C(r_i^{2\alpha_\mu}+1/m_i)$, where $\widetilde S_i^0$ depends only on $S$ and $(\widetilde S_i^0-\tau_0)^2\le(\widetilde S_i^0)^2-\tau_0^2$. For a location $x\in\mathcal D$, let $\varrho$ be the distance from $x$ to the $k$-th nearest of $t$ independent locations with the distribution of the training locations. Since their density is bounded away from zero, the probability that such a location lies within distance $r$ of $x$ is at least $a_dr^d$ for all $r\le d^{1/2}$ with a constant $a_d>0$, and for $r=\varrho$, this probability has a beta distribution with parameters $k$ and $t-k+1$, whose second moment is at most $2(k/t)^2$. Since $\beta\le2$, Jensen's inequality gives $\E(\varrho^{2\alpha})\le C(k/t)^\beta$. Hence,
\[
\begin{aligned}
\frac1n\sum_{i=2}^n\E\big(r_i^{2\alpha}\big)&\le\frac Cn\sum_{t=1}^{n-1}\Big\{\frac{\min(m,t)}t\Big\}^\beta\le C\Big(\frac mn+\frac{m^\beta}n\sum_{t=m+1}^{n-1}t^{-\beta}\Big)\le C\rho_n,\\
\frac1n\sum_{i=2}^n\frac1{m_i}&\le\frac{1+\log m}n+\frac1m\le C\rho_n .
\end{aligned}
\]
With $\widetilde M_1^0=0$, $\E(W_{\mu,1}^2)\le C$, and $\widetilde S_1^0\le\tau_+$ for $i=1$, and with $t=n$ and $k=m$ for the new location,
\begin{equation}
\label{eq:neighbor-means}
\frac1n\sum_{i=1}^n\E\big[(\widetilde M_i^0-W_{\mu,i})^2+(\widetilde S_i^0-\tau_0)^2\big]\le C\rho_n,\quad\E\big[(\widetilde M_s^0-W_{\mu,s})^2+(\widetilde S_s^0-\tau_0)^2\big]\le C\rho_n .
\end{equation}
For $i\ge2$ and $j\in N(i)$, let $X_j=W_{\mu,i}+W_{v,i}^{1/2}\varepsilon_j$ and $\tilde\varepsilon_j=(X_j-W_{\mu,i})/\tau_0$. The standardized residual $(Y_j-\widetilde M_i^0)/\widetilde S_i^0$ equals $\tilde\varepsilon_j+\{Y_j-X_j+W_{\mu,i}-\widetilde M_i^0+\tilde\varepsilon_j(\tau_0-\widetilde S_i^0)\}/\widetilde S_i^0$. By (C1) and $\widetilde S_i^0\ge\tau_0$, $\|\phi_\eta(s_j-s_i,(Y_j-\widetilde M_i^0)/\widetilde S_i^0)-\phi_\eta(0,\tilde\varepsilon_j)\|\le L\{r_i+(|Y_j-X_j|+|\widetilde M_i^0-W_{\mu,i}|+|\tilde\varepsilon_j||\widetilde S_i^0-\tau_0|)/\tau_0\}$, where $\E\{(Y_j-X_j)^2\mid S\}\le C\,r_i^{2\alpha}$ by \eqref{eq:coupling} and $\E(\tilde\varepsilon_j^2\mid S)\le v_+/\tau_0^2$. Given $(W,S)$, the variables $\tilde\varepsilon_j$, $j\in N(i)$, are independent with the distribution function $G$ of $W_{v,i}^{1/2}\varepsilon/\tau_0$ for $\varepsilon\sim p_\varepsilon$. Let $\widehat G$ denote their empirical distribution function. Since $\phi_\eta(0,\cdot)$ is Lipschitz continuous with constant $L$, integration by parts gives $\|m_i^{-1}\sum_{j\in N(i)}\phi_\eta(0,\tilde\varepsilon_j)-\bar\phi_\eta(W_{v,i})\|\le L\int|\widehat G(t)-G(t)|\,\mathrm dt$ for all $\eta\in\Theta_n$, and by Minkowski's integral inequality, the second moment of this integral given $(W,S)$ is at most $m_i^{-1}(\int[G(t)\{1-G(t)\}]^{1/2}\,\mathrm dt)^2\le C/m_i$. The last integral equals $(W_{v,i}^{1/2}/\tau_0)\int[G_\varepsilon(t)\{1-G_\varepsilon(t)\}]^{1/2}\,\mathrm dt$ with the distribution function $G_\varepsilon$ of the noise, and this integral is finite because $G_\varepsilon(t)\{1-G_\varepsilon(t)\}$ is at most of order $|t|^{-\gamma}$ for $|t|\to\infty$ by Markov's inequality and $\gamma>2$. Let
\[
\Xi_i=\sup_{\eta\in\Theta_n}\|z_{\eta,i}-\bar z_{\eta,i}\|,\quad\Xi_s=\sup_{\eta\in\Theta_n}\|z_{\eta,s}-\bar z_{\eta,s}\| .
\]
With $r_i^2\le C\,r_i^{2\alpha}$ and $|\log \widetilde S_i^0-\log\tau_0|\le|\widetilde S_i^0-\tau_0|/\tau_0$, it follows that $\E(\Xi_i^2\mid S)\le C(r_i^{2\alpha}+1/m_i)$ for $i\ge2$. For $i=1$, $\E(\Xi_1^2)\le C$ by (C1). With the same arguments for the new location,
\begin{equation}
\label{eq:neighbor-stability}
\frac1n\sum_{i=1}^n\E\big(\Xi_i^2\big)\le C\rho_n,\quad\E\big(\Xi_s^2\big)\le C\rho_n .
\end{equation}
Given $(W,S)$, $\widetilde M_i^0$ and $\Xi_i$ depend only on the noise of the predecessors of location $i$ and are thus independent of $\varepsilon_i$. Likewise, $\widetilde M_s^0$ and $\Xi_s$ are independent of the noise of the new location given $W$, $s$, and $S$.

\emph{Mixture densities.} Let $q$ be the density of $\sum_{k=1}^K\pi_k\,\mathcal N(u+\sigma f_k,\sigma^2e^{2g_k})$ with weights $\pi_k>0$, $|f_k|\le F_n$, $g_{n,-}\le g_k\le g_{n,+}$, and $\tau_0\le\sigma\le\tau_+$, let $x=y-u$, and let $\varpi_k$ denote the conditional probability of component $k$ given the value $y$. Every component density at $y$ lies between $(2\pi)^{-1/2}\tau_+^{-1}\exp\{-g_{n,+}-(|x|+\tau_+F_n)^2e^{-2g_{n,-}}/(2\tau_0^2)\}$ and $(2\pi)^{-1/2}\tau_0^{-1}\exp(-g_{n,-})$, so that
\begin{equation}
\label{eq:mix-envelope}
|\log q(y)|\le C\,D_n(1+x^2).
\end{equation}
With $x_k=(x-\sigma f_k)e^{-g_k}/\sigma$, the derivatives of $\log q(y)$ with respect to $f_k$ and $g_k$ are $\varpi_kx_ke^{-g_k}$ and $\varpi_k(x_k^2-1)$, respectively. The derivative with respect to $u$ is the sum of $\varpi_kx_ke^{-g_k}/\sigma$ over $k$, and the derivative with respect to $\sigma$ is $-1/\sigma$ plus the sum of $\varpi_kx_ke^{-g_k}x/\sigma^2$ over $k$. If the weights are $\pi_k=\exp(\lambda_k)/\sum_l\exp(\lambda_l)$, the derivative with respect to $\lambda_k$ is $\varpi_k-\pi_k$. Since $|x_k|\le C(|x|+F_n)e^{-g_{n,-}}$, the sums over $k$ of the absolute values of the derivatives with respect to $f_k$, $g_k$, and $\lambda_k$ are at most $C(|x|+F_n)e^{-2g_{n,-}}$, $1+C(|x|+F_n)^2e^{-2g_{n,-}}$, and $2$, respectively. The first of these bounds also holds for the derivative with respect to $u$, and the derivative with respect to $\sigma$ is at most $C\{1+(|x|+F_n)|x|e^{-2g_{n,-}}\}$ in absolute value. Let $q'$ be a second such density with the same $u$ and the parameters $\pi_k'$, $f_k'$, $g_k'$, and $\sigma'$, and let $\delta$ be the largest of the differences $|\log\pi_k-\log\pi_k'|$, $|f_k-f_k'|$, $|g_k-g_k'|$, and $|\sigma-\sigma'|$. Integrating the derivatives along the segment between the parameters $(\log\pi_k,f_k,g_k)_k$, $\sigma$ and $(\log\pi_k',f_k',g_k')_k$, $\sigma'$, with $\lambda_k$ in the role of the log weights, and along the segment between $u$ and $u+\Delta$ gives
\begin{align}
|\log q(y)-\log q'(y)|&\le C\,D_n(1+x^2)\,\delta,\label{eq:mix-lipschitz}\\
|\log q(y)-\log q^\Delta(y)|&\le C\,e^{-2g_{n,-}}\{|\Delta|(|x|+F_n)+\Delta^2\},\label{eq:mix-shift}
\end{align}
where $q^\Delta$ denotes the density with $u+\Delta$ in place of $u$. Moreover, the divergence of $q$ from $q'$ is at most that of the joint distributions of the component and the value, $\KL(q\,\|\,q')\le\sum_k\pi_k\log(\pi_k/\pi_k')+\sum_k\pi_k\KL\{\mathcal N(u+\sigma f_k,\sigma^2e^{2g_k})\,\|\,\mathcal N(u+\sigma'f_k',\sigma'^2e^{2g_k'})\}$. The first sum is at most $\delta^2/2$, since it is the remainder of a first-order expansion of $\lambda\mapsto\log\sum_k\exp(\lambda_k)$, whose second derivative in a direction is the variance of the components of this direction under the weights. For $\delta\le1$, every divergence in the second sum is at most $C\,D_n\delta^2$, since the means differ by at most $(\tau_++F_n)\delta$ and the logarithms of the variances by at most $C\delta$. With $\mathrm H^2\le\frac12\KL$ and $\mathrm H\le1$,
\begin{equation}
\label{eq:mix-hellinger}
\mathrm H(q,q')\le C\,D_n\,\delta .
\end{equation}

\emph{Parameters.} By (C1), $\|z_{\eta,i}-z_{\eta',i}\|\le L\|\eta-\eta'\|_\infty$ and $\|\bar z_\eta(w,v)-\bar z_{\eta'}(w,v)\|\le L\|\eta-\eta'\|_\infty$ for all $\eta,\eta'\in\Theta_n$. By (C2), the values of $\log\pi_{\eta,k}$, $f_{\eta,k}$, and $g_{\eta,k}$ at $z_{\eta,i}$ thus differ from those of $\log\pi_{\eta',k}$, $f_{\eta',k}$, and $g_{\eta',k}$ at $z_{\eta',i}$ by at most $L_n(1+L)\|\eta-\eta'\|_\infty$, and the same holds at $\bar z_\eta(w,v)$ and $\bar z_{\eta'}(w,v)$. By \eqref{eq:mix-lipschitz} and \eqref{eq:mix-hellinger}, the Lipschitz conditions of \cref{prop:ml-bound} hold with $\Lambda_i=C\,T_n\{1+(Y_i-\widetilde M_i^0)^2\}$ and $B_i=C\,T_n$, and $\E(\Lambda_i)\le C\,T_n$ since $\E\{(Y_i-\widetilde M_i^0)^2\}\le C$. Let $\eta_1,\ldots,\eta_{N_n}\in\Theta_n$ be the centers of a cover of $\Theta_n$ by balls of radius $1/(nT_n)$ in the maximum norm with $N_n\le(1+2R_nnT_n)^{P_n}$, so that $\{1+\log(2N_n)\}/n\le2e_n$.

\emph{Limits of the inputs.} Let $\ell_{\eta,i}$ and $\bar\ell_{\eta,i}$ denote the negative log densities of $Q_\eta(\widetilde M_i^0,\widetilde S_i^0,z_{\eta,i})$ and of $Q_\eta(W_{\mu,i},\tau_0,\bar z_{\eta,i})$ at $Y_i$, and $\ell_{\eta,s}$ and $\bar\ell_{\eta,s}$ those of $Q_\eta(\widetilde M_s^0,\widetilde S_s^0,z_{\eta,s})$ and of $Q_\eta(W_{\mu,s},\tau_0,\bar z_{\eta,s})$ at $Y(s)$. By \eqref{eq:mix-lipschitz} with $u=W_{\mu,i}$ and $x=W_{v,i}^{1/2}\varepsilon_i$, (C2), and $|\widetilde S_i^0-\tau_0|\le\tau_+\Xi_i$, and by \eqref{eq:mix-shift} with $\Delta=\widetilde M_i^0-W_{\mu,i}$,
\[
\sup_{\eta\in\Theta_n}|\ell_{\eta,i}-\bar\ell_{\eta,i}|\le C\,e^{-2g_{n,-}}\big\{|\widetilde M_i^0-W_{\mu,i}|\big(|\varepsilon_i|+F_n\big)+(\widetilde M_i^0-W_{\mu,i})^2\big\}+C\,T_n(1+\varepsilon_i^2)\,\Xi_i .
\]
Since $\widetilde M_i^0$ and $\Xi_i$ are independent of $\varepsilon_i$ given $(W,S)$, $|\widetilde M_i^0-W_{\mu,i}|\le\Xi_i$, and $e^{-2g_{n,-}}(1+F_n)\le2D_n$, the expectation of the right-hand side is at most $C\,T_n[\{\E(\Xi_i^2)\}^{1/2}+\E(\Xi_i^2)]$. With \eqref{eq:neighbor-stability}, Jensen's inequality, $\rho_n\le1$, and the same arguments for the new location,
\begin{equation}
\label{eq:mix-inputs}
\frac1n\sum_{i=1}^n\E\Big(\sup_{\eta\in\Theta_n}|\ell_{\eta,i}-\bar\ell_{\eta,i}|\Big)\le C\,T_n\rho_n^{1/2},\quad\E\Big(\sup_{\eta\in\Theta_n}|\ell_{\eta,s}-\bar\ell_{\eta,s}|\Big)\le C\,T_n\rho_n^{1/2}.
\end{equation}

\emph{Uniform law of large numbers.} Given $W$, the pairs $(s_i,\varepsilon_i)$ are independent and have the distribution of the new location and its noise. For fixed $\eta$, the variables $\bar\ell_{\eta,i}$ are thus independent given $W$ with mean $\bar R(\eta)=\E(\bar\ell_{\eta,s}\mid W)$. By \eqref{eq:mix-envelope}, $|\bar\ell_{\eta,i}|\le C\,D_n(1+\varepsilon_i^2)$, and by \eqref{eq:mix-lipschitz}, $|\bar\ell_{\eta,i}-\bar\ell_{\eta',i}|\le C\,T_n(1+\varepsilon_i^2)\|\eta-\eta'\|_\infty$. For a truncation level $\vartheta\ge1$, the variables that equal $\bar\ell_{\eta_k,i}$ on the event $1+\varepsilon_i^2\le\vartheta$ and zero elsewhere are bounded by $C\,D_n\vartheta$ and have, given $W$, a variance of at most $C\,D_n^2\vartheta^{(2-\gamma/2)_+}$ with $(x)_+=\max(x,0)$, since $\E\{(1+\varepsilon_i^2)^{\gamma/2}\}<\infty$. By Bernstein's inequality and a union bound over the $N_n$ centers, the expectation of the largest absolute deviation of their averages over $i$ from their conditional means is at most $C\,D_n\{(e_n\vartheta^{(2-\gamma/2)_+})^{1/2}+e_n\vartheta\}$, and the remaining parts change the averages and the means by at most $C\,D_n\E[(1+\varepsilon_i^2)1\{1+\varepsilon_i^2>\vartheta\}]\le C\,D_n\vartheta^{1-\gamma/2}$ in expectation. With $\vartheta=e_n^{-2/\gamma}$ for $\gamma\le4$ and $\vartheta=e_n^{-1/2}$ for $\gamma>4$, all three terms are at most $C\,D_n(e_n^{1/2}+e_n^{1-2/\gamma})$. Passing from the centers to all of $\Theta_n$ changes the averages and the means by at most $C/n$ in expectation. Hence,
\begin{equation}
\label{eq:mix-uniform}
\E\Big(\sup_{\eta\in\Theta_n}\Big|\frac1n\sum_{i=1}^n\bar\ell_{\eta,i}-\bar R(\eta)\Big|\Big)\le C\,T_n\big(e_n^{1/2}+e_n^{1-2/\gamma}\big).
\end{equation}

\emph{New location.} Let $\eta\in\Theta_n$ be fixed, and let $\zeta_1$ and $\zeta_2$ denote the supremum in \eqref{eq:mix-uniform} and the average of the suprema in \eqref{eq:mix-inputs}. Since $\hat\eta$ maximizes the log-likelihood, $\sum_i\ell_{\hat\eta,i}\le\sum_i\ell_{\eta,i}$, and therefore
\[
\bar R(\hat\eta)\le\frac1n\sum_{i=1}^n\bar\ell_{\hat\eta,i}+\zeta_1\le\frac1n\sum_{i=1}^n\ell_{\hat\eta,i}+\zeta_1+\zeta_2\le\frac1n\sum_{i=1}^n\bar\ell_{\eta,i}+\zeta_1+2\zeta_2 .
\]
Since $\eta$ is fixed, the expectation of the last average is $\E\{\bar R(\eta)\}$, and since the new location and its noise are independent of the training data given $W$, $\E(\bar\ell_{\hat\eta,s})=\E\{\bar R(\hat\eta)\}$. With \eqref{eq:mix-inputs} for the new location, $\E(\ell_{\hat\eta,s})\le\E\{\bar R(\eta)\}+C\,T_n(\rho_n^{1/2}+e_n^{1/2}+e_n^{1-2/\gamma})$. Given $W$ and $s$, $Y(s)$ has the distribution $P_s^W$, whose entropy is that of $p_\varepsilon$ plus $\frac12\log W_{v,s}$, so that $\E\{\bar R(\eta)\}-L^\star=\E[\KL\{P_s^W\,\|\,Q_\eta(W_{\mu,s},\tau_0,\bar z_{\eta,s})\}]$, and taking the infimum over $\eta$ gives the upper bound in \eqref{eq:mix-new}. Given $W$, $s$, and the training data, $Y(s)$ has the distribution $P_s^W$ and $q_{\hat\eta}(\cdot\mid\mathcal C(s))$ is a fixed density, so that $\E(\ell_{\hat\eta,s})-L^\star=\E[\KL\{P_s^W\,\|\,q_{\hat\eta}(\cdot\mid\mathcal C(s))\}]$. For $q\in\mathcal F_K$, $\KL(P_{w,v}\,\|\,q)=\KL(p_\varepsilon\,\|\,\tilde q)$ with $\tilde q(x)=v^{1/2}q(w+v^{1/2}x)$, which belongs to $\mathcal F_K$. Every such divergence is thus at least $J_K$, which gives the lower bound in \eqref{eq:mix-new} and $a_n\ge J_K$.

\emph{Along the ordering.} Given $(W,S)$ and $Y_{<i}$, $Y_i$ has the distribution $P_i^W$. By \cref{prop:ml-covering}(b) and (c) with $V=S$ and the radius $1/(nT_n)$,
\[
\frac1n\sum_{i=1}^n\E\big[\mathrm H^2\big\{p(\cdot\mid Y_{<i},S),\,q_{\hat\eta}(\cdot\mid\mathcal C_i)\big\}\big]\le e_n+\frac Cn+\frac1{2n}\inf_{\eta\in\Theta_n}\sum_{i=1}^n\E\big[\KL\big\{p(\cdot\mid Y_{<i},S)\,\big\|\,q_\eta(\cdot\mid\mathcal C_i)\big\}\big].
\]
For fixed $\eta$, $q_\eta(\cdot\mid\mathcal C_i)$ depends only on $(Y_{<i},S)$, so that $\E[\KL\{P_i^W\,\|\,q_\eta(\cdot\mid\mathcal C_i)\}]$ exceeds the expectation in the last sum by $\E[\KL\{P_i^W\,\|\,p(\cdot\mid Y_{<i},S)\}]\ge0$. Moreover, $n^{-1}\sum_i\E[\KL\{P_i^W\,\|\,q_\eta(\cdot\mid\mathcal C_i)\}]=n^{-1}\sum_i\E(\ell_{\eta,i})-L^\star\le\E\{\bar R(\eta)\}-L^\star+C\,T_n\rho_n^{1/2}$ by \eqref{eq:mix-inputs}. Taking the infimum over $\eta$ gives \eqref{eq:mix-train}.

\emph{Limits.} Under (C3), $\rho_n\le1$ and $e_n\le1$ for all sufficiently large $n$, and the terms with the constant $C$ in \eqref{eq:mix-train} and \eqref{eq:mix-new} tend to zero. Since $J_{K_n}\to J_K$ by \cref{lem:mixture}, (C4) gives $a_n\to J_K$, which proves (a) and (b) of \cref{thm:consistency}. By \eqref{eq:mix-inputs}, $a_n$ differs from $\inf_{\eta\in\Theta_n}\E[\KL\{P_s^W\,\|\,q_\eta(\cdot\mid\mathcal C(s))\}]$ by at most $C\,T_n\rho_n^{1/2}$, so that, under (C3), (C4) is equivalent to its form in \cref{thm:consistency}. \hfill$\square$

\paragraph{Example of parameter sets for \cref{prop:mixture-bounds}.} Let $m=m_n\to\infty$ with $m/n\to0$, $u_n=\max\{m/n,1/m,\log(n)/n\}$, and $b_n=\max\{2,\log(1/u_n)\}$, and let $K_n\le b_n$. Consider the models \eqref{eq:sieve} with the following functions. The embedding has $d_\phi=2$ and does not depend on the offset, $\phi_\eta(u,y)=(\psi_{\eta,1}(y),\psi_{\eta,2}(y))$, where $\psi_{\eta,1}$ and $\psi_{\eta,2}$ are continuous, piecewise linear functions with $\lceil2b_n^2\rceil+1$ equally spaced knots on $[-b_n,b_n]$ that are constant outside this interval, with values in $[-1,1]$ and slopes in $[-1,1]$. The weights do not depend on $z$, $\pi_{\eta,k}=\exp(\lambda_k)/\sum_l\exp(\lambda_l)$ with $\lambda_k\in[-b_n,b_n]$. The functions $f_{\eta,k}$ and $g_{\eta,k}$ depend on $z=(z_1,z_2,z_3)$ only through the average $z_3\in\mathbb R^2$ of the embeddings, clipped componentwise to $[-1,1]$. On $[-1,1]^2$, they are continuous and linear on every triangle obtained by dividing $[-1,1]^2$ into squares with side $2/\lceil2b_n\rceil$ and every square along its diagonal from the lower left to the upper right corner, with values in $[-b_n,b_n]$ for $f_{\eta,k}$ and in $[-\log b_n,\log b_n]$ for $g_{\eta,k}$ and with gradients whose norm is at most $b_n$. The parameters are $\lambda_1,\ldots,\lambda_{K_n}$ and the values of these functions at the knots and at the corners of the triangles. They form a compact set, and (C1) and (C2) hold with $F=L=2^{1/2}$, $F_n=L_n=R_n=b_n$, and $g_{n,\pm}=\pm\log b_n$, since the values of piecewise linear interpolants are convex combinations of the values at the knots or corners and $\log\pi_{\eta,k}$ changes by at most twice the largest change of $\lambda_1,\ldots,\lambda_{K_n}$. Since $P_n\le C\,b_n^3$ and $b_n\le\log n$, $D_n\le C\,b_n^4$, $T_n\le C\,b_n^5$, and $e_n\le C\,b_n^3u_n$. Moreover, $\rho_n^{1/2}\le C\,u_n^{\min(\beta,1)/4}$. Since $b_n$ grows only logarithmically in $1/u_n$ and $u_n\to0$, (C3) holds for all values of $\alpha$ and $\gamma$.

For (C4), let $q^\circ=\sum_{k=1}^{K'}\pi_k\,\mathcal N(\mu_k,\varsigma_k^2)$ with $\pi_k>0$ and $K'\le\lim_nK_n$, let $\omega$ and $r$ be as in \cref{lem:charfun} for the noise and the interval $[v_-/\tau_0^2,v_+/\tau_0^2]$, with the values $r_-$ and $r_+$ of $r$ at its upper and lower end, and let $\tilde v(z_3)=\tau_0^2\,r^{-1}[\min\{r_+,\max(r_-,\|z_3\|)\}]$ for $z_3\in\mathbb R^2$, which takes values in $[v_-,v_+]$ and is Lipschitz continuous with constant $4\tau_0^2/\omega^2$. By \cref{lem:charfun}, $\tilde v$ maps the mean of $(\cos\omega X,\sin\omega X)$ for $X=v^{1/2}\varepsilon/\tau_0$ with $\varepsilon\sim p_\varepsilon$ to $v$. Hence, the mixture with the weights $\pi_k$, the means $w+\mu_k\tilde v^{1/2}$, and the standard deviations $\varsigma_k\tilde v^{1/2}$, which is $Q_\eta(w,\tau_0,z)$ with $\mu_k\tilde v^{1/2}/\tau_0$ and $\log\varsigma_k+\frac12\log(\tilde v/\tau_0^2)$ in place of $f_{\eta,k}$ and $g_{\eta,k}$, evaluated at this mean, is the distribution of $w+v^{1/2}\varepsilon'$ with $\varepsilon'\sim q^\circ$, and the divergence of $P_{w,v}$ from this distribution is $\KL(p_\varepsilon\,\|\,q^\circ)$. For sufficiently large $n$, $\Theta_n$ contains a parameter $\eta_n$ with the following functions: $\psi_{\eta_n,1}$ and $\psi_{\eta_n,2}$ interpolate $\cos(\omega y)$ and $\sin(\omega y)$ at the knots, the weights are $\pi_k$, where one component of $q^\circ$ is split into $K_n-K'+1$ equal ones, and $f_{\eta_n,k}$ and $g_{\eta_n,k}$ interpolate $\mu_k\tilde v^{1/2}/\tau_0$ and $\log\varsigma_k+\frac12\log(\tilde v/\tau_0^2)$ at the corners of the triangles. The interpolants differ from these functions by at most $C'/b_n$ on $[-b_n,b_n]$ and on $[-1,1]^2$, respectively, with a constant $C'$ that depends on $q^\circ$, and $\Pr(|X|>b_n)\le C/b_n^2$ for all $v\in[v_-,v_+]$. Let $\delta_n$ denote the largest difference between the values of $f_{\eta_n,k}$ and $g_{\eta_n,k}$ at $\bar z_{\eta_n,s}$ and $\mu_kW_{v,s}^{1/2}/\tau_0$ and $\log\varsigma_k+\frac12\log(W_{v,s}/\tau_0^2)$, respectively. It follows that $\E(\delta_n^2)\le C'/b_n^2$. Since all these values lie in bounded sets that depend only on $q^\circ$, \eqref{eq:mix-lipschitz} holds for them with $C'$ in place of $C\,D_n$, and since $\delta_n$ is independent of the noise of the new location, the expected log scores of the two mixtures differ by at most $C'\{\E(\delta_n^2)\}^{1/2}$. Hence, $\limsup_na_n\le\KL(p_\varepsilon\,\|\,q^\circ)$ for every such $q^\circ$, and thus $\limsup_na_n\le J_K$ with the limit $K$ of $K_n$, where $J_\infty=0$ by \cref{lem:mixture}. With $a_n\ge J_{K_n}\ge J_K$, this gives (C4).

\begin{proposition}[Rate for Gaussian noise]
\label{prop:rate}
Consider the setting of \cref{thm:consistency} with standard normal noise, $W_v(s)=v(W_\mu(s))$ with $v_-\le v\le v_+$ and $|v(w)-v(w')|\le\ell|w-w'|$ for all $w,w'$, and Gaussian models, i.e., $K_n=1$, $f_\eta=f_{\eta,1}$, and $g_\eta=g_{\eta,1}$. We call the special case in which $f_\eta$ and $g_\eta$ depend only on $\widetilde M_i^0$ the mean-input model. For this model, we restrict $f_\eta$ and $g_\eta$ to continuous, piecewise linear functions of $\widetilde M_i^0$ with $\kappa_n+1$ equally spaced knots on $[-A_n,A_n]$ that are constant outside this interval. Its parameters are the values of these functions at the knots, restricted such that $|f_\eta|\le F$, $g_-\le g_\eta\le g_+$, and $f_\eta$ and $g_\eta$ are Lipschitz continuous with constants $L_f$ and $L_g$, respectively. Let $\Theta_n\subseteq[-R,R]^{P_n}$ satisfy the following conditions with constants $R$, $F$, $g_-<g_+$, $L$, $L_f$, and $L_g$ that do not depend on $n$: (i) $|f_\eta|\le F$, $g_-\le g_\eta\le g_+$, and $\|\phi_\eta(0,0)\|\le F$ for all $\eta\in\Theta_n$; (ii) $f_\eta$, $g_\eta$, and $\phi_\eta$ are Lipschitz continuous in their arguments with constant $L$ with respect to the Euclidean norm for all $\eta\in\Theta_n$; (iii) $f_\eta(z)$, $g_\eta(z)$, and $\phi_\eta(u,y)$ are Lipschitz continuous in $\eta$ with respect to the maximum norm with constant $L$ for all $z$, $u$, and $y$; and (iv) $g_-\le\frac12\log(v_-/\tau_0^2)$, $g_+\ge\frac12\log(v_+/\tau_0^2)$, $L_g\ge\ell/(2v_-)$, and for every pair of functions $f_\eta$ and $g_\eta$ of the mean-input model with $A_n=(n/\log n)^{1/4}$ and $\kappa_n=\lceil2(n/\log n)^{1/2}\rceil$, $\Theta_n$ contains a parameter with these functions. Let $\bar\rho_n=\rho_n+(\log n/n)^{1/2}+P_n\log(n)/n$. There is a constant $C$ that does not depend on $n$ and $m$ such that, for all $n\ge3$ and $1\le m\le n$,
\begin{align}
\frac1n\sum_{i=1}^n\E\big[\mathrm H^2\big\{p(\cdot\mid Y_{<i}),\,q_{\hat\eta}(\cdot\mid\mathcal C_i)\big\}\big]&\le C\bar\rho_n,\label{eq:rate-train}\\
\E\big[-\log q_{\hat\eta}(Y(s)\mid\mathcal C(s))\big]-L^\star&\le C\bar\rho_n .\label{eq:rate-new}
\end{align}
The mean-input model satisfies (i) to (iv) with $P_n=2(\kappa_n+1)$, so that $\bar\rho_n\le C\{\rho_n+(\log n/n)^{1/2}\}$ for this model.
\end{proposition}

\paragraph{Proof of \cref{prop:rate}.} The process satisfies the conditions of \cref{thm:consistency} with $c_v=\ell^2c_\mu$ and $\alpha_v=\alpha_\mu=\alpha$, and (i) to (iii) contain (C1). Here, $Q_\eta(u,\sigma,z)=\mathcal N(u+\sigma f_\eta(z),\sigma^2\exp\{2g_\eta(z)\})$, and we write $Q_{\eta,i}=Q_\eta(\widetilde M_i^0,\widetilde S_i^0,z_{\eta,i})$, $Q_{\eta,s}=Q_\eta(\widetilde M_s^0,\widetilde S_s^0,z_{\eta,s})$, $\bar z_\eta(w)=\bar z_\eta(w,v(w))$, and $\bar Q_\eta(w)=Q_\eta(w,\tau_0,\bar z_\eta(w))$, so that $q_\eta(\cdot\mid\mathcal C_i)=Q_{\eta,i}$ and $P_i^W=\mathcal N(W_{\mu,i},v(W_{\mu,i}))$. The variances of all these distributions lie in $[\sigma_-^2,\sigma_+^2]$ with $\sigma_-^2=\tau_0^2\exp(2g_-)$ and $\sigma_+^2=\tau_+^2\exp(2g_+)$.

\emph{Normal distributions.} Let $\sigma_1^2,\sigma_2^2\in[\sigma_-^2,\sigma_+^2]$. In addition to \eqref{eq:normal-kl}, we use that $\mathrm H^2\le\frac12\KL$ and that $1-\mathrm H^2\{\mathcal N(\mu_1,\sigma_1^2),\mathcal N(\mu_2,\sigma_2^2)\}=\{2\sigma_1\sigma_2/(\sigma_1^2+\sigma_2^2)\}^{1/2}\exp[-(\mu_1-\mu_2)^2/\{4(\sigma_1^2+\sigma_2^2)\}]$ is at most each of its two factors. With $x=(\sigma_1-\sigma_2)^2/(\sigma_1^2+\sigma_2^2)$, the first factor is $(1-x)^{1/2}\le1-x/2$, and $(\sigma_1^2-\sigma_2^2)^2\le8\sigma_+^4x$. Hence,
\begin{equation}
\label{eq:normal-hellinger}
(\sigma_1^2-\sigma_2^2)^2\le16\sigma_+^4\,\mathrm H^2,\quad1-\exp\{-(\mu_1-\mu_2)^2/(8\sigma_+^2)\}\le\mathrm H^2 .
\end{equation}

\emph{Along the ordering.} The bounds \eqref{eq:neighbor-means} and \eqref{eq:neighbor-stability} hold, and $\E\{(\widetilde M_i^0)^2\}\le2\E\{(\widetilde M_i^0-W_{\mu,i})^2\}+2\E(W_{\mu,i}^2)\le C$. We verify the conditions of \cref{prop:ml-covering}(b). By (ii) and (iii), $|f_\eta(z_{\eta,i})-f_{\eta'}(z_{\eta',i})|\le L\|\bar\phi_{\eta,i}-\bar\phi_{\eta',i}\|+L\|\eta-\eta'\|_\infty\le(L^2+L)\|\eta-\eta'\|_\infty$, and likewise for $g_\eta$. The log density of $Q_{\eta,i}$ at $Y_i$ is $-\log \widetilde S_i^0-g-\frac12\log(2\pi)-\frac12\{(Y_i-\widetilde M_i^0)/\widetilde S_i^0-f\}^2e^{-2g}$ with $f=f_\eta(z_{\eta,i})$ and $g=g_\eta(z_{\eta,i})$, and its derivatives with respect to $f\in[-F,F]$ and $g\in[g_-,g_+]$ are bounded by $C\{1+(Y_i-\widetilde M_i^0)^2\}$. Hence, the conditions hold with $\Lambda_i=C\{1+(Y_i-\widetilde M_i^0)^2\}$, whose expectation is bounded, and, by \eqref{eq:normal-kl} and $\mathrm H^2\le\frac12\KL$, with $B_i=C$. Since $\Theta_n\subseteq[-R,R]^{P_n}$, the logarithm of the number of balls of radius $1/n$ that cover $\Theta_n$ is at most $CP_n\log n$. As comparator, let $\eta^\circ\in\Theta_n$ be a parameter with $f_{\eta^\circ}=0$ and $g_{\eta^\circ}(z)=g^\circ(z_1)$, where $g^\circ$ is the function of the mean-input model that interpolates $g_0=\frac12\log(v/\tau_0^2)$ at the knots. Such a parameter exists by (iv). Since $g_0$ is Lipschitz continuous with constant $\ell/(2v_-)\le L_g$, $|g^\circ-g_0|\le2L_gA_n/\kappa_n$ on $[-A_n,A_n]$, and $|g^\circ-g_0|\le g_+-g_-$ elsewhere. By \eqref{eq:normal-kl}, $v=\tau_0^2\exp(2g_0)$, and the Lipschitz continuity of $v$ and of $g\mapsto\exp(2g)$ on $[g_-,g_+]$,
\[
\KL\big\{P_i^W\,\big\|\,Q_{\eta^\circ,i}\big\}\le C\big[(W_{\mu,i}-\widetilde M_i^0)^2+(\widetilde S_i^0-\tau_0)^2+\{g_0(\widetilde M_i^0)-g^\circ(\widetilde M_i^0)\}^2\big].
\]
By Markov's inequality, the expectation of the last term is at most $C[A_n^2/\kappa_n^2+\E\{(\widetilde M_i^0)^2\}/A_n^2]\le C(\log n/n)^{1/2}$. Given $(W,S)$ and $Y_{<i}$, $Y_i$ has the density $P_i^W$. With \eqref{eq:neighbor-means}, \cref{prop:ml-covering} with $V=(W,S)$ and the radius $1/n$ thus gives
\begin{equation}
\label{eq:latent-train}
\frac1n\sum_{i=1}^n\E\big[\mathrm H^2\{P_i^W,Q_{\hat\eta,i}\}\big]\le C\bar\rho_n .
\end{equation}
The bound \eqref{eq:rate-train} follows in the same way with $V=S$, since $\E[\KL\{P_i^W\,\|\,Q_{\eta^\circ,i}\}]$ exceeds $\E[\KL\{p(\cdot\mid Y_{<i},S)\,\|\,Q_{\eta^\circ,i}\}]$ by $\E[\KL\{P_i^W\,\|\,p(\cdot\mid Y_{<i},S)\}]\ge0$, because $Q_{\eta^\circ,i}$ depends only on $(Y_{<i},S)$. The mean-input model satisfies (iii) since the values of piecewise linear interpolants are convex combinations of the values at the knots, and its $2(\kappa_n+1)$ parameters are bounded by $\max(F,|g_-|,|g_+|)$.

\emph{New location.} Let $L_\eta(w)=\mathrm H^2\{\mathcal N(w,v(w)),\bar Q_\eta(w)\}$. By (ii), the functions $f_\eta$ and $\exp(2g_\eta)$ are Lipschitz continuous with constants that do not depend on $\eta$, and $|\widetilde M_i^0-W_{\mu,i}|$, $|\widetilde S_i^0-\tau_0|/\tau_+$, and $\|z_{\eta,i}-\bar z_{\eta,i}\|$ are at most $\Xi_i$, so that $\mathrm H^2\{Q_{\eta,i},\bar Q_\eta(W_{\mu,i})\}\le C\,\Xi_i^2$ for all $\eta\in\Theta_n$ by \eqref{eq:normal-kl}. By the triangle inequality for $\mathrm H$, \eqref{eq:latent-train}, and \eqref{eq:neighbor-stability},
\[
\E\Big[\frac1n\sum_{i=1}^nL_{\hat\eta}(W_{\mu,i})\Big]\le\frac2n\sum_{i=1}^n\E\big[\mathrm H^2\{P_i^W,Q_{\hat\eta,i}\}+C\,\Xi_i^2\big]\le C\bar\rho_n .
\]
Given $W$, the training locations are independent and have the distribution of the new location. For fixed $\eta$, the values $L_\eta(W_{\mu,i})\in[0,1]$ are thus independent given $W$ with mean $\bar L_\eta=\E\{L_\eta(W_{\mu,s})\mid W\}$. Since $e^{-z}\le1-c_0z$ for $z\in[0,1]$ with $c_0=1-e^{-1}$, $\E[\exp\{c_0n\bar L_\eta-\sum_iL_\eta(W_{\mu,i})\}\mid W]\le\exp(c_0n\bar L_\eta)(1-c_0\bar L_\eta)^n\le1$. Summing this bound over the centers of a cover of $\Theta_n$ with radius $1/n$ and applying Jensen's inequality gives $c_0\E(\bar L_{\tilde\eta})\le\E\{n^{-1}\sum_iL_{\tilde\eta}(W_{\mu,i})\}+CP_n\log(n)/n$ for the center $\tilde\eta$ closest to $\hat\eta$. By (iii), as for the bounds along the ordering, $|L_\eta(w)-L_{\eta'}(w)|\le C\|\eta-\eta'\|_\infty$, and therefore $\E(\bar L_{\hat\eta})\le C\bar\rho_n$. Since $s$ is independent of $W$ and of the training data, $\E\{L_{\hat\eta}(W_{\mu,s})\}=\E(\bar L_{\hat\eta})$. By \eqref{eq:normal-hellinger} and $|f_\eta|\le F$, the mean and the variance of $\bar Q_\eta(w)$ satisfy $\tau_0^2f_\eta\{\bar z_\eta(w)\}^2+[\tau_0^2\exp\{2g_\eta(\bar z_\eta(w))\}-v(w)]^2\le CL_\eta(w)$. The fitted predictive distribution at $s$ is $Q_{\hat\eta,s}$, and \eqref{eq:normal-kl} with the Lipschitz continuity above gives
\[
\KL\big\{\mathcal N(W_{\mu,s},v(W_{\mu,s}))\,\big\|\,Q_{\hat\eta,s}\big\}\le C\big\{\Xi_s^2+L_{\hat\eta}(W_{\mu,s})\big\}.
\]
The expectation of the right-hand side is at most $C\bar\rho_n$ by \eqref{eq:neighbor-stability}. As in the proof of \cref{prop:mixture-bounds}, the expectation of the left-hand side equals the left-hand side of \eqref{eq:rate-new}. \hfill$\square$

\paragraph{Proof of \cref{thm:consistency}.} Parts (a) and (b) are shown in \cref{prop:mixture-bounds} and part (c) in \cref{prop:rate}. For (d), let $d=1$, $W_\mu\equiv0$, and $W_v\equiv1$ with standard normal noise, so that the responses are independent standard normal variables, let the locations be uniformly distributed, and let $\zeta=m^{-1/4}$, $b=\zeta^{1/4}$, $r_1=m(1+\zeta)/(2n)$, and $r_2=m(1+2\zeta)/(2n)$. For a conditioning set with $k\ge1$ offsets $u_j$, let $\iota=[1-m\{k(r_2-r_1)\}^{-1}\sum_j(|u_j|-r_1)_+]_+$ with $(x)_+=\max(x,0)$, and let $\iota=1$ for the empty set. Then $\iota\in[0,1]$, $\iota=1$ if all neighbors are within distance $r_1$, and $\iota=0$ if one of them is at distance $r_2$ or more. The set $\Theta_n$ consists of two models with unit variance and the conditional means $\widehat W_{\mu,i}+b$ and $\widehat W_{\mu,i}+\iota_i$, where $\widehat W_{\mu,i}$ is the mean of the responses in $\mathcal C_i$ and $\iota_i$ the value of $\iota$ for $\mathcal C_i$. Both are kernel-free models of the form \eqref{eq:sieve} with $K=1$, $g_\eta=0$, and the same embedding $\phi_\eta(u,y)=m(|u|-r_1)_+/(r_2-r_1)$, the first with $f_\eta=b$ and the second with $f_\eta(z)=\min\{1,(1-z_3)_+\}$, so that the Lipschitz constant of $\phi_\eta$ in its arguments is $m/(r_2-r_1)=2n/\zeta$, whereas the corrections $f_\eta$ of both models are bounded by one and Lipschitz continuous with constant at most one. Since $p(\cdot\mid Y_{<i})=\mathcal N(0,1)$, the first model has $\KL(p\,\|\,q_\eta)=\frac12\sum_i\E\{(\widehat W_{\mu,i}+b)^2\}=\frac12\sum_{i\ge2}1/m_i+\frac12nb^2$, and \cref{prop:ml-covering}(a) shows that the average in (a) tends to zero. For a location $i$ with $m\le i-1\le(1-4\zeta)n$, the number of predecessors within distance $r_2$ is, given $s_i$, binomial with mean at most $2r_2(i-1)\le m(1-2\zeta)$ and variance at most $m$, and $\iota_i>0$ requires that this number is at least $m$, which has probability at most $1/(4m\zeta^2)$ by Chebyshev's inequality. Hence, $\E(\sum_i\iota_i^2)\le n/(4m\zeta^2)+m+4\zeta n+2$, which is of smaller order than $nb^2$. The log-likelihood of the second model minus that of the first is $\sum_i(\iota_i-b)(Y_i-\widehat W_{\mu,i})+\frac12(nb^2-\sum_i\iota_i^2)$. Given the locations, $\sum_i(\iota_i-b)Y_i$ has mean zero and variance $\sum_i(\iota_i-b)^2$, whose expectation is at most $Cnb^2$, and $|\sum_i(\iota_i-b)\widehat W_{\mu,i}|\le\{\sum_i(\iota_i-b)^2\}^{1/2}(\sum_i\widehat W_{\mu,i}^2)^{1/2}$, where $\E(\sum_i\widehat W_{\mu,i}^2)=\sum_{i\ge2}1/m_i$ is of smaller order than $nb^2$. Since $nb^2\to\infty$, this difference divided by $nb^2$ converges to $1/2$ in probability, so that the second model is selected with probability tending to one. For the new location $s$, the number of training locations within distance $r_1$ is, unless $s$ is closer than $r_1$ to the boundary, binomial with mean $m(1+\zeta)$ and variance at most $m(1+\zeta)$, so that it is at least $m$, and thus $\iota=1$ for $\mathcal C(s)$, with probability tending to one. The fitted conditional mean at $s$ is the mean $\widehat W_{\mu,s}$ of the responses in $\mathcal C(s)$ plus a value in $[0,1]$ that converges to one in probability, and $\E(\widehat W_{\mu,s}^2)=1/m$. Since $Y(s)\sim\mathcal N(0,1)$ and $W_\mu(s)=0$, the difference $\E[-\log q_{\hat\eta}(Y(s)\mid\mathcal C(s))]-L^\star$ is half the expected squared fitted mean, which tends to $1/2$. \hfill$\square$

\paragraph{Differences between the models of \cref{thm:consistency} and those in the experiments.} The covariance parameters of the base models in \eqref{eq:sieve} are fixed, whereas we estimate them jointly with the networks (\cref{sec:estimation}). The kernel-free models of the theorem add bounded corrections to the mean of the neighboring responses, whereas the networks of the kernel-free models in our experiments output the conditional mean itself. The means and log standard deviations of the mixture components in \eqref{eq:sieve} have bounds that can grow with $n$, whereas the normal mixture family of our experiments bounds the means and standard deviations of its components by constants before the standardization (\cref{app:families}), so that, e.g., the standard deviations of two components differ by a factor of less than $e^3$. The networks of the theorem are Lipschitz continuous in both their inputs and their parameters, which does not hold for all networks with bounded weights. Moreover, since the Lipschitz constant of the embedding does not depend on $n$ and the offsets tend to zero, the influence of the offsets on the embeddings vanishes asymptotically, whereas the models in our experiments divide the offsets by $\delta_0$ (\cref{sec:estimation}).

\section{Details of the models}
\label{app:models}

\Cref{tab:models-all} lists all named NVP models of this article. The models of \cref{sec:exp-gap} are defined in \cref{app:diagmodels}, and the variants of the ablation in \cref{app:ablation}. NVP-mixture, NVP-mixture-T, NVP-kernel-free, the base model, NVP-kernel-free-Gaussian, and the baselines form the default set, which is run in the main experiments of \cref{sec:experiments,sec:exp-real} and reported in the tables of their results in \cref{app:extra}. The other models are run only in the studies listed in the last column of \cref{tab:models-all}.

\begin{table}[ht!]
\centering\footnotesize
\caption{All NVP models: name, whether the model is a residual model \eqref{eq:semiparametric} with a Gaussian Vecchia base model, inputs of the correction or of the conditioner (kernel-free models), conditional mean, family of the conditional distribution, and the appendix sections of the experiments in which the model is used (all: the default set). Inputs (i) as defined in \cref{app:inputs}; ``(i) + set'': the input \eqref{eq:mixture-input} of NVP-mixture; ``+ covariates'': the additional covariates of the target location and of the neighbors (data with additional covariates only).}
\label{tab:models-all}
\setlength{\tabcolsep}{2.5pt}
\begin{tabular}{@{}L{2.9cm}L{2.6cm}L{1.8cm}L{2.25cm}L{1.75cm}L{1.8cm}L{1.6cm}@{}}
\toprule
name & model & residual & inputs & mean & family & used in\\
\midrule
NVP-kernel-free & kernel-free transformer network & no & transformer over all neighbors (+~covariates) & network & normal mixture & all\\
NVP-kernel-free-DS & NVP-kernel-free with a Deep Sets network & no & Deep Sets over all neighbors (+~covariates) & network & normal mixture & \labelcref{app:transformer}\\
NVP-kernel-free-Gaussian & Gaussian kernel-free transformer network & no & transformer over all neighbors (+~covariates) & network & Gaussian & all; \labelcref{app:transformer,app:neighbors,app:replicates}\\
base model & Gaussian base model & -- & -- & kriging & Gaussian & all\\
NVP-scale & neural scale correction & yes & (i) & kriging & Gaussian & \labelcref{app:robustness,app:replicates}\\
NVP-mixture & mean, scale, and shape correction with a Deep Sets network & yes & (i) + set (+~covariates) & kriging + bounded correction & normal mixture & all\\
NVP-mixture-T & NVP-mixture with a transformer network & yes & (i) + transformer (+~covariates) & kriging + bounded correction & normal mixture & all\\
\bottomrule
\end{tabular}
\end{table}

\subsection{Families of conditional distributions}
\label{app:families}

The shape transformations $u_\theta$ of the families in \eqref{eq:family} have the following parameters. The Gaussian family has none ($d_\theta=0$). The sinh-arcsinh family \citep{jones2009} uses the standardized version of $z\mapsto\sinh\{(\arsinh z+\epsilon)/\delta\}$ with the skewness parameter $\epsilon=3\tanh(\theta_1/3)$ and the tail parameter $\delta>0$ with $\log\delta=1.5\tanh(\theta_2/1.5)$, which are thus bounded by $3$ and $1.5$ in absolute value ($d_\theta=2$). The normal mixture family with $K$ components has $\theta=(\theta^{(1)},\theta^{(2)},\theta^{(3)})\in\mathbb R^{3K}$ ($d_\theta=9$ for $K=3$), which gives the weights $\pi=\mathrm{softmax}(\theta^{(1)})$, the means $\mu_k=2\tanh(\theta^{(2)}_k/2)$, and the standard deviations $\varsigma_k=\exp\{1.5\tanh(\theta^{(3)}_k/1.5)-0.5\}$ of a mixture of $K$ normal distributions. Standardizing this mixture with its mean $\bar\mu=\sum_k\pi_k\mu_k$ and variance $v=\sum_k\pi_k(\varsigma_k^2+\mu_k^2)-\bar\mu^2$ gives the density of $u_\theta(Z)$,
\[
f_\theta(u)=\sum_{k=1}^K\frac{\pi_k}{\tilde\varsigma_k}\,\varphi\Big(\frac{u-\tilde\mu_k}{\tilde\varsigma_k}\Big),\quad\tilde\mu_k=\frac{\mu_k-\bar\mu}{v^{1/2}},\quad\tilde\varsigma_k=\frac{\varsigma_k}{v^{1/2}},
\]
with distribution function $F$, so that $u_\theta=F^{-1}\circ\Phi$ and $q_\eta(y_i\mid\mathcal C_i)=f_{\theta_i}\{(y_i-M_i)/S_i\}/S_i$. Since $F^{-1}$ has no closed form, we evaluate this density directly instead of through the change of variables. Since all $\varsigma_k$ exceed $e^{-2}$, the variance of the mixture cannot collapse. The rational-quadratic spline family \citep{durkan2019} uses the standardized version of a monotone rational-quadratic spline of $z$ with $K$ bins on $[-3,3]$ and linear tails, with $K$ bin widths, $K$ bin heights, and $K-1$ derivatives at the inner knots ($d_\theta=3K-1$, $K=6$). We use this family only for the density fits in \cref{app:oracle}.

\subsection{Kernel-free and neural kriging models}
\label{app:kernelfree-models}

\paragraph{NVP-kernel-free.} The following describes the network on the NVP-kernel-free model. A multilayer perceptron embeds the features of every neighbor, two self-attention layers \citep{vaswani2017} add to the embedding of every neighbor weighted averages of linear maps of the embeddings of all neighbors, with weights computed from the embeddings, and an attention pooling with a learned query reduces the neighbors to weighted averages \citep{lee2019}, from which a multilayer perceptron computes $h_i$. The additional covariates of the target location are further inputs of this perceptron. Precisely, let $H=32$ be the width of the network and $R=4$ the number of attention heads. Coordinates, responses, and additional covariates are scaled with the training data: $\tilde s_j=\mathrm{diag}(a)\,s_j/\delta_0$, where $\delta_0$ is the median nearest-neighbor distance of the training locations (the median of the positive ones if it is zero) and $a\in\mathbb R^d$ contains the input scales (see below; $a=(1,\ldots,1)$ for spatial coordinates), $\tilde y_j=(y_j-\mu_y)/\sigma_y$ with the mean $\mu_y$ and the standard deviation $\sigma_y$ of the training responses, and $\tilde x_j$ is $x_j$ standardized componentwise with the training means and standard deviations. In the following, every $\mathcal A$ denotes an affine map $x\mapsto Wx+c$ with its own weight matrix $W$ and bias vector $c$ of the indicated dimensions, applied to every row of a matrix argument; $\mathrm{GELU}(x)=x\Phi(x)$ acts componentwise; and every $\mathrm{LN}$ is a layer normalization, which centers and scales every row to mean zero and variance one and then applies its own learned componentwise affine map. Multi-head attention of the rows of $X\in\mathbb R^{k'\times H}$ to the rows of $Y\in\mathbb R^{k\times H}$ is
\[
\mathrm{MHA}(X,Y)=\mathcal A^O\Big(\big[\mathrm{softmax}\big\{\mathcal A^Q_r(X)\,\mathcal A^K_r(Y)^T/\sqrt{H/R}\big\}\,\mathcal A^V_r(Y)\big]_{r=1,\ldots,R}\Big)\in\mathbb R^{k'\times H},
\]
with $\mathcal A^Q_r,\mathcal A^K_r,\mathcal A^V_r:\mathbb R^H\to\mathbb R^{H/R}$ and $\mathcal A^O:\mathbb R^H\to\mathbb R^H$, where the softmax acts on every row and $[\cdot]_{r=1,\ldots,R}$ concatenates the $R$ matrices of size $k'\times H/R$ columnwise. Every $\mathrm{MHA}$ below has its own affine maps. For a target $i$ with $k=|N(i)|\ge1$ neighbors, the conditioner computes the element features of the neighbors $j\in N(i)$,
\[
f_{ij}=\big(\tilde s_j-\tilde s_i,\ \delta_{ij},\ \log(\delta_{ij}+10^{-3}),\ \tilde y_j,\ \tilde x_j\big)\in\mathbb R^{d+3+d_x},\quad\delta_{ij}=\|\tilde s_j-\tilde s_i\|,
\]
their embeddings, the rows of $E^{(0)}\in\mathbb R^{k\times H}$,
\[
e^{(0)}_{ij}=\mathrm{GELU}\big(\mathcal A_2\big(\mathrm{GELU}(\mathcal A_1f_{ij})\big)\big),\quad\mathcal A_1:\mathbb R^{d+3+d_x}\to\mathbb R^H,\quad\mathcal A_2:\mathbb R^H\to\mathbb R^H,
\]
two self-attention layers with layer normalization before the attention and the feed-forward network, $l=1,2$,
\[
\begin{gathered}
E'=E^{(l-1)}+\mathrm{MHA}_l\big(\mathrm{LN}_{l,1}(E^{(l-1)}),\mathrm{LN}_{l,1}(E^{(l-1)})\big),\\
E^{(l)}=E'+\mathcal A_{l,4}\big(\mathrm{GELU}\big(\mathcal A_{l,3}(\mathrm{LN}_{l,2}(E'))\big)\big)\in\mathbb R^{k\times H},
\end{gathered}
\]
with $\mathcal A_{l,3}:\mathbb R^H\to\mathbb R^{2H}$ and $\mathcal A_{l,4}:\mathbb R^{2H}\to\mathbb R^H$, the attention pooling with a learned query $\chi\in\mathbb R^H$,
\[
\omega_i=\mathrm{GELU}\Big(\mathcal A_5\big(\mathrm{MHA}_3(\chi^T,\mathrm{LN}_3(E^{(2)}))\big)\Big)\in\mathbb R^H,\quad\mathcal A_5:\mathbb R^H\to\mathbb R^H,
\]
and the output
\[
o_i=\mathcal A_8\Big(\mathrm{GELU}\Big(\mathcal A_7\big(\mathrm{GELU}\big(\mathcal A_6(\omega_i,\,k/m,\,\tilde x_i)\big)\big)\Big)\Big)\in\mathbb R^{2+d_\theta},
\]
with $\mathcal A_6:\mathbb R^{H+1+d_x}\to\mathbb R^H$, $\mathcal A_7:\mathbb R^H\to\mathbb R^H$, and $\mathcal A_8:\mathbb R^H\to\mathbb R^{2+d_\theta}$. Without neighbors ($k=0$), $\omega_i=0$. The output of the conditioner is $h_i=(M_i,\log S_i,\theta_i)$ with
\[
M_i=\mu_y+\sigma_yo_{i1},\quad\log S_i=\log\sigma_y+\min\{\max(o_{i2},-8),4\},\quad\theta_i=(o_{i3},\ldots,o_{i,2+d_\theta})\in\mathbb R^{d_\theta},
\]
and the innovation map is $T_\eta(z;h_i)=M_i+S_iu_{\theta_i}(z)$ with the shape transformation $u_\theta$ of the normal mixture family with $K=3$ components, for which $d_\theta=9$ (\cref{app:families}). The vector $\eta$ contains the weights and biases of all affine maps, the parameters of the layer normalizations, the query $\chi$, and, for inputs other than spatial coordinates, the parameters of the input scales. In the scaled inputs, the constant $10^{-3}$ keeps the log distance finite at repeated inputs, where the distance is zero, and changes it by less than $0.1$ for distances above $10^{-2}$.

\paragraph{Further kernel-free models and the neural kriging model.} The NVP-kernel-free-DS model replaces the self-attention layers and the attention pooling of the NVP-kernel-free model by the mean of the embeddings, $\omega_i=k^{-1}\sum_{j\in N(i)}e^{(0)}_{ij}$. The uniform bound of \cref{prop:kernelfree} does not follow for this model, whose pooling averages embeddings that are not normalized and can grow with the neighboring responses. NVP-kernel-free-Gaussian is the NVP-kernel-free model with the Gaussian family. The neural kriging model is our implementation of the model of \citet{cao2026}. Its mean is affine in the neighbor responses, $M_i=\beta_0(\mathcal G_i)+\sum_{j\in N(i)}w_j(\mathcal G_i)\,y_j$, with the weights $w_j$, the intercept $\beta_0$, and the scale given by set networks over the geometry $\mathcal G_i=\{s_j-s_i:j\in N(i)\}$ of the conditioning set, i.e., the positions of the neighbors relative to the target location, so that its conditionals are Gaussian with geometry-dependent kriging weights and variances. A Deep Sets network embeds the offset, the distance, and the log distance of every neighbor and averages the embeddings. The weight of a neighbor is a multilayer perceptron of its embedding, of this average, and of $\log(1+|N(i)|)$, and the intercept and the scale are multilayer perceptrons of the average and of $\log(1+|N(i)|)$. The scale is $S_i=\sigma_y\{10^{-3}+\log(1+e^{g_i})\}$ with a network output $g_i$ and the standard deviation $\sigma_y$ of the training responses. For data with additional covariates, a linear function of them is added to the mean, and those of the target location are further inputs of the networks. The networks of \citet{cao2026} receive the absolute locations of the target and of the neighbors instead of the offsets, and their experiments use a mean function of the location. \Cref{app:absloc} compares these choices with ours.

\paragraph{Learned input scales.} For inputs other than spatial coordinates, the kernel-free models and the neural kriging model compute the offsets and distances of their conditioning sets from the scaled inputs $\mathrm{diag}(a)\,s$ with $a=\exp(l-\bar l)$ and one learned parameter $l_k$ per input, so that the geometric mean of the scales is one and the overall scale is fixed by the median nearest-neighbor distance. The scales are trained together with the network by the same likelihood, with ten times its learning rate and without weight decay. \Cref{app:robustness} compares the factors 1, 3, 10, and 30 on three real-world data sets. Since the conditioning sets change with the scales only by discrete swaps of neighbors, the gradient of the log-likelihood ignores this dependence, and the models are trained in three consecutive rounds with fixed conditioning sets (\cref{sec:estimation}). In the first round, the conditioning sets are the nearest neighbors in the unscaled inputs. Before the second and the third round, the neighbors of the training and validation locations are recomputed in the inputs scaled with the current scales, $\mathrm{diag}(a)\,s$, and the network and the scales keep their values and continue with a new AdamW optimizer. Within a round, the network thus sees the inputs scaled with the current scales, whereas the conditioning sets are the nearest neighbors in the inputs scaled with the scales at the start of the round. This is the idea of the scaled Vecchia approximation \citep{katzfuss2022scaled}, with the scales estimated by the kernel-free models and the neural kriging model instead of a GP.

\subsection{Base models}
\label{app:base-models}

\paragraph{Fit of the base model alone.} The base model of every residual NVP model is first fitted alone by maximizing its Vecchia likelihood, with standardized responses and from initial values derived from the training data: the variance $0.9$ and the nugget $0.1$ times the variance of the responses, the mean at their mean, and the range at $0.1$ times the average side length of the bounding box of the training inputs, or at the median distance between a training location and its conditioning neighbors if this distance is more than three times larger. The optimizer is L-BFGS \citep{liu1989} with a strong Wolfe line search whose steps change no parameter by more than $\log 100$. Fitted alone, the base model has mean log scores on the simulated processes of \cref{sec:design} that agree with those of GP Vecchia to within $0.001$, so that differences between the residual NVP models and GP Vecchia are not due to the implementation.

\paragraph{Automatic relevance determination of the base models.} With automatic relevance determination (ARD), the base model of a residual NVP model has one range parameter $\rho_k$ per input, which is estimated. Its conditioning sets are the nearest neighbors in the scaled inputs $\mathrm{diag}(a)\,s$ with
\[
a_k=\bar\rho/\rho_k\quad(k=1,\ldots,d),
\]
where $\bar\rho$ is the geometric mean of $\rho_1,\ldots,\rho_d$, i.e., the nearest neighbors in the metric of the covariance function up to its overall range. Since they depend on the ranges, the neighbors are recomputed with the current ranges during the estimation. The fit of the base model alone starts from the initial values above with equal ranges and recomputes the neighbors after the L-BFGS iterations $1,2,4,8,\ldots$ and at convergence, as in \texttt{GPBoost} \citep{gyger2026vif}, and once more with the fitted ranges. The joint estimation of the neural parts and the base model starts from this fit and runs once, with at most 400 epochs and the AdamW optimizer \citep{loshchilov2019}: after the epochs $1,2,4,8,\ldots$, the neighbors of the training and validation locations are recomputed with the current, jointly estimated ranges. Early stopping keeps the parameters and the conditioning sets of the epoch with the best validation log score. The networks of a residual NVP model see the inputs scaled with the current ranges: the offsets and distances in their inputs ($v_{ij}$ in \eqref{eq:mixture-input} and the inputs (ii) and (iii) of \cref{app:inputs}) are computed from $\tilde s=\mathrm{diag}(a)\,s/\delta_0$ with the current $a$, as for the kernel-free models (\cref{app:kernelfree-models}). The base model and the networks thus share one vector of relative scales, as the network and the conditioning sets of the kernel-free models share the learned scales (\cref{app:kernelfree-models}), and the gradient of the log-likelihood with respect to the ranges passes through both. For NVP-mixture and NVP-mixture-T, $\delta_0$ is the median nearest-neighbor distance of the scaled training inputs $\mathrm{diag}(a)\,s$ at the last recomputation of the neighbors.

\subsection{Inputs of the corrections}
\label{app:inputs}

We use the following three input classes for the corrections \eqref{eq:semiparametric}, where responses are standardized: (i) the base-model summary, $\xi_i=(M_i^0,\log S_i^0)\in\mathbb R^2$; (ii) the base-model summary together with eight summaries of the conditioning set,
\[
\begin{aligned}
\xi_i=\big(&M_i^0,\,\log S_i^0,\,\bar a_i,\,\bar y_{N(i)},\,\hat\sigma_{N(i)},\,\textstyle\min_{j\in N(i)}y_j,\,\max_{j\in N(i)}y_j,\\
&y_{j^*(i)},\,\log(\|s_{j^*(i)}-s_i\|+10^{-3}\delta_0),\,\log(1+|N(i)|)\big)\in\mathbb R^{10},
\end{aligned}
\]
where $\bar a_i=\sum_{j\in N(i)}|A_{ij}|\,|y_j-M_i^0|/\sum_{j\in N(i)}|A_{ij}|$ is the kriging-weighted mean absolute deviation of the neighbors from the kriging mean, $\bar y_{N(i)}$ and $\hat\sigma_{N(i)}$ are the mean and the standard deviation of $y_{N(i)}$, and $j^*(i)\in N(i)$ is the nearest neighbor of $s_i$; and (iii) the output of a Deep Sets network over all neighbors \citep{zaheer2017}, $\xi_i=\big(|N(i)|^{-1}\sum_{j\in N(i)}\phi_\eta(v'_{ij}),\,\log(1+|N(i)|)\big)\in\mathbb R^{H+1}$, with element features $v'_{ij}=(s_j-s_i,\|s_j-s_i\|,\log(\|s_j-s_i\|+10^{-3}\delta_0),y_j)\in\mathbb R^{d+3}$ and a multilayer perceptron $\phi_\eta:\mathbb R^{d+3}\to\mathbb R^H$ whose last layer is affine. Only the recursive simulation of \cref{app:robustness} uses the inputs (iii).
\subsection{Further residual NVP models}

The neural scale correction (NVP-scale) corrects only the conditional scale, $\lambda=0$ and $\log r_i=b_S\tanh(g_i/b_S)$ with $b_S=2$ in \eqref{eq:semiparametric}, where $g_i$ is a neural network of the inputs (i). The NVP-mixture-T model uses the transformer network of the NVP-kernel-free model (\cref{app:kernelfree-models}), from the embeddings to the pooled vector, with the element features $v_{ij}$ of the NVP-mixture model in place of $f_{ij}$, and the pooled vector replaces the Deep Sets average $\omega_i$ in the input $\xi_i$ \eqref{eq:mixture-input}. This network weights the neighbors by their learned relevance for the target location instead of averaging them with equal weights. Near zero, the scaled hyperbolic tangents of the corrections \eqref{eq:semiparametric} differ from the identity only by a third-order term, $b_S\tanh(g/b_S)=g+O(g^3)$ and $b_M\tanh(e/b_M)=e+O(e^3)$, so that small corrections are not distorted.

\subsection{Models for the decomposition of the expected log score}
\label{app:diagmodels}

The fitted models of \cref{sec:exp-gap,app:gap} use the normal mixture family of the NVP-mixture model: the scale correction ($\lambda=0$ in \eqref{eq:semiparametric}) and the mean and scale correction ($\lambda=1$) of the base-model summary $(M^0,\log S^0)$, the mean and scale correction with the extended summary of \cref{app:ablation} as input, the NVP-mixture model, and the NVP-kernel-free model. The residual models have the network, the bounded corrections, and the training of the NVP-mixture model. As in the other experiments, each model is fitted on the field that is predicted (\cref{prop:decomposition}(b)). For $m=20$, the mean and scale correction of $(M^0,\log S^0)$, the NVP-mixture model, and the NVP-kernel-free model are also fitted on 16 independent fields of the same process. These fits are fixed predictors (\cref{prop:decomposition}(a)) and are evaluated on the field that is predicted with its training locations as conditioning sets. Further, to separate what the inputs of a correction can represent from what can be learned from data, we fit the conditional mean and log standard deviation of the local predictor directly by regression on the same inputs (gradient-boosted trees, cross-fitted over fields), which gives a Gaussian predictor whose loss is not affected by the likelihood-based training. The normal mixture models with two and five components of \cref{app:family-size} are the mean and scale correction of $(M_i^0,\log S_i^0)$ with another number of components.

\subsection{Network architectures and initialization}
\label{app:networks}

All multilayer perceptrons have two hidden layers of width $H=32$ with Gaussian error linear unit (GELU) activations. In the set networks of the NVP-mixture and NVP-mixture-T models, the standardized residual of every neighbor is clipped to $[-6,6]$. The weights of the output layers are drawn independently from the uniform distribution on $[-0.01H^{-1/2},\,0.01H^{-1/2}]$, where $H$ is the width of the hidden layers, and the biases are zero, so that a residual NVP model starts close to its fitted base model and a kernel-free model close to independent normal distributions with the mean and the standard deviation of the training responses. Small instead of zero weights let the components of a mixture separate: with zero weights, all components start identical and receive identical gradients. All other weights and biases have the default initialization of \texttt{PyTorch}, the query $\chi$ starts at zero, and the learned input scales start at $a=(1,\ldots,1)$. \Cref{app:robustness} reports the sensitivity of the results to the width, the depth, and the activation of the networks.

\section{Training and computational complexity}
\label{app:density}

\paragraph{Training.} The optimization budget is the same for all NVP models and all data sizes: at most 400 epochs per training round, early stopping after 40 epochs without improvement, and mini-batches of 128 factors up to $12{,}800$ training factors and of one hundredth of the training factors (at most $4{,}096$) above, i.e., approximately 100 gradient steps per epoch from $12{,}800$ to $409{,}600$ training factors. The learning rate is constant at $3\cdot10^{-3}$, and the weight decay is $10^{-4}$. Early stopping requires an improvement of the validation log score by more than $10^{-5}$, computed in the prediction geometry, i.e., with the validation locations conditioned on their nearest training locations. In our experiments, the validation set is drawn in the same way as the test set (except for the artist splits of the Song data, \cref{app:realdata}), so that the validation locations lie relative to the training locations like the locations at which we predict (\cref{sec:experiments,sec:exp-real}). Gradients are clipped at norm 10, and an additional $L_2$ penalty of $10^{-3}$ acts on the weights of the output networks, i.e., the networks that map the features to the parameters of the conditional distribution, such as $f_\eta$. The parameters of the base model of the residual NVP models are updated with the same learning rate and without weight decay, starting from the fit of the base model alone (\cref{app:base-models}). The weights of the epoch with the best validation log score are kept. With several training rounds, this holds for every round, and the next round continues from these weights. The NVP models use double precision (\cref{app:precision} compares single precision). In the sensitivity studies of \cref{app:robustness,app:init,app:hpo}, all fits of a model on a data set and split run on the same machine with the same number of threads.

\paragraph{Computational complexity.} For networks of width $H$, one epoch costs $O(n(mH^2+m^2H))$ operations with a transformer network over the neighbors and $O(nmH^2)$ with a Deep Sets network, plus $O(nm^3)$ for the kriging means and variances \eqref{eq:backbone} of a residual NVP model, $O(nH^2)$ for the multilayer perceptrons that are applied once per factor, and $O(nK)$ for a family with $K$ components. Since the parameters of the base model of a residual NVP model are estimated jointly with the networks, its kriging means and variances are recomputed in every epoch. An exact brute-force search of the neighbors on a GPU costs $O(n^2d)$ operations but is faster than a $k$-d tree for large $n$ and $d$ (\cref{app:cost}). Predictive distributions at $n_p$ locations cost $O(mn_p\log n)$ operations for the neighbor search plus $n_p$ times the cost of one factor. For the joint predictive density and joint draws (\cref{sec:prediction}), the neighbors are searched among the observed and the earlier prediction locations, which costs $O(m(n+n_p)\log(n+n_p))$ operations, and the density and every draw cost $n_p$ times the cost of one factor. \Cref{tab:runtime} reports fit and prediction times on simulated data and \cref{tab:real-runtime} the fit times on the real-world data sets.

\section{Simulated processes}
\label{app:processes}

\begin{figure}[ht!]
\centering
\includegraphics[width=\linewidth]{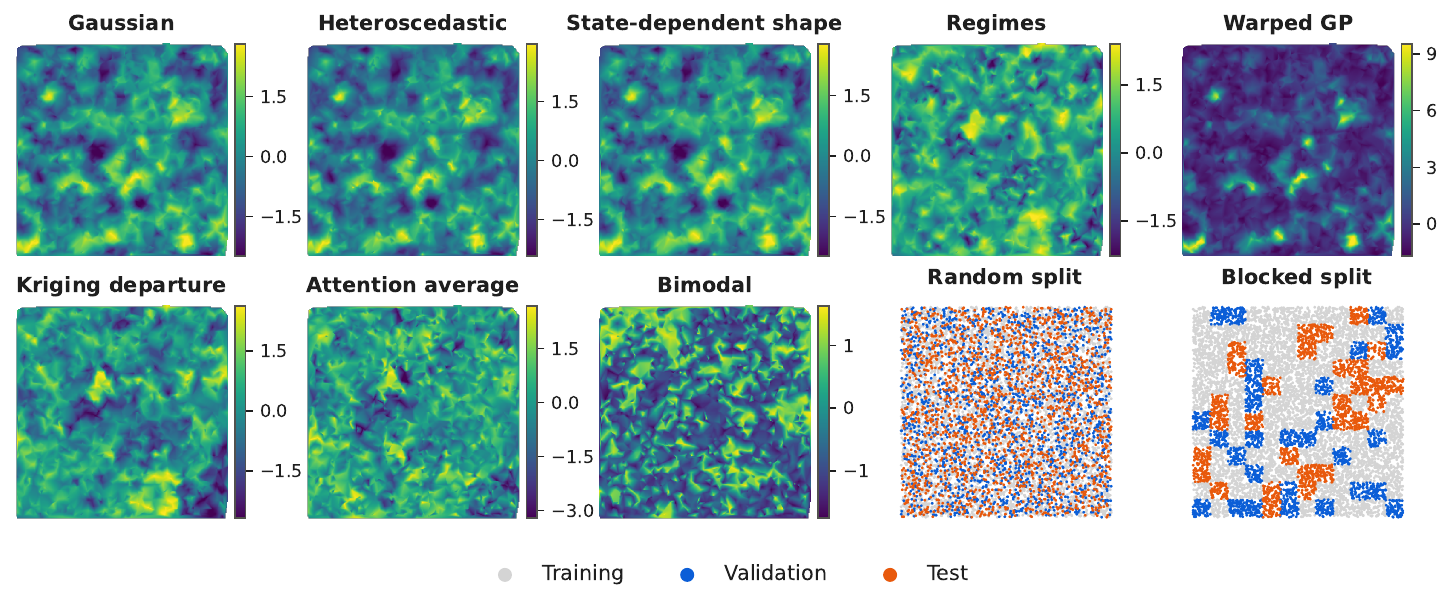}
\caption{One realization of each data-generating process of \cref{tab:generators} (observations including the measurement error, shown for $2{,}500$ locations on $[0,1]^2$, linearly interpolated, color scale clipped at the 1\% and 99\% quantiles) and the random and the blocked split of a data set with $10{,}000$ locations on $[0,2]^2$.}
\label{fig:generators}
\end{figure}

\Cref{tab:generators} defines the eight simulated processes of \cref{sec:design}, and \cref{fig:generators} shows one realization of each of them. The latent fields of the kriging-departure and the attention-average processes are themselves neural Vecchia processes. The effective range of a covariance function is the distance at which the correlation drops to $0.05$. \Cref{tab:further-generators} defines two further processes, which are used only in the checks of the network architectures and the bounds of the corrections (\cref{app:robustness}). The upwind process shifts the conditional mean of the latent values towards the residuals of the neighbors on one side of a location, which no symmetric covariance function represents.
\begin{table}[ht!]
\centering\small
\caption{Simulated processes. $f$: GP with a Mat\'ern covariance function ($\nu=3/2$, marginal variance 1, effective range $0.1$), simulated exactly for at most $10{,}000$ locations and with a Vecchia approximation with the 40 nearest predecessors in a random ordering otherwise; $w_i$: latent value at location $i$; $\mu_i$, $\sigma_i^2$: kriging mean and variance of $w_i$ given its 10 nearest predecessors $w_{N(i)}$ in a random generating ordering (the same covariance function); $\varepsilon_i$, $e_i$: independent standard normal variables; $\widetilde T_{\epsilon}$: moment-standardized sinh-arcsinh transformation with skewness parameter $\epsilon$ (tail parameter 1 unless stated otherwise).}
\label{tab:generators}
\begin{tabular}{@{}lp{0.72\linewidth}@{}}
\toprule
process & definition\\
\midrule
Gaussian & $y=f+0.3\,e$\\
heteroscedastic & $y=f+0.213\exp(\tanh f)\,e$\\
state-dependent shape & $y=f+0.3\,\widetilde T_{\epsilon}(e)$, $\epsilon=1.5\tanh f$\\
regimes & $w_i=\mu_i+\sigma_i\varepsilon_i$ with the kriging weights and variance of one of two covariance functions (effective ranges $0.032$ and $0.16$), chosen by the sign of the mean of $w_{N(i)}$; $y_i=w_i+0.3\,e_i$\\
warped GP & $y=(e^{0.8f}-1)/0.8+0.5\,e$\\
kriging departure & $w_i=\mu_i+\sigma_id_i+\sigma_ir_i\widetilde T_{\epsilon_i}(\varepsilon_i)$ (tail parameter $0.8$) with $d_i=\tanh(\zeta_{i,j^*}/2)$, $\log r_i=0.75\tanh(\log\varsigma_i)$, $\epsilon_i=1.5\tanh\bar\zeta_i$, where $\zeta_{ij}=(w_j-\mu_i)/\sigma_i$ for $j\in N(i)$, $j^*$ is the nearest neighbor, and $\bar\zeta_i$ and $\varsigma_i$ are the mean and the standard deviation of the $\zeta_{ij}$; $y_i=w_i+0.36\,e_i$\\
attention average & $w_i=\rho_i\sum_{j\in N(i)}a_{ij}w_j+(0.3+1.2\,\varsigma^{(a)}_i)(1-\rho_i^2)^{1/2}\varepsilon_i$, $\rho_i=\exp(-30\min_{j\in N(i)}\|s_j-s_i\|)$, $a_{ij}\propto\exp\{-30\|s_j-s_i\|+0.5\,w_j\operatorname{sign}(\bar w_i)\}$, where $\bar w_i$ is the mean of $w_{N(i)}$ and $\varsigma^{(a)}_i$ the $a$-weighted standard deviation of $w_{N(i)}$; $y_i=w_i+0.41\,e_i$; no covariance function\\
bimodal & $y_i=c_i+0.35\,\varepsilon_i$ with $c_i\in\{-1,1\}$, $P(c_i=1\mid y_{N(i)})=\{1+\exp(-1.75\sum_{j\in N(i)}v_{ij}y_j)\}^{-1}$, $v_{ij}\propto\|s_j-s_i\|^{-1}$ with $\sum_jv_{ij}=1$\\
\bottomrule
\end{tabular}
\end{table}

\begin{table}[ht!]
\centering\small
\caption{Further simulated processes, with $w_i$, $\mu_i$, $\sigma_i$, $\varepsilon_i$, $e_i$, and $\zeta_{ij}$ as in \cref{tab:generators}.}
\label{tab:further-generators}
\begin{tabular}{@{}lp{0.70\linewidth}@{}}
\toprule
process & definition\\
\midrule
warped heteroscedastic & the heteroscedastic process (including its noise) transformed by $u\mapsto\sinh((\arsinh u+0.8)/0.8)$\\
upwind & $w_i=\mu_i+1.5\,\sigma_i\tanh\big(\sum_{j\in N(i)}v_{ij}\zeta_{ij}\big)+\sigma_i\varepsilon_i$, $v_{ij}\propto\cos\vartheta_{ij}/\|s_j-s_i\|$ for the neighbors with $\cos\vartheta_{ij}>0$ and $v_{ij}=0$ otherwise, $\sum_jv_{ij}=1$, where $\vartheta_{ij}$ is the angle of $s_j-s_i$ to the first coordinate axis; $y_i=w_i+0.37\,e_i$\\
\bottomrule
\end{tabular}
\end{table}

\FloatBarrier

\section{Oracle computations}
\label{app:oracle}

\paragraph{Setting.} The fields of \cref{sec:exp-gap} have $n=1{,}000$ locations drawn uniformly on a square of side length $0.4^{1/2}$, i.e., at the same density as in \cref{sec:exp-main}, with random and blocked splits. The six processes are the simulated Gaussian, the regime, the heteroscedastic, and the warped Gaussian process of \cref{tab:generators} and two noise-free processes whose conditional distributions are available in closed form. These two use the GP $f$ of \cref{tab:generators}: the transformed Gaussian process $y=\sinh((\arsinh f+0.8)/0.8)$ and the Student-$t$ process $y=V^{1/2}f$ with one random variance factor $V\sim\text{inverse gamma}(2.5,2.5)$ per field, i.e., 5 degrees of freedom. The full-information and the local predictors are computed at 60 randomly chosen test locations per field (30 for the regime process), since the local predictor of every test location requires its own MCMC run, which samples almost all values of the field for the regime and the two noise-free processes. We use $m\in\{10,20,40\}$ for random splits, $m=20$ for blocked splits, and 20 fields per setting. For the regime process, whose Gibbs sampler is the most expensive, we use 10 fields, $m=20$, and random splits only.

\paragraph{Overview.} Except for the two noise-free processes, the processes of \cref{sec:exp-gap} consist of a latent field observed with measurement error. The full-information predictor $p(\cdot\mid y_O,G)$ and the local predictor $p(\cdot\mid y_N,G)$ are therefore computed by Markov chain Monte Carlo over the latent values given the observed values, and the predictive density at the test value is the average over the draws of the observation density integrated over the full conditional distribution of the latent value at the test location, a doubly Rao--Blackwellized estimate \citep{gelfand1990}. For the simulated Gaussian process, both predictors are available in closed form. Expectations are approximated by averages over test locations and independent fields using the held-out test values.

\paragraph{Samplers.} For the other processes whose latent field is a GP (the heteroscedastic and the warped Gaussian process), we use Hamiltonian Monte Carlo with a diagonal mass matrix adapted in windows and dual-averaging step sizes, in coordinates whitened by the Laplace approximation of the posterior of the latent values. For the local predictor, only the latent values at the $m$ conditioning locations and at the target enter, since they form a marginal of the GP, whereas for the full-information predictor, all $n$ latent values enter. Given the other latent values, the latent value at the target is Gaussian, and the observation density is integrated over it by quadrature on $801$ points. For the regime process, whose density is discontinuous where the regime changes, we use chromatic Gibbs sampling over all latent values with grid-exact full conditionals that include the noise terms of the conditioning responses, and the predictive density integrates the noise over the full conditional of the latent value at the target. We use four chains with 600 warm-up and $1{,}000$ retained iterations per chain for Hamiltonian Monte Carlo and, for the Gibbs sampler, $1{,}000$ and $2{,}500$ iterations for the local and $2{,}000$ and $4{,}000$ for the full-information predictor, and we record the split $\widehat R$ without rank normalization \citep{vehtari2021} for every target. For the processes with measurement error, every latent draw is combined with two independent draws of the noise. For the two noise-free processes, the same Hamiltonian Monte Carlo sampler runs on their exact joint densities, whitened by a Gaussian with the generator's covariance.
\paragraph{Densities of sampled conditionals.} Per target, the Gaussian, the sinh-arcsinh, the rational-quadratic spline, and the normal mixture family ($K=3$; \cref{app:families}) are fitted to the draws by maximum likelihood (500 Adam steps with learning rate $0.05$, starting from the mean and the standard deviation of the draws; the Gaussian by its moments). The cross-validated density estimate in \cref{tab:oracle-check} chooses among the Gaussian, the sinh-arcsinh, the spline, and the normal mixture fits to a random half of the draws by their log density on the other half and evaluates the chosen fit, refitted on all draws, at the test value.

\paragraph{Accuracy.} \Cref{tab:oracle-check} compares the log densities at the test values estimated from the draws with their closed forms for the transformed Gaussian process, the Student-$t$ process, and the simulated Gaussian process, and with the doubly Rao--Blackwellized density for the heteroscedastic and the warped Gaussian process. For the simulated Gaussian process, the density estimators use $4{,}000$ independent draws of the closed form. The cross-validated choice among parametric fits of the draws deviates from the reference by at most $0.007$ on average, both for the full-information and for the local predictor, and the Rao--Blackwell estimate by at most $0.010$. The log densities of the full-information and the local predictor in \cref{sec:exp-gap} are therefore the closed forms and, for the other processes, the doubly Rao--Blackwellized densities. The draws enter only through the fits of the families and through the mean and the variance of the local predictor, which give the mean and variance losses and the regressions of the moments (\cref{app:gap}).

\begin{table}[ht!]
\centering\scriptsize
\caption{Estimated minus reference log density at the test values (mean over fields $\pm2$ standard errors) for density estimators applied to the MCMC draws (for the Gaussian process, independent draws of the closed form) of the full-information predictor (all observed) and the local predictor ($m=20$), random and blocked splits combined. Reference: the closed form for the first three processes and the doubly Rao--Blackwellized density for the last two. CV: cross-validated choice among the four parametric fits. Rao--Blackwell: average of the full conditional densities of the generator (noise-free processes) or of the observation density over the latent draws (latent-field processes). ``--'': no Rao--Blackwell estimate (independent draws).}
\label{tab:oracle-check}
\adjustbox{max width=\linewidth}{\input{tables/oracle_check.tex}}
\end{table}

\paragraph{Hidden generating orderings.} For sequential processes with a hidden ordering, the draws are from $p(\cdot\mid y_N,G)$ rather than from $p(\cdot\mid y_N)$, so that the computed family oracle is the best member of $\mathcal F$ given the generating graph, $q^\star_{\mathcal F,G}(\cdot\mid y_N,G)=\arg\min_{f\in\mathcal F}\KL(p(\cdot\mid y_N,G)\,\|\,f)$, and the excess loss that we report is
\[
\begin{aligned}
&\E\big[-\log q(Y_i\mid Y_N,\hat\eta)\big]-\E\big[-\log q^\star_{\mathcal F,G}(Y_i\mid Y_N,G)\big]\\
&\quad=\Delta+I(Y_i;G\mid Y_N)-\E\big[\KL\big(p(\cdot\mid Y_N,G)\,\big\|\,q^\star_{\mathcal F,G}(\cdot\mid Y_N,G)\big)\big],
\end{aligned}
\]
with $\Delta$ of \cref{prop:decomposition}(b), which equals the model gap $\E[\KL(p(\cdot\mid Y_N)\,\|\,q(\cdot\mid Y_N))]$ for a fixed predictor. The mean and variance losses of \eqref{eq:gaussian-split} likewise use the moments given $G$.

\paragraph{Convergence.} The largest split $\widehat R$ over the targets of a field is at most $1.05$ on all fields of the processes with a latent Gaussian field and of the two noise-free processes. For the regime process, the Gibbs sampler mixes more slowly (largest split $\widehat R$ over the targets of a field up to $2.02$), so that the regime results are less precise than those of the other processes. The Monte Carlo error of the doubly Rao--Blackwellized densities is part of the variation across fields and thus of the reported standard errors.

\paragraph{Summary predictor.} The summary predictor $p(y_i\mid\Psi_i)$ of \cref{app:proofs} is approximated by a conditional density of $y_i$ given $(M^0,\log S^0)$, a mixture of eight normal distributions, which is fitted by maximum likelihood to the values at the validation and test locations of 300 independent fields of every process and evaluated at the test values of \cref{sec:exp-gap}. Since the model gap given the summary in \eqref{eq:summary} is non-negative, its expected log score minus that of the local predictor is an upper bound of the summary gap, up to Monte Carlo error. Since \cref{prop:summary} assumes fixed base-model parameters, these are fixed at their estimates on 16 further fields of the process. The networks of this mixture, multilayer perceptrons with two hidden layers of width 64, map the standardized base-model summary to the weights, means, and log standard deviations of the eight components. They use double precision and are fitted by Adam with early stopping on the values of one fifth of the fields, which are used only for early stopping. With 100 instead of 300 training fields, the estimates of the summary gap change little (\cref{tab:summary-gap}). This shows that they are stable in the number of training fields, but not that the approximation error of the networks is small. Such an error loosens the upper bound without invalidating it.

\paragraph{Regressions of the moments.} The gradient-boosted regressions of the moments of the local predictor (\cref{app:diagmodels,app:gap}) use the histogram-based gradient boosting of \texttt{scikit-learn} \citep{pedregosa2011}, which stores the gradients and Hessians of its loss in single precision.

\paragraph{Full-information predictor of the main study.} We compute the full-information predictor of the main study (\cref{sec:exp-main}) for the simulated Gaussian, the heteroscedastic, the state-dependent shape, and the warped Gaussian process. For the remaining four processes, this computation is not feasible with $n=10{,}000$ locations. The full-information predictors are computed with the samplers of this section with all $n=10{,}000$ latent values and under the law from which the fields are simulated, i.e., with the covariance matrix of the latent GP (\cref{tab:generators}): in closed form for the simulated Gaussian process and by Hamiltonian Monte Carlo with 600 warm-up and 500 retained iterations per chain for the other latent GPs (largest split $\widehat R$ over the test locations of a data set at most $1.11$, except for one data set with $1.59$, whose log score changes by $0.001$ with chains four times longer). For the regime process, the Gibbs sampler with $1{,}500$ warm-up and $1{,}500$ retained iterations does not mix for $n=10{,}000$, and its results are not reported.

\section{Baselines and hardware}
\label{app:baselines}

The experiments are run on machines with AMD EPYC and Intel Xeon processors and NVIDIA RTX 4090, RTX PRO 6000, and A100 GPUs. Because of their computational cost, NNMP, the deep GP, and the NIG SPDE are fitted to the first 10 of the 20 simulated data sets per setting of \cref{sec:exp-main}. Unless stated otherwise, the baselines use double precision. The neural kriging model is described in \cref{app:kernelfree-models}. 

\paragraph{Gaussian processes.} \texttt{GPBoost} \citep{sigrist2022} with a Mat\'ern covariance (smoothness as in \cref{sec:design,sec:exp-real}, for the simulated data the value $\nu=3/2$ of the simulated processes that use a Mat\'ern covariance function), a nugget, a constant mean and linear effects of the additional covariates, estimated by maximizing the (approximate) marginal likelihood; the Vecchia approximation with the conditioning sets of \cref{sec:design}; the exact GP for the simulated data of \cref{sec:exp-main} and the real-world data sets with fewer than $2{,}500$ locations; the Vecchia-inducing-points full-scale approximation \citep{gyger2026vif} with 200 inducing points (not run on the two smallest real data sets, whose 215 to 280 training locations are hardly more than the inducing points); and the heteroscedastic GP, whose mean and log noise variance are each the sum of a constant, linear effects of the additional covariates, and a Vecchia-approximated Mat\'ern GP, fitted by a Fisher--Laplace approximation. The predictive density of the heteroscedastic GP integrates the Gaussian observation density over the approximate predictive distribution of the latent log noise variance by a trapezoidal rule over a range of the log noise variance that contains all modes of the integrand. The heteroscedastic GP is not run on the higher-dimensional data sets. With ARD, GP Vecchia and, on the real-world data, GP VIF start from the default initial values of \texttt{GPBoost}. For the real-world data sets with additional covariates, we further use the GPBoost algorithm \citep{sigrist2022} (`boosted GP'), in which the mean is an ensemble of regression trees of the additional covariates that is learned jointly with the covariance parameters of a Vecchia-approximated GP. Following \citet{koster2026}, we choose its tuning parameters with 100 trials of SMAC \citep{lindauer2022}, with the log score on the validation set as the criterion and without the time limit. The search space is that of the examples of \texttt{GPBoost}, with the smoothness $\nu\in\{1/2,3/2,5/2\}$ as a further, ordered parameter. In every trial, the number of boosting iterations (at most $1{,}000$) is chosen by early stopping on the same score with a patience of 20 iterations. The model is then refitted on the training set with the chosen parameters and number of iterations, so that the trees and the covariance parameters belong to the same iteration. On the Jura data, the criterion is the log score of the 4-fold cross-validation over the training and validation locations (\cref{app:realdata}).

\paragraph{NNnGP.} We run the authors' code \citep{fu2026} unchanged through a wrapper: a maximin order, coordinates scaled with the training locations to the unit square by one factor for both coordinates, standardized responses, a mean that is linear in the coordinates and, for data with additional covariates, in their standardized values, empirical-Bayes estimation of all parameters (preset \texttt{all\_eb}), a mean-field variational guide with learning rate $10^{-2}$, and 500 variational and 500 predictive samples. The number of iterations is chosen for every fit by the validation log score among $5{,}000$, $10{,}000$, and $20{,}000$ iterations of one run. The authors' default for their Montana experiment is a normalizing-flow guide (three flows, hidden layers of width 1024, learning rate $2\cdot10^{-4}$, $15{,}000$ iterations), which needs about two days per fit for $6{,}000$ training locations. Given a posterior draw of the latent values at the training locations, the code draws the latent value at every prediction location independently from its Gaussian conditional distribution given its nearest neighbors, so that the predictive distribution is a mixture over the posterior draws of Gaussian distributions. On the 3D road data, it exceeds the time limit. For inputs with $d>2$ (\cref{sec:exp-dim,sec:exp-real}), we run the code unchanged on the inputs scaled to $[0,1]$ per input. The covariance function of NNnGP is isotropic. Its RMSE is much larger than that of most other models on two higher-dimensional data sets: on the Puma32H data, its isotropic distances over 32 mostly irrelevant inputs leave the nearest training locations far away, and on the Superconductivity data, most test locations have two training locations with identical inputs among their neighbors, which makes its kriging weights ill-conditioned, so that they amplify the noise of the variational draws. On three PRISM splits of the authors' Montana experiment, our wrapper is as accurate as the authors' pipeline with their default settings (RMSE $0.172$ compared to $0.171$, with similar coverage of the 95\% predictive intervals) at a fraction of its computational cost.

\paragraph{NNMP.} The nearest-neighbor mixture process of \citet{zheng2023} models every conditional distribution as a mixture of bivariate transition kernels, one for each of the $m$ nearest neighbors, with weights that depend on the distances to the neighbors. We use the authors' R package \texttt{nnmp} with the Gaussian NNMP of their simulation study: Gaussian marginal distributions with a linear trend in the coordinates and, for data with additional covariates, in their standardized values, bivariate Gaussian transition kernels, $m=20$ neighbors in a random order as for GP Vecchia and the NVP models, the default priors, the authors' tuning parameters of the random-walk Metropolis steps, and $30{,}000$ MCMC iterations, of which the first $10{,}000$ are discarded and every tenth is kept. The coordinates are scaled with the training locations to the unit square by one factor for both coordinates, and the responses are standardized. The log score is computed from the $2{,}000$ posterior predictive samples by a kernel density estimate with the R package \texttt{scoringRules} \citep{jordan2019}. On some simulated and real-world data sets, this estimate is numerically zero at some test values, and the log score of NNMP is infinite. With the $m=10$ neighbors of the authors' simulation study instead of $m=20$, NNMP is clearly worse on the bimodal process of \cref{sec:exp-main} and better by at most $0.001$ on the other processes (results not tabulated). A fit with $6{,}000$ training locations takes about one hour on one CPU core. On the 3D road, Protein, Superconductivity, Song, and Buzz data, whose repeated inputs put neighbors at distance zero, its MCMC stops with an error (a missing value in a Metropolis step). For inputs with $d>2$, all inputs are the coordinates (isotropic distances on the inputs scaled to $[0,1]$ per input), with the package's default priors and starting values extended to $d$ coordinates, and inputs that are linear combinations of other inputs on the training set are removed.

\paragraph{Deep GP.} The two-layer deep GP of \citet{sauer2023} with Vecchia approximations (R package \texttt{deepgp}, version 1.2.3, two layers with $m=20$ neighbors), which learns a warping of the inputs, fitted by MCMC with $3{,}000$ iterations, of which the first $1{,}000$ are discarded and every tenth is kept. The package default of $10{,}000$ iterations is too expensive for our experiments (\cref{tab:runtime} reports the fit times with $3{,}000$ iterations). The inputs, i.e., the coordinates and, for data with additional covariates, also these covariates, are scaled to the unit cube and the responses standardized, and the predictive distribution is the mixture over the 200 posterior draws. On the Song and Buzz data, it runs out of memory.

\paragraph{NIG SPDE.} The Mat\'ern SPDE model with $\alpha=2$ driven by normal-inverse Gaussian noise and observed with Gaussian measurement error \citep{bolin2014,wallin2015}, fitted with the R package \texttt{ngme2} (version 1.0.1) by stochastic gradient descent ($2{,}000$ iterations, four chains, the default start values) on a triangular mesh that covers the training, validation, and test locations, with maximal inner edge length $1.5(|\mathcal D|/n)^{1/2}$, where $|\mathcal D|$ is the area of the bounding box of the $n$ training locations. The estimates of the NIG model depend on the seed of the stochastic gradient descent: e.g., its log scores range from $1.08$ to $1.43$ for six seeds on one simulated data set, whereas those of the Gaussian SPDE model differ by less than $0.001$. We therefore fit the model with NIG and with Gaussian driving noise with two seeds each and use the fit with the best validation log score. Its fit time is the sum of these four fits, including their predictions for the validation set, and the time limit of four hours applies to the four fits together. On the simulated data, this choice is mostly the Gaussian driving noise, so that the NIG SPDE mostly reduces to a Gaussian SPDE model there, whereas on the real-world data, it is mostly the NIG noise. On the heteroscedastic process, the NIG model ends with too large estimates of the range and of the measurement noise for every setting that we tried, although the package recovers the parameters of data simulated from its own model. Given the mixing variables of the NIG noise, the latent field is Gaussian, so that the predictive distribution is the mixture, over 200 posterior draws of the mixing variables from the Gibbs sampler of the package, of the Gaussian conditional distributions of the latent field given the training data and these draws, plus the measurement error. For the NIG noise, this Monte Carlo approximation biases the log scores upward, since the logarithm of a Monte Carlo average of densities underestimates the log density on average. The model is defined for two-dimensional locations only. Additional covariates that are constant on the training locations are left out.

\paragraph{GP-t.} A GP with a Student-$t$ likelihood \citep{vanhatalo2009}, fitted with \texttt{GPBoost} with the Vecchia approximation of GP Vecchia and a Fisher--Laplace approximation of the marginal likelihood. The approximate marginal likelihood can yield degenerate fits with fewer than two degrees of freedom and a scale close to zero, which interpolate the data. We therefore fit six versions, with the degrees of freedom estimated from the default start and from $10$, fixed at $4$, $10$, and $30$, and with the Gaussian likelihood, and use the one with the best validation log score. The time limit of four hours applies to the six fits together. The predictive density is computed by writing the Student-$t$ likelihood as a scale mixture of normal distributions: given the mixing variable, the integral over the latent value is Gaussian, and the mixing variable is integrated by a trapezoidal rule in its logarithm.

\paragraph{NGBoost.} Natural gradient boosting \citep{duan2020} with the authors' Python package \texttt{ngboost} (version 0.6.1) and their defaults: a normal predictive distribution whose mean and log standard deviation are ensembles of regression trees of depth three, fitted with the natural gradient of the log score and a learning rate of $0.01$. The inputs of a location are its coordinates (for $d>2$, the inputs scaled to $[0,1]$ per input) and, for data with additional covariates, these covariates, and, for each of its $m=20$ nearest training locations in the order of their distances, the response, the distance, the offset to the location, and the additional covariates. The neighbors of a training location are the other training locations. The responses are standardized. The number of boosting iterations is chosen by the validation log score among at most $2{,}000$, the number of the experiments of \citet{duan2020}, with early stopping after 200 iterations without improvement, and the model is not refitted on the training and validation data. The inputs contain no kriging mean or variance, since these would require a GP fitted separately.

\paragraph{Transport maps.} The \texttt{batram} implementation of \citet{chakraborty2026} (\texttt{EstimableShrinkTM}, nonlinear map components with a Mat\'ern-$3/2$ parametric kernel, maximin order, 30 neighbors), fitted by Adam with cosine annealing (500 full-batch steps, learning rate $0.01$) on unstandardized data with an initial parametric length scale of $0.1$. The transport map of \citet{katzfuss2024} is the map without shrinkage of the same package (\texttt{SimpleTM}), fitted in the same way. In a check on versions of the warped Gaussian and the heteroscedastic process without measurement error, the authors' mini-batch settings, other learning rates, and an initial length scale of $1$ changed its held-out log density little, and the per-location standardization of the authors' simulation study made it worse. More steps improve ShrinkTM with several realizations, with $2{,}000$ steps by up to about $0.06$ per location on average for the simulated and the real-world data on common locations of \cref{app:replicates} (results not tabulated), but make it unreliable with one realization: they improve it on some data sets and make it much worse on others, up to non-finite scores. We therefore use 500 steps for all numbers of realizations.

\section{Real-world data sets}
\label{app:realdata}

\Cref{tab:realdata} lists the nineteen real-world data sets: eight spatial data sets with a single realization, eight higher-dimensional data sets, and three replicated spatial data sets.

\paragraph{Sources.} The Jura data \citep{goovaerts1997} and the SIC97 data are taken from the R package \texttt{gstat} \citep{pebesma2004}, the North American rainfall, ozone, and Colorado data from the R package \texttt{fields} \citep{nychka2021}, the house prices of Lucas County from the R package \texttt{spData} \citep{bivand2026}, the PRISM Montana data from the code repository of \citet{fu2026}, and the GHCN data from the Global Historical Climatology Network-Daily database \citep{menne2012}. The 3D road data are the altitudes of the road network of North Jutland \citep{kaul2013}, with the longitude and latitude projected to kilometers ($434{,}874$ records at $397{,}978$ distinct locations, where the records at one location differ in altitude by at most $0.4$ meters), and the water vapor data are the $100{,}000$ pixels of \citet{gyger2026vif}. The coordinates of the North American rainfall, PRISM, MODIS, ozone, Colorado, and GHCN data are longitude and latitude in degrees, and the distances between their locations are Euclidean distances in these coordinates. Of the higher-dimensional data sets, Kin40K, Protein, and Power are data sets of \citet{gyger2026vif}, obtained from the authors' repository, and Superconductivity \citep{hamidieh2018}, Puma32H (pumadyn-32nh of the DELVE collection), and Sulfur (the first of the two responses of the sulfur recovery unit of \citealp{fortuna2007}) are obtained from the OpenML repository \citep{vanschoren2014}. Song, the year prediction data of the Million Song Dataset \citep{bertinmahieux2011}, and Buzz, the Twitter data of \citet{kawala2013}, are obtained from the UCI Machine Learning Repository.

\paragraph{Splits.} For Song, we use, in addition to random splits, the split of the repository whose test set consists of the last $51{,}630$ songs, none of whose artists occurs among the other songs, and draw the validation set, 20\% of all songs, at random from the other songs (artist splits). The data contain no artist identifiers, so that the validation songs can share artists with the training songs. In the random and the artist splits, all observations with identical inputs are in the same part, so that no validation or test observation has a copy of its inputs in the training data. This concerns the 3D road, Protein, Superconductivity, Song, and Buzz data. For the MODIS data, the $42{,}740$ pixels inside the cloud mask of \citet{heaton2019} with observed temperatures are the test set, and the $105{,}569$ pixels outside the mask are used for training and validation. The validation set consists of the observed pixels inside a shifted copy of the mask, with a different shift for each of the ten splits. The shift is drawn at random among those for which the validation pixels make up 15\% to 30\% of the observed pixels and lie as far from the remaining training pixels as the test pixels: the mean and the 90\% quantile of the distance to the nearest training pixel differ by at most 15\% between the validation and the test pixels. Since the test set is the same for all ten splits, the standard errors reflect the variation of the validation set and of the fits. The blocked splits of the other spatial data sets are based on a $4\times4$ grid for fewer than $2{,}500$ locations and on a $6\times6$ grid otherwise. They assign 20\% of the non-empty grid cells to the test set and 20\% to the validation set, so that, on irregular domains, the share of the test locations varies between the splits, e.g., between 2\% and 51\% for the Lucas County data. The blocked splits with an exclusion buffer, which we use for the North American rainfall, PRISM, Lucas County, and water vapor data, remove the training locations within three median nearest-neighbor distances (among the distinct locations) of a held-out location. Results are averaged over 20 splits for the spatial data sets with fewer than $2{,}500$ locations and over 10 splits otherwise, except for the 3D road data with 5 random and 5 blocked splits, and over 5 random splits for the higher-dimensional data sets, with 5 artist splits in addition for the Song data.

\paragraph{Scaling and trend.} Except for the task on common locations (\cref{app:replicates}), no observation is removed from the real-world data sets, and every scaling that we apply uses only the training observations of a split: the input variables of the higher-dimensional data sets are scaled to $[0,1]$ with their minimum and maximum over the training observations, input variables that are constant on them are left out, and the models standardize the responses and the additional covariates with the training observations. The log scores are on the original scale of the responses, except for the replicated data (\cref{app:replicates}). A linear trend in the coordinates of the MODIS data enters the mean of the GP baselines, the base models of the NVP models, NNMP, and the NIG SPDE in the same way as additional covariates, but not the inputs of the networks. The kernel-free models, the neural kriging model, the deep GP, and NGBoost do not use it, and the mean of NNnGP is linear in the coordinates anyway.

\paragraph{Smoothness and cross-validation.} The smoothness $\nu$ is chosen on validation data (\cref{sec:exp-real}) and not by the likelihood, since the likelihood weighs mostly the behavior at short distances, whereas a rougher smoothness can predict better where the predictions extrapolate far from the data, e.g., inside the cloud mask of the MODIS data and for blocked splits of the PRISM data. On the Jura and SIC97 data, whose validation sets contain fewer than 100 locations, the choice of $\nu$ uses the log score of a 4-fold cross-validation instead of the validation log score. The cross-validation partitions the training and validation locations of a split into 4 folds, which consist of grid cells for blocked splits and of random locations for random splits. For every value of $\nu$, the model is fitted four times with one fold held out, the choice uses the log score averaged over all these locations, and the chosen model is the one fitted on the training locations. The time limit of four hours applies to these four fits and the fit on the training locations together.
\begin{table}[ht!]
\centering\footnotesize
\caption{Real-world data sets: number of observations $n$, dimension $d$ of the inputs (spatial coordinates or input variables) that define the neighbors, and number of additional covariates $d_x$ that enter the mean. Additional covariates: Jura, indicators of the land use and the rock type; North American rainfall, the elevation; Lucas County, the age, the log living area, the numbers of bedrooms and bathrooms, the log lot size, the sale year, and an indicator of several stories; Colorado and GHCN, the elevation.}
\label{tab:realdata}
\begin{tabular}{@{}lrrrrp{0.40\linewidth}@{}}
\toprule
data set & $n$ & $d$ & $d_x$ & realizations & response\\
\midrule
Jura & 359 & 2 & 7 & 1 & log cadmium concentration\\
SIC97 & 467 & 2 & 0 & 1 & square-root rainfall\\
North American rainfall & $1{,}720$ & 2 & 1 & 1 & log summer precipitation\\
PRISM Montana & $40{,}779$ & 2 & 0 & 1 & standardized log precipitation\\
Lucas County & $25{,}357$ & 2 & 7 & 1 & log sale price\\
3D road & $434{,}874$ & 2 & 0 & 1 & altitude of the road network\\
water vapor & $100{,}000$ & 2 & 0 & 1 & water vapor\\
MODIS temperatures & $148{,}309$ & 2 & 0 & 1 & land-surface temperature\\
\addlinespace
Kin40K & $40{,}000$ & 8 & 0 & 1 & forward kinematics of a robot arm\\
Protein & $45{,}730$ & 9 & 0 & 1 & root mean square deviation of protein structures\\
Power & $52{,}416$ & 5 & 0 & 1 & electric power consumption\\
Superconductivity & $21{,}263$ & 79 & 0 & 1 & critical temperature of superconductors\\
Puma32H & $8{,}192$ & 32 & 0 & 1 & angular acceleration of a simulated robot arm\\
Sulfur & $10{,}081$ & 5 & 0 & 1 & gas concentration in a sulfur recovery unit\\
Song & $515{,}345$ & 90 & 0 & 1 & release year of a song\\
Buzz & $583{,}250$ & 77 & 0 & 1 & log of one plus the mean number of active discussions of a topic on Twitter\\
\addlinespace
ozone & $153$ & 2 & 0 & 89 & daily 8-hour ozone concentration\\
Colorado & $358$ & 2 & 1 & 57 & July maximum temperature (years with at least 150 stations)\\
GHCN & $6{,}654$ & 2 & 1 & 365 & daily maximum temperature in 2023\\
\bottomrule
\end{tabular}
\end{table}

\section{Additional results}
\label{app:extra}

In the tables and figures of this section, lower values of the log score, the root mean squared error, the energy score, and the negative log density are better. Paired differences are a variant minus its reference, so that negative values favor the variant. In tables of scores, bold face marks the best numerical mean among the fitted models that are evaluated on all data sets or splits. In tables of paired differences, it marks differences that are larger than two standard errors and than $0.0005$ in absolute value.

\subsection{Comparison of NVP models and baselines}

\Cref{tab:main-random,tab:main-blocked} report the log scores of all models for the simulated data of \cref{sec:exp-main}, and \cref{tab:main-rmse} the root mean squared error of the predictive mean. NNnGP, NNMP, and NGBoost improve on GP Vecchia on at most two processes, and the deep GP and the NIG SPDE are about as good as or worse than GP Vecchia on most processes. GP VIF and, on most processes, the heteroscedastic GP have essentially the same log scores as GP Vecchia. The central 90\% predictive intervals of NVP-mixture cover between 89\% and 90\% of the test values on all processes and both types of splits, those of GP Vecchia between 89\% and 96\%, and those of the other models between 84\% and 96\% (results not tabulated, without NNnGP).

\begin{table}[htp!]
\centering\scriptsize
\caption{Log score for random splits, $n=10{,}000$, and $m=20$ (mean $\pm2$ standard errors over 20 simulated data sets; 10 for NNMP, the deep GP, and the NIG SPDE). ``--'': the full-information predictor is not computed.}
\label{tab:main-random}

\adjustbox{max width=\linewidth}{\input{tables/main_random.tex}}
\end{table}

\begin{table}[htp!]
\centering\scriptsize
\caption{Log score for blocked splits; otherwise as \cref{tab:main-random}.}
\label{tab:main-blocked}
\adjustbox{max width=\linewidth}{\input{tables/main_blocked.tex}}
\end{table}

\begin{table}[htp!]
\centering\scriptsize
\caption{Root mean squared error of the predictive mean for random (top) and blocked (bottom) splits, $n=10{,}000$, and $m=20$; otherwise as \cref{tab:main-random}.}
\label{tab:main-rmse}
\adjustbox{max width=\linewidth}{\input{tables/main_random_rmse.tex}}

\medskip
\adjustbox{max width=\linewidth}{\input{tables/main_blocked_rmse.tex}}
\end{table}

\FloatBarrier
\subsection{Transformer conditioners and the family of NVP-kernel-free}
\label{app:transformer}

\Cref{tab:transformer} compares the Deep Sets and the transformer conditioners (\cref{sec:kernelfree,app:kernelfree-models}) in the NVP-kernel-free model and in the set network of the NVP-mixture model. For NVP-kernel-free, the transformer conditioner is better than the Deep Sets conditioner on most simulated processes and real-world data sets, and the main text therefore uses it. With the transformer conditioner, the normal mixture family (NVP-kernel-free) is better than the Gaussian family (NVP-kernel-free-Gaussian; \cref{tab:main-random,tab:main-blocked,tab:real-ls}) on most simulated processes, most clearly on the bimodal process, and on most real-world data sets. In the NVP-mixture model, the transformer network (NVP-mixture-T) changes the log scores little on most simulated processes and improves them for random splits of several of the larger real-world data sets, with longer fit times on most data sets (\cref{tab:real-runtime}).

\begin{table}[ht!]
\centering\scriptsize
\caption{Deep Sets and transformer conditioners: log scores of NVP-kernel-free and NVP-mixture with either conditioner and paired difference $\Delta$ (transformer minus Deep Sets, $\pm2$ standard errors). Top: simulated processes ($n=10{,}000$, $m=20$, 20 data sets); middle: spatial real-world data with $(n,d)$; bottom: higher-dimensional data sets (5 splits per row).}
\label{tab:transformer}
\adjustbox{max width=\linewidth}{\input{tables/transformer.tex}}
\end{table}

\FloatBarrier
\subsection{Ablation of NVP-mixture}
\label{app:ablation}

The NVP-mixture model has four parts: it corrects the kriging mean and scale of its base model, its conditional distributions are normal mixtures, and its corrections see all neighbors through a Deep Sets network. We keep the scale correction and vary the other three parts. To separate the information about the neighborhood from the architecture that represents it, we vary the input of the correction in three steps, each with the Gaussian and the mixture family: the base-model summary $(M_i^0,\log S_i^0)$, the extended summary, which adds eight summaries of the conditioning set (the inputs (ii) of \cref{app:inputs}), and the input \eqref{eq:mixture-input} with the Deep Sets network. Further, we fit the NVP-mixture model without the mean correction. All variants use the bounded corrections \eqref{eq:semiparametric}, the same base model, the network, and the training of the NVP-mixture model. \Cref{tab:ablation-main,tab:ablation} report their log scores on the simulated processes and on the spatial real-world data, and \cref{tab:ablation-paired} gives the paired differences between the inputs of the correction. On the real-world data, every variant chooses its smoothness for every split on the validation data, like the models of \cref{sec:exp-real}.

We observe the following. First, the base-model summary alone yields most of the improvement over GP Vecchia where the non-Gaussianity is in the variance or the shape, e.g., on the heteroscedastic and the bimodal process, and the mixture family accounts for the gains on the bimodal process and for blocked splits of the warped Gaussian process. Second, the eight summaries of the conditioning set improve on the base-model summary where the conditional distribution depends on individual neighbors (regime, attention-average, and kriging-departure process), and they change little on the other processes. On the real-world data, they improve on it for random splits on all data sets except the two smallest, by a substantial part of the improvement over GP Vecchia. Third, on the simulated processes, the Deep Sets network provides nothing beyond these summaries and is even slightly worse on the three processes on which they help. On the real-world data, it improves further on the largest data sets for random splits, but not for blocked splits. Fourth, without the mean correction, the log scores change little on the simulated processes and for random splits of the real-world data, and they change in both directions for the other splits of the real-world data. This does not mean that the conditional mean is unimportant: \cref{sec:exp-gap} shows that its deviation from the kriging mean is the main remaining loss, of which the bounded mean correction recovers only a small part.

\begin{table}[htp!]
\centering\scriptsize
\caption{Ablation of NVP-mixture on the simulated processes: log score of GP Vecchia and of residual NVP models with the Gaussian or the normal mixture family and the three inputs of the correction (column groups), and of NVP-mixture without the mean correction ($n=10{,}000$, $m=20$; mean $\pm2$ standard errors over 20 simulated data sets).}
\label{tab:ablation-main}
\adjustbox{max width=\linewidth}{\input{tables/ablation_main.tex}}
\end{table}

\begin{table}[htp!]
\centering\scriptsize
\caption{Ablation of NVP-mixture on the spatial real-world data: log score (mean $\pm2$ standard errors over the splits on which all variants are available) of the models of \cref{tab:ablation-main}. On the Jura, North American rainfall, and Lucas County data, the additional covariates enter only the mean of the base model, not the networks.}
\label{tab:ablation}
\adjustbox{max width=\linewidth}{\input{tables/ablation.tex}}
\end{table}

\begin{table}[ht!]
\centering\scriptsize
\caption{Paired differences of the log score between the inputs of the correction in the ablation of NVP-mixture, for the Gaussian and the normal mixture family: the extended summary minus the base-model summary, and the Deep Sets network minus the extended summary. Top: simulated processes (\cref{tab:ablation-main}; mean $\pm2$ standard errors over 20 data sets); bottom: real-world data (\cref{tab:ablation}; over the splits).}
\label{tab:ablation-paired}
\adjustbox{max width=\linewidth}{\input{tables/ablation_paired.tex}}

\medskip
\adjustbox{max width=\linewidth}{\input{tables/ablation_paired_real.tex}}
\end{table}

\paragraph{Fit times.} Without the Deep Sets network, an epoch of the mixture with the extended summary is about $15\%$ faster than one of NVP-mixture (heteroscedastic process with $n=10{,}000$ and $n=100{,}000$, random splits, one NVIDIA RTX PRO 6000 Blackwell GPU). The fit times are dominated by the number of epochs until early stopping, which varies more than the cost of an epoch.

\FloatBarrier
\subsection{Learning curves}
\label{app:learning}

\paragraph{Setting.} In the learning curves of \cref{sec:exp-learning}, a field is simulated at its training and validation locations only. The values at the $10{,}000$ test locations, which are drawn uniformly on $[0,2]^2$, are drawn conditionally on the field, independently of each other given the latent values at the nearest training locations: for the sequential processes, from the conditional distribution of the generator given the ten nearest training locations, and for the simulated Gaussian, the heteroscedastic, the state-dependent shape, and the warped Gaussian process, from the kriging distribution of the latent GP given the 40 nearest training locations. The drawn values are then observed with the noise of the process. Since the test values are conditionally independent, their number does not change the field, and we use the same number for every $n$, so that the test sets are not small for small $n$. For the bimodal process, which has its noise inside the sequence, the reference is the true conditional distribution of a test value given the observed values. For the processes with measurement error, the test values are drawn given the latent values and are thus conditionally independent of the observed responses given them, so that the expected log score of the reference is at most that of the full-information predictor, although the latent values and the observed responses are not nested information sets. The reference thus illustrates the infill mechanism of \cref{prop:infill}, but it does not measure the expected log score of the full-information predictor. For measurement error that is independent of the latent field, the noise floor is the entropy of the measurement error, i.e., $\frac12\log(2\pi e\tau^2)$ for Gaussian measurement error with standard deviation $\tau$. For the heteroscedastic and the state-dependent shape process, we compute the noise floor and the bounds of \cref{prop:infill}(a) by numerical integration over the standard normal distribution of the latent value $f(s)$. For the base model, NVP-kernel-free, and NVP-mixture, we additionally report the log scores for prediction on a new field of the same design without refitting, with the training and validation locations of the new field as conditioning sets. For $n=1{,}000{,}000$, the base model, NVP-kernel-free, and NVP-mixture-T are fitted to 10 of the 20 fields. The deep GP is fitted to 10 of the 20 fields for $n\le100{,}000$, NNMP to 10 for $n=25{,}000$, NNnGP to 10 for $n=50{,}000$ and $n=100{,}000$, and the NIG SPDE to 10 for $n\le25{,}000$. GP-t finishes within the time limit for $n\le100{,}000$.

\begin{figure}[htp!]
\centering
\includegraphics[width=\linewidth]{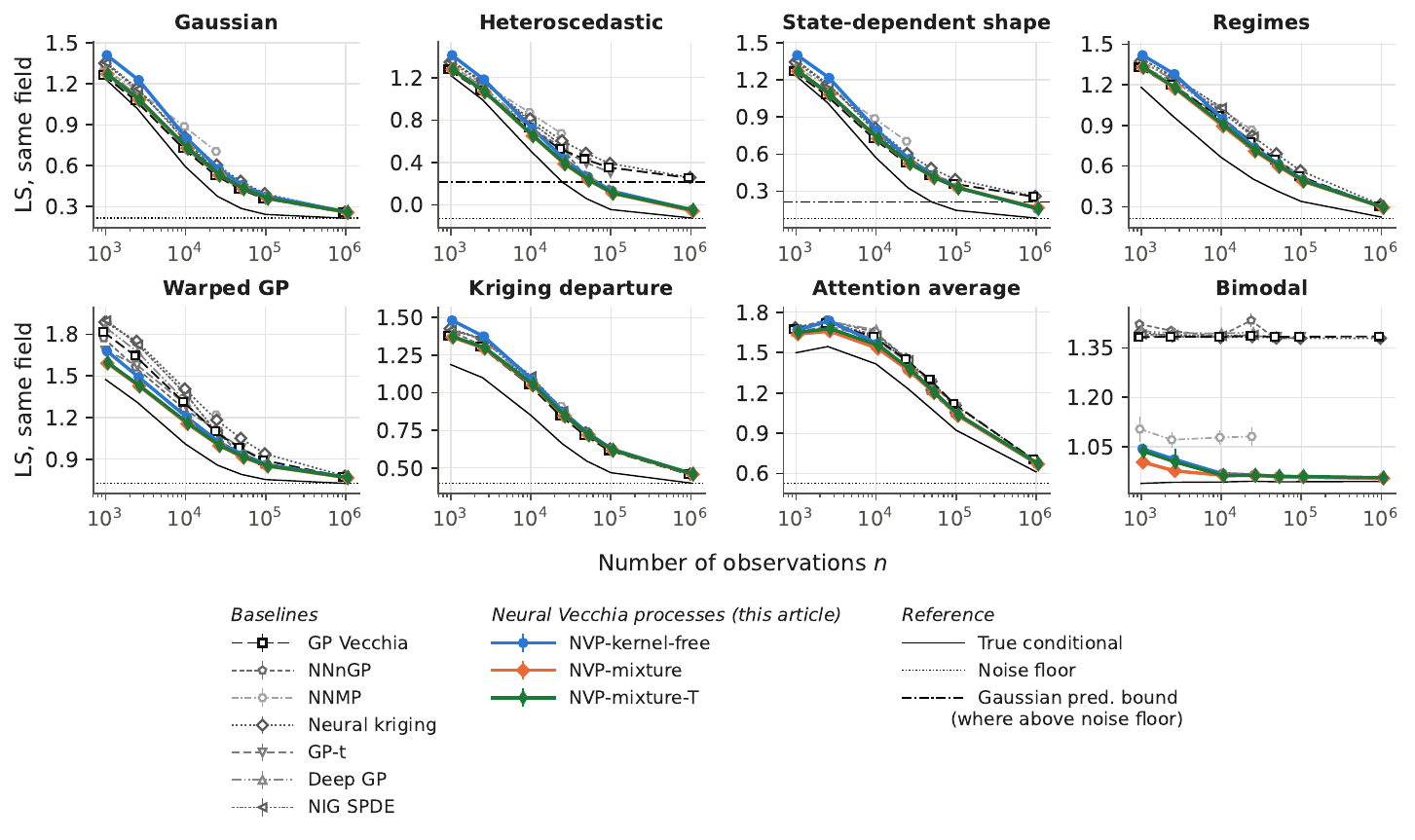}
\caption{Absolute log score for prediction on the same field for all models and processes; otherwise as \cref{fig:learning}. NNMP is not shown for the warped Gaussian process for $n\le10{,}000$.}
\label{fig:learning-all}
\end{figure}

\begin{figure}[htp!]
\centering
\includegraphics[width=\linewidth]{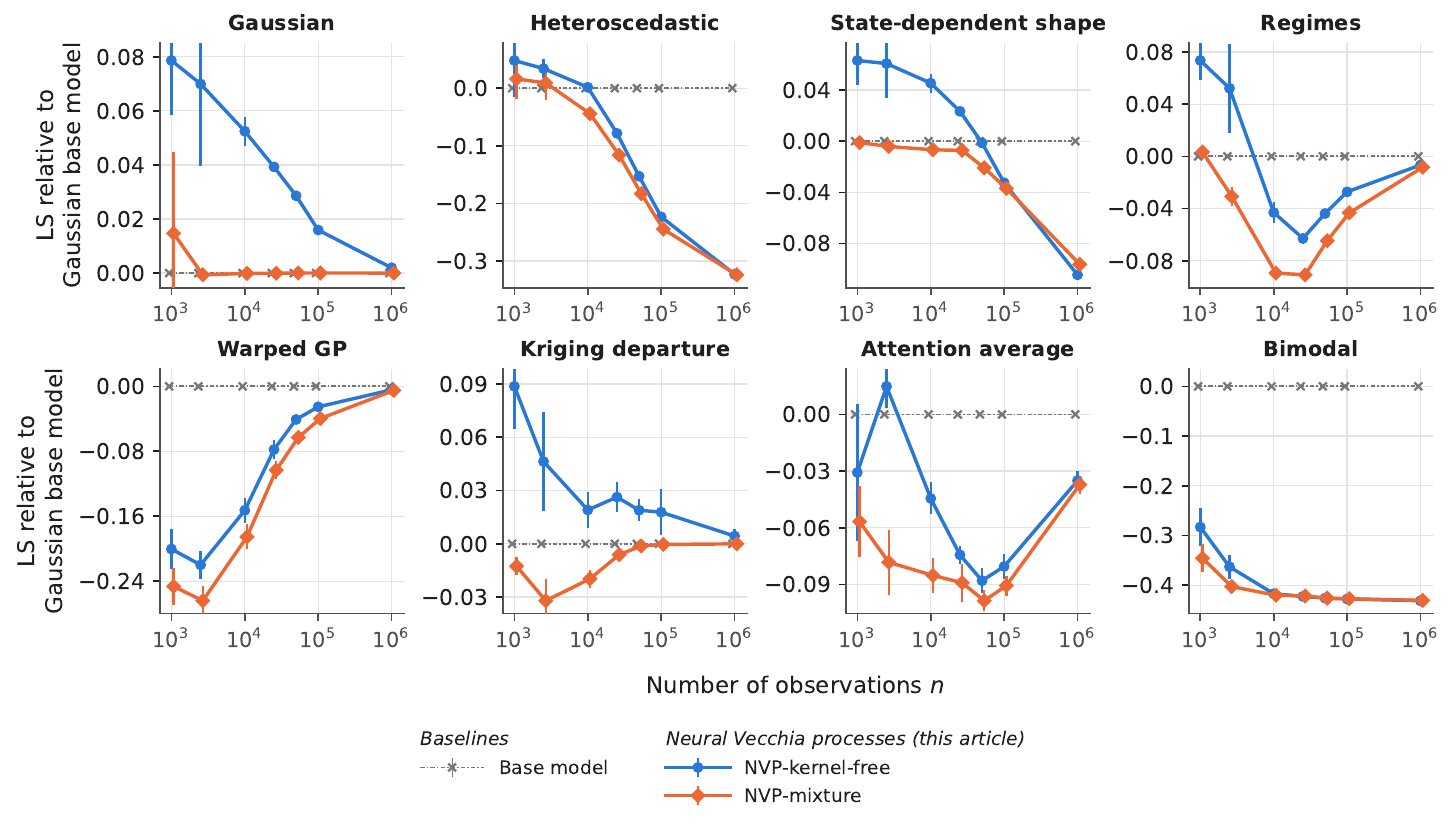}
\caption{Log score for prediction on a new field (\cref{sec:exp-learning}) relative to the Gaussian base model (difference on the same data set) against the number of observations $n$ of the training field. For $n=1{,}000{,}000$, the differences are computed on the 10 of the 20 data sets to which the Gaussian base model is fitted. Otherwise as \cref{fig:learning}, without the reference lines.}
\label{fig:learning-newfield}
\end{figure}

\paragraph{Results under infill.} The log scores for the attention-average process do not decrease monotonically with $n$ (\cref{fig:learning-all}), since the variance of this process increases with the density of the locations. Relative to GP Vecchia, NNMP falls further behind as $n$ grows on most processes, NNnGP improves on it for the larger $n$ on most processes, and the neural kriging model approaches it. On a new field (\cref{fig:learning-newfield}), NVP-mixture differs from the base model by about as much as on the same field, and so does NVP-kernel-free from $n=10{,}000$ on. With fewer locations, NVP-kernel-free does better relative to the base model on a new field than on the same field on most processes.

\begin{figure}[htp!]
\centering
\includegraphics[width=\linewidth]{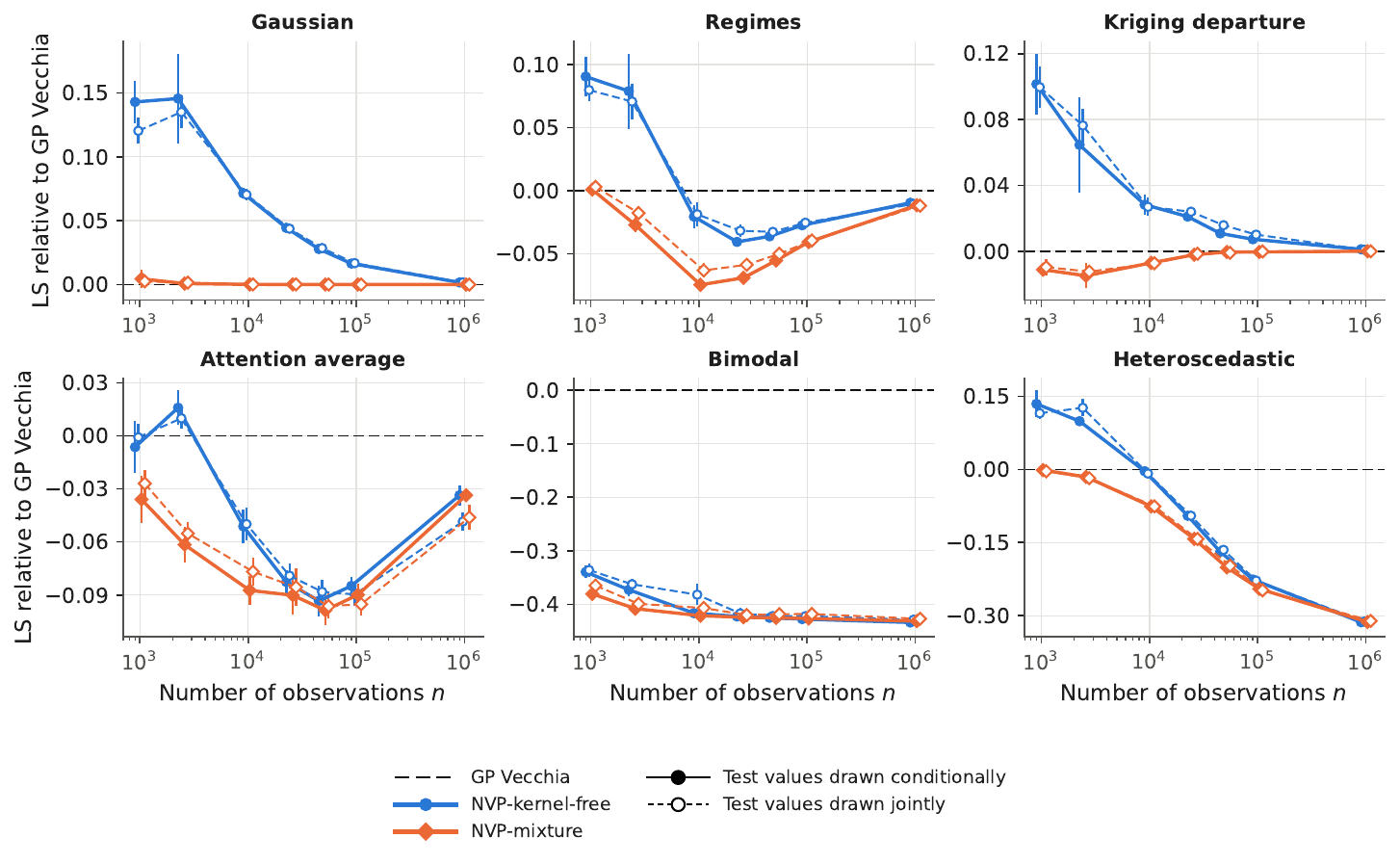}
\caption{Log score for prediction on the same field relative to GP Vecchia against the number of observations $n$ under infill, with the test values drawn conditionally on the field (solid lines, filled markers; \cref{fig:learning}) and jointly with it (dashed lines, open markers), for the four sequential processes, the simulated Gaussian, and the heteroscedastic process (mean $\pm2$ standard errors over 20 simulated data sets, for the test values drawn jointly 100 for $n\le2{,}500$; fewer for some models for $n=1{,}000{,}000$). Markers are shifted horizontally to reduce overlap.}
\label{fig:learning-designs}
\end{figure}

\paragraph{Test values drawn jointly with the field.} To check that the learning curves do not depend on how the test values are drawn, we also simulate the field at all $n$ locations on $[0,2]^2$, as in \cref{sec:exp-main}, and split it at random into 60\% training, 20\% validation, and 20\% test locations, so that the test values are drawn jointly with the field. This design has no closed-form reference. We use the four sequential processes, the simulated Gaussian, and the heteroscedastic process, GP Vecchia, NVP-kernel-free, and NVP-mixture, the same numbers of fields as above, but 100 fields for $n\le2{,}500$, where the test sets are small. \Cref{fig:learning-designs} compares the two designs. The differences to GP Vecchia agree closely. For NVP-mixture, the largest deviations are about $0.01$ to $0.015$: its advantage over GP Vecchia is smaller on the bimodal process for $n\le10{,}000$ and on the regime process for $n$ between $2{,}500$ and $25{,}000$ when the test values are drawn jointly with the field, and larger on the attention-average process for $n=1{,}000{,}000$. The deviations of NVP-kernel-free are larger, up to about $0.035$.

\begin{figure}[htp!]
\centering
\includegraphics[width=\linewidth]{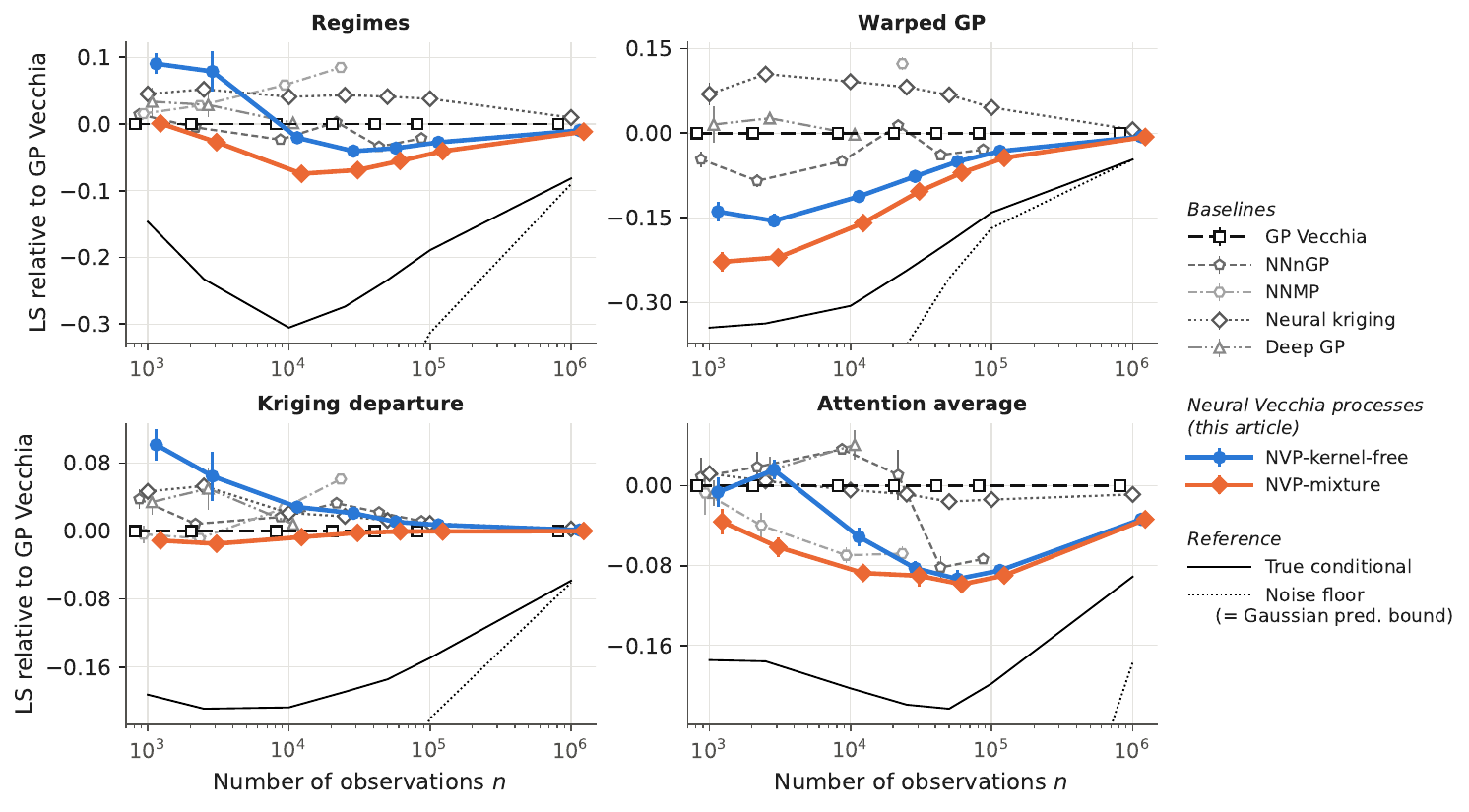}
\caption{Log score for prediction on the same field relative to GP Vecchia for the regime, the warped Gaussian, the kriging-departure, and the attention-average process; otherwise as \cref{fig:learning}. NNMP is not shown for the warped Gaussian process for $n\le10{,}000$.}
\label{fig:learning-more}
\end{figure}

\begin{figure}[ht!]
\centering
\includegraphics[width=\linewidth]{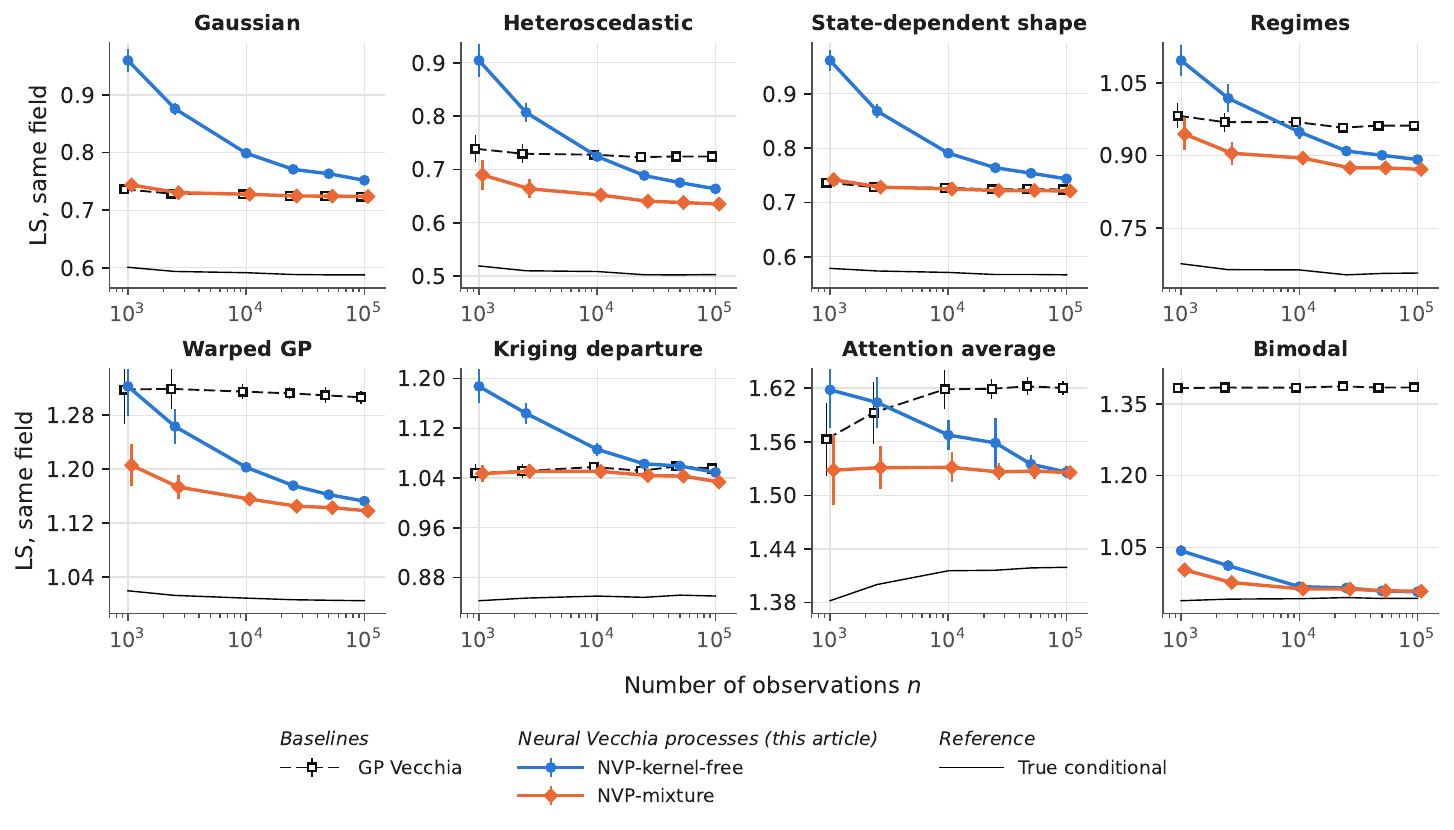}
\caption{Log score for prediction on the same field against the number of observations $n$ (log scale) under an increasing domain, with $n$ locations on a square of side length $(n/2{,}500)^{1/2}$ (mean $\pm2$ standard errors over 20 simulated data sets). Otherwise as \cref{fig:learning}, but with absolute log scores, without the baselines other than GP Vecchia, and without the noise floor and the lower bounds.}
\label{fig:learning-domain}
\end{figure}

\paragraph{Increasing domain.} Under an increasing domain (\cref{fig:learning-domain}), the density of the locations is that of $n=10{,}000$ on $[0,2]^2$, and the test values are drawn conditionally on the field as under infill. The log scores of GP Vecchia and NVP-mixture change little with $n$, whereas NVP-kernel-free improves steadily and approaches NVP-mixture.

\FloatBarrier
\subsection{Joint prediction}
\label{app:joint}

Applications often require the joint predictive distribution of several unobserved values, e.g., of the values in a region, whose mean, maximum, or exceedance area is of interest. In the comparison of \cref{sec:exp-joint}, the test values are grouped by the square cells of side length $1/6$ that define the blocked splits, with approximately 70 test locations per cell for blocked and 14 for random splits. For random splits, the test locations of a cell lie among its training locations. Besides GP Vecchia, we include NNnGP and the neural kriging model, which, like the NVP models, are process models defined by conditional distributions given nearest neighbors. NNMP is also defined in this way, but its code provides predictive samples and no predictive density, so that its joint log score cannot be computed. For the joint predictive distributions with dependence, the test locations of a cell are appended to the training locations in a random order. Neural kriging predicts jointly in the same way as the NVP models, and for GP Vecchia, we use the Gaussian joint predictive distribution of \texttt{GPBoost}, in which the test locations of a cell condition on the training locations and on each other. The energy score is computed from 200 draws and averaged over the cells with equal weights.

\Cref{tab:joint-ls,tab:joint-es} report the joint log score per location and the energy score. For random splits, every test location has training locations close to it, so that the joint predictive distribution improves less on the product of the one-step predictive distributions. The energy score improves little or not at all for both types of splits, since it depends more on the marginal predictive distributions than the joint log score. The joint predictive distribution of NNnGP, a mixture over its variational posterior draws of products of Gaussian distributions, is poor for blocked splits, only slightly better than the product of its one-step predictive distributions (not tabulated) and worse than that of GP Vecchia on all processes, since the test values of a cell are independent given a posterior draw. NNMP is in neither table. Its code provides predictive samples but no predictive density, so that its joint log score cannot be computed.

\begin{table}[htp!]
\centering\scriptsize
\caption{Joint log score per location of the test values in the grid cells for random (top) and blocked (bottom) splits, $n=10{,}000$, and $m=20$ (mean $\pm2$ standard errors over 10 simulated data sets). Bold face disregards the products of the one-step predictive distributions (``product'').}
\label{tab:joint-ls}

\adjustbox{max width=\linewidth}{\input{tables/joint_random_ls.tex}}

\medskip
\adjustbox{max width=\linewidth}{\input{tables/joint_blocked_ls.tex}}
\end{table}

\begin{table}[ht!]
\centering\scriptsize
\caption{Energy score of the test values in the grid cells; otherwise as \cref{tab:joint-ls}.}
\label{tab:joint-es}
\adjustbox{max width=\linewidth}{\input{tables/joint_random_es.tex}}

\medskip
\adjustbox{max width=\linewidth}{\input{tables/joint_blocked_es.tex}}
\end{table}

\FloatBarrier
\subsection{Higher-dimensional inputs}
\label{app:dim}

\paragraph{Setting.} We simulate the eight processes of \cref{tab:generators} at $n=10{,}000$ locations $s$ drawn uniformly from $[0,1]^d$ with $d\in\{2,5,10,20,50,100\}$, with the distances $r=\|\mathrm{diag}(a)(s-s')\|$, where $a_k=4/k$, so that the relevance of the inputs decreases with their index, and with the Mat\'ern correlation function $(1+\sqrt3\,r)\exp(-\sqrt3\,r)$. With these relevances, the processes change little with $d$ for large $d$, whereas Euclidean distances between the inputs are increasingly dominated by inputs of low relevance. The correlation function has the effective range $2.74$, and the measurement errors are those of \cref{tab:generators}. The sequential processes condition on the 10 nearest predecessors in the scaled inputs $\mathrm{diag}(a)\,s$ and use the kriging weights and variances of this correlation function, the regime process with $r/0.32$ and $r/1.6$ in place of $r$, the ratios of its effective ranges $0.032$ and $0.16$ to $0.1$ in \cref{tab:generators}. The attention-average and the bimodal process use weights that depend on $r$, the attention-average process with the constant $3/2.74\approx1.1$ in place of $30=3/0.1$. The simulated Gaussian, the heteroscedastic, the state-dependent shape, and the warped Gaussian process use a GP with this correlation function, which is simulated exactly. GP Vecchia uses either an isotropic covariance function or ARD, and the residual NVP models use ARD for all $d$, including $d=2$ (\cref{app:base-models}). NNnGP and NNMP use isotropic covariance functions (\cref{app:baselines}). We use random splits, $m=20$, and 10 data sets per setting.

\begin{figure}[ht!]
\centering
\includegraphics[width=\linewidth]{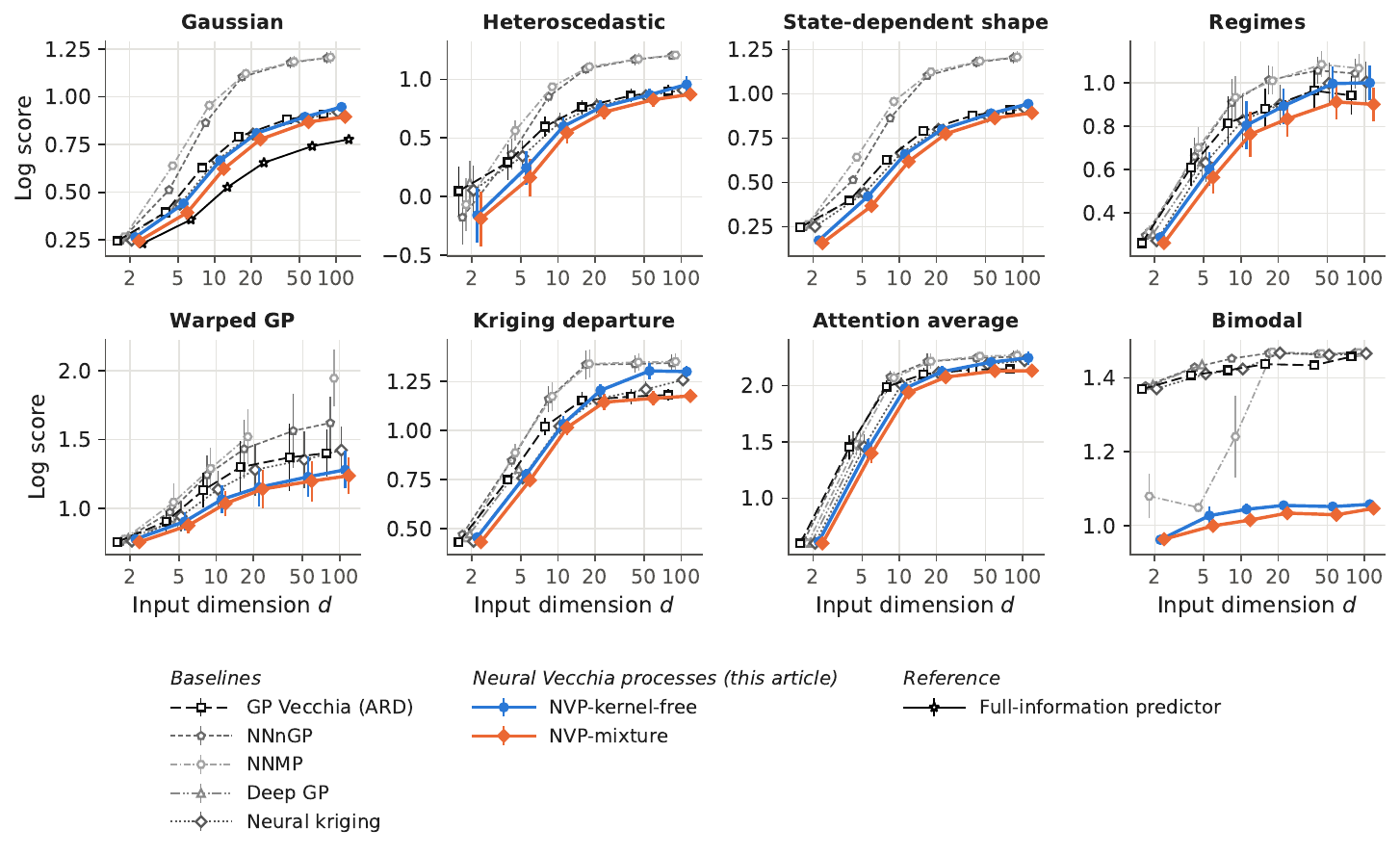}
\caption{Log score against the input dimension $d$ (\cref{sec:exp-dim}; $n=10{,}000$ inputs, random splits, $m=20$; mean $\pm2$ standard errors over 10 simulated data sets). The full-information predictor is computed for the simulated Gaussian process only. Markers are shifted horizontally to reduce overlap.}
\label{fig:dim}
\end{figure}

\paragraph{Results.} \Cref{fig:dim} shows the log scores, and \cref{tab:dim,tab:dim-b} report the numbers for all models. The log scores of all models and of the full-information predictor increase with $d$ and level off, since the nearest neighbors are farther apart in the scaled inputs and the inputs of high index have little relevance. On the simulated Gaussian process, GP Vecchia (ARD) and NVP-mixture are worse than the full-information predictor by $0.037$ to $0.140$ for $d\ge5$. NVP-mixture is close to the best model in all settings. NNnGP, NNMP, and the neural kriging model are worse than NVP-mixture in all settings. The deep GP is also worse for $d\le5$ and exceeds the time limit for $d\ge10$. With an isotropic covariance function, GP Vecchia is worse than GP Vecchia (ARD) for $d\ge10$, by up to about $0.4$, and NNnGP and NNMP, which also use isotropic covariance functions, are close to the isotropic GP Vecchia for $d\ge10$ on most processes. \Cref{app:neighbors} varies the number, the ordering, and the selection of the neighbors for $d=10$ and $d=100$.

\begin{table}[ht!]
\centering\scriptsize
\caption{Log score for inputs of dimension $d$ (\cref{sec:exp-dim}; $n=10{,}000$, random splits, $m=20$; mean $\pm2$ standard errors over 10 simulated data sets). Base model: the Gaussian base model with ARD, fitted alone (\cref{sec:design}).}
\label{tab:dim}
\adjustbox{max width=\linewidth}{\input{tables/high_dim.tex}}
\end{table}

\begin{table}[ht!]
\centering\scriptsize
\caption{\Cref{tab:dim} continued: log score for inputs of dimension $d$ for the other four processes.}
\label{tab:dim-b}
\adjustbox{max width=\linewidth}{\input{tables/high_dim_b.tex}}
\end{table}

\FloatBarrier
\subsection{Computational cost}
\label{app:cost}

\begin{figure}[ht!]
\centering
\includegraphics[width=\linewidth]{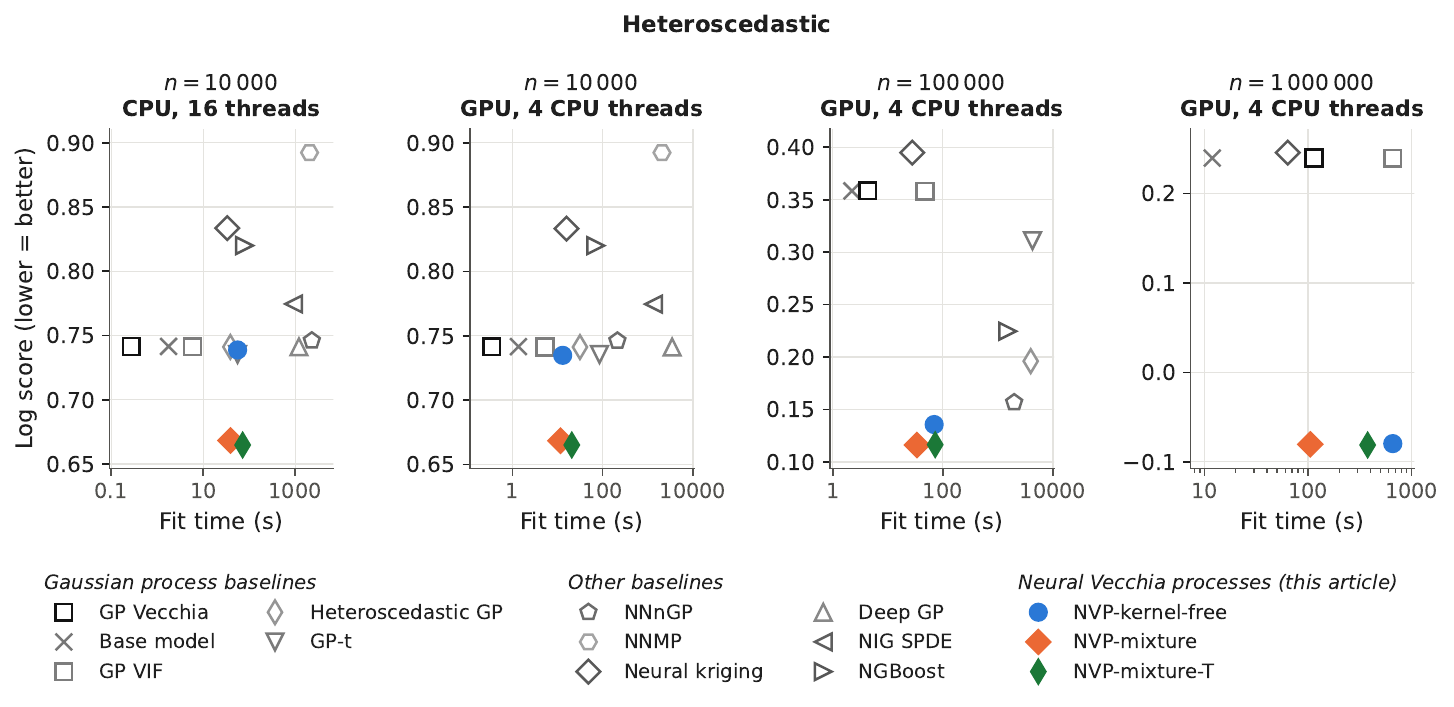}
\caption{Log score against the fit time (log scale) for the heteroscedastic process (random split, $m=20$; mean log score over two fields for $n\le100{,}000$ and one field for $n=1{,}000{,}000$, median fit time over these fields and, for the base model, the NVP models, and the neural kriging model, over three and two fields): from left to right, $n=10{,}000$ locations on the CPU with 16 threads and on the GPU with 4 CPU threads, and $n=100{,}000$ and $n=1{,}000{,}000$ locations on the GPU (the models that run on the CPU only: 4 threads). Models that exceed the time limit of four hours are not shown.}
\label{fig:runtime}
\end{figure}

\paragraph{Fit and prediction times.} \Cref{tab:runtime} reports the fit and prediction times of the baselines, of the base model of the residual NVP models, and of the NVP models of the main text for the simulated heteroscedastic process with $n=10{,}000$, $n=100{,}000$, and $n=1{,}000{,}000$ locations on $[0,2]^2$ (random split, $m=20$). \Cref{fig:runtime} shows the log score against the fit time. All times in \cref{tab:runtime} and \cref{fig:runtime} are measured with every fit in a new process on physical cores of its own. The fits on the GPU run on machines with an NVIDIA RTX PRO 6000 Blackwell GPU and two AMD EPYC 9654 processors, with one GPU per fit, and all other fits on machines with an AMD EPYC 9554 processor, whose load stays below the number of its physical cores. The NVP models, their base model, the neural kriging model, and NNnGP run either on the GPU with 4 CPU threads or on the CPU with 16 threads. The GP baselines, the deep GP, the NIG SPDE, and NGBoost always run on the CPU, with 16 threads in the CPU column of \cref{tab:runtime} and 4 threads in the GPU columns, and NNMP runs on one core, since the R package \texttt{nnmp} supports only one thread. For $n=1{,}000{,}000$, the fit of the heteroscedastic GP stops with an error after about half an hour, since its sparse Cholesky factor has more nonzero entries than can be indexed with 32-bit integers.

\begin{table}[ht!]
\centering\footnotesize
\setlength{\tabcolsep}{4pt}
\caption{Computational cost: fit and prediction times ($200{,}000$ test locations), peak GPU memory, and log score. Times and memory are medians over two fields for $n\le100{,}000$ and one field for $n=1{,}000{,}000$ (base model, NVP models, and neural kriging model: three and two), and the log score is that of the field that all models have. Prediction times include the scores, for the NVP models computed from $2{,}000$ draws per location. The GP baselines, the deep GP, the NIG SPDE, and NGBoost run on the CPU in all columns, and NNMP on one CPU core. ``--'': not applicable.}
\label{tab:runtime}
\adjustbox{max width=\linewidth}{\input{tables/runtime.tex}}
\end{table}

\paragraph{Neighbor search.} All neighbor searches are exact. The implementation uses \texttt{SciPy}'s $k$-d tree \texttt{cKDTree}, except for $n\ge10^5$ together with $d\ge12$ on a GPU and $d\ge50$ on the CPU, where it uses a brute-force search in double precision with \texttt{PyTorch} on the device of the fit. In a benchmark with $n$ inputs uniform on $[0,1]^d$ and $m=20$ (one AMD EPYC 7763 processor and one NVIDIA GeForce RTX 4090 GPU), the brute-force search is faster than the $k$-d tree, or about as fast, on the GPU for $n\ge10^5$ together with $d\ge12$ and on the CPU for $n=10^5$ together with $d\ge50$.

\FloatBarrier
\subsection{Number, ordering, and selection of the neighbors}
\label{app:neighbors}

\paragraph{Number of neighbors.} For two-dimensional locations, \cref{tab:neighbors} reports the log scores for $m\in\{5,10,20,40\}$, used for training and prediction. With $m=10$ and $m=40$, the log scores of the residual NVP models change little, and their ranking hardly changes, whereas with $m=5$, the NVP models are mostly worse. The kernel-free models depend more on $m$, partly because the training of NVP-kernel-free ends in a worse solution on some data sets with $m=40$, but they remain worse than the best residual model for every $m$, in agreement with the small locality gap for $m=20$ in \cref{sec:exp-gap}.

\begin{table}[ht!]
\centering\scriptsize
\setlength{\tabcolsep}{2.5pt}
\caption{Log score for $m\in\{5,10,20,40\}$ neighbors for training and prediction, and for $m=20$ with a maximin instead of a random training ordering ($n=10{,}000$ two-dimensional locations; mean $\pm2$ standard errors over 10 simulated data sets). GP Vecchia keeps its ordering (``--'').}
\label{tab:neighbors}
\adjustbox{max width=\linewidth}{\input{tables/neighbors.tex}}

\medskip
\adjustbox{max width=\linewidth}{\input{tables/neighbors_b.tex}}
\end{table}

\paragraph{Training ordering.} \cref{tab:neighbors} also reports the log scores for $m=20$ with the exact maximin ordering from a random starting point instead of a random ordering of the training locations for two-dimensional inputs. Prediction still conditions on the nearest training locations. The maximin ordering changes the residual NVP models little, and the kernel-free models little for random splits, but for blocked splits, it makes the kernel-free models worse on most processes. Intuitively, the residual models take the dependence on the locations of the neighbors from the covariance function of their base model, whereas the kernel-free models learn it from the conditioning sets of the training factors. For blocked splits, the $m$ nearest training locations of a test location in a held-out cell mostly lie beyond the nearest edge of the cell, i.e., on one side of the test location. The training conditioning sets of a maximin ordering surround their target more evenly than those of a random ordering, and the kernel-free models therefore see fewer one-sided conditioning sets in training.

\paragraph{Inputs of dimension 10 and 100.} \Cref{tab:neighbors-hd} repeats these comparisons for inputs of dimension $d=10$ and $d=100$ (\cref{sec:exp-dim}), with the six processes of \cref{tab:neighbors} and random splits. For these higher-dimensional inputs, the conditioning sets are the nearest points of the scaled inputs (\cref{app:kernelfree-models,app:base-models}), and the maximin ordering is computed in the scaled inputs and recomputed whenever the neighbors are. Since the nearest points in the scaled inputs are the most correlated points under the covariance function of the base model, and the learned input scales play the same role for the kernel-free models, we compare them with the nearest points of the unscaled inputs, with the same models, which still estimate their ranges or scales (the networks of the models with a base model then see the unscaled inputs). The number of neighbors matters more than for two-dimensional locations, since in higher dimensions, even the nearest neighbors are only moderately correlated with the target, but the comparison of the models changes little with $m$. A maximin ordering changes the models little, whereas with the nearest points of the unscaled inputs, all models are clearly worse.

\begin{table}[ht!]
\centering\scriptsize
\caption{Number, ordering, and selection of the neighbors for inputs of dimension $d=10$ and $d=100$ (\cref{sec:exp-dim}; $n=10{,}000$, random splits): log score of the default, i.e., the $m=20$ nearest points of the scaled inputs and a random training ordering, and paired difference to the default ($\pm2$ standard errors) with $m\in\{5,10,40\}$ neighbors for training and prediction, a maximin training ordering, and the nearest points of the unscaled inputs. Means over the six processes of \cref{tab:neighbors} and their 10 simulated data sets each. ``--'': not fitted. GP Vecchia (ARD) keeps its ordering.}
\label{tab:neighbors-hd}
\adjustbox{max width=\linewidth}{\input{tables/neighbors_hd.tex}}
\end{table}

\FloatBarrier
\subsection{Decomposition of the expected log score}
\label{app:gap}
\begin{figure}[ht!]
\centering
\includegraphics[width=\linewidth]{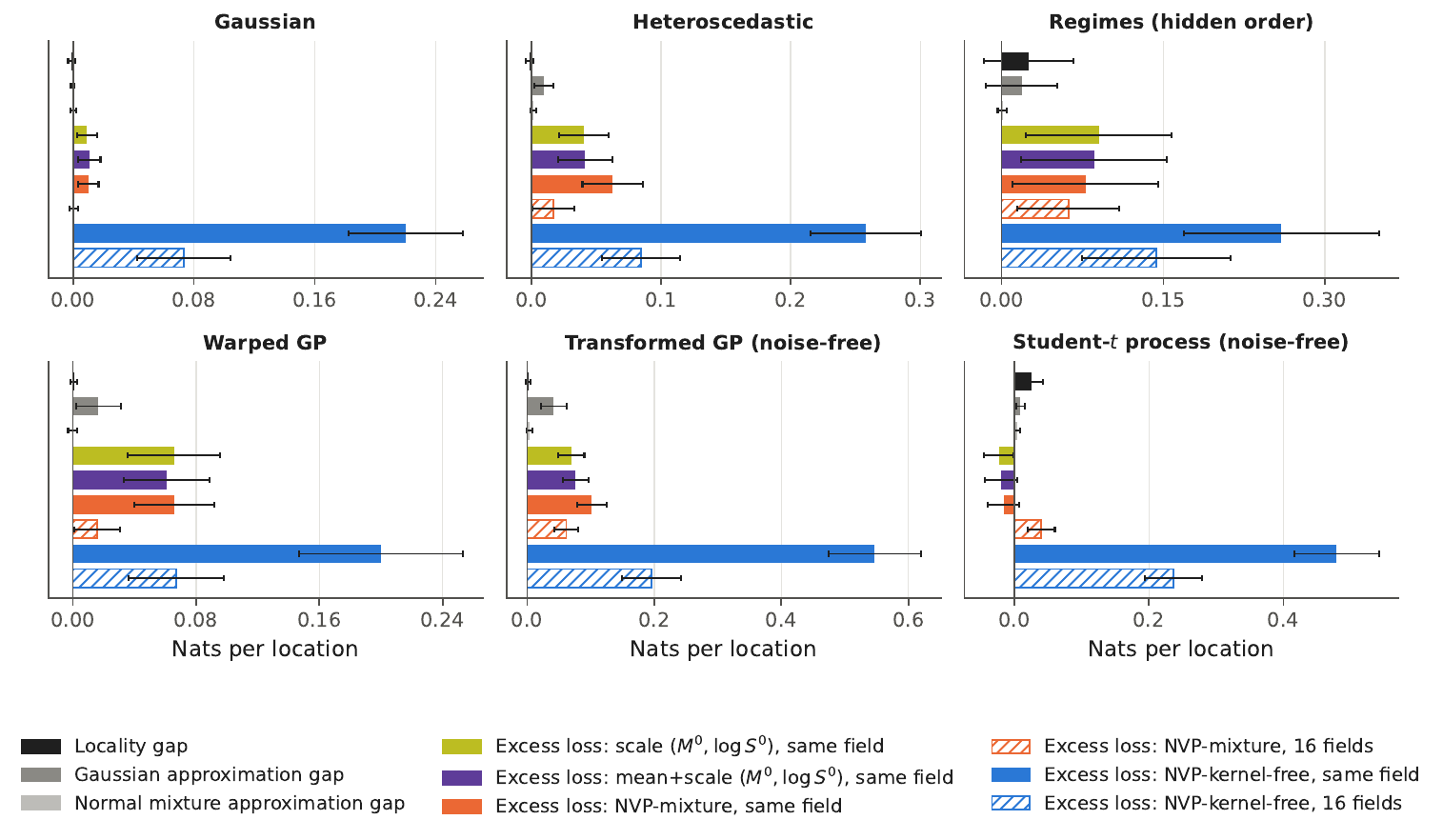}
\caption{Terms of the decomposition of \cref{prop:decomposition}(a) and~(b) for $m=20$ and random splits (mean $\pm2$ standard errors over fields): locality gap, family approximation gaps, and the excess loss of fitted models relative to the pointwise family oracle of the normal mixture family, fitted on the predicted field (``same field'') or on 16 independent fields (hatched). Hidden order: generated in a random ordering of the locations. Estimates are not truncated at zero.}
\label{fig:decomposition}
\end{figure}

\paragraph{Locality, family, and excess loss.} \Cref{fig:decomposition} shows the terms of \cref{prop:decomposition}(a) and~(b) for $m=20$ and random splits, and \cref{tab:decomposition-random} reports them for $m\in\{10,20,40\}$. \Cref{app:diagmodels} describes the fitted models. \Cref{tab:sweep} reports the gaps for the warped Gaussian process with other effective ranges and noise standard deviations than in \cref{tab:generators}, and \cref{tab:family-gaps} the approximation gaps for blocked splits, where the conditional distributions of the transformed and the warped Gaussian process are skewed far from the data. In addition to the findings of \cref{sec:exp-gap}, we observe the following. The scale correction, whose mean is the kriging mean, has about the same excess loss as the mean and scale correction and NVP-mixture. After training on 16 independent fields, the remaining excess loss of NVP-kernel-free is, on most processes, still larger than the excess loss of the corrections fitted on the field that is predicted. Training the mean and scale correction of $(M^0,\log S^0)$ and NVP-mixture on 16 independent fields also reduces their excess loss by about half or more on the heteroscedastic and the warped Gaussian process, so that estimation error is a large part of it as well. Further, fitting on the field that is predicted can beat the local predictor. For the Student-$t$ process, the scale correction, the mean and scale correction, and NVP-mixture fitted on the field that is predicted have $\Delta$ between $-0.018$ and $-0.012$ in \eqref{eq:same-field}, i.e., the approximation gap of the normal mixture family plus the excess loss in \cref{tab:decomposition-random}, since they estimate the variance factor of the realization from all observations. These values of $\Delta$ are comparable in absolute value to the information about the variance factor that the $m$ neighbors lack, $I(Y_i;V\mid Y_N)\approx0.020$ by \eqref{eq:t-information} in \cref{app:proofs}, whereas the models fitted on independent fields have a positive excess loss.

\paragraph{Summary gap.}\label{app:summary-gap} \Cref{tab:summary-gap} reports estimates of the summary gap of \cref{prop:summary} in \cref{app:proofs}, i.e., of the predictive information of the neighbors that the base-model summary $(M^0,\log S^0)$ does not contain. They are computed as described in \cref{app:oracle}, for random splits and $m=20$ and for the processes without a hidden generating ordering. With measurement error, the small summary gap shows that the base-model summary contains almost all predictive information of the neighbors, in agreement with the ablation in \cref{app:ablation}. For the Student-$t$ process, one of the two noise-free processes with a larger summary gap, the scale of the local predictor depends on the Mahalanobis norm of the neighbors, which the summary does not contain.

\paragraph{Mean and variance.} To see which moment the fitted models miss, we compute the mean loss and the variance loss of \eqref{eq:gaussian-split} in \cref{app:proofs} for a predictor with mean $\mu$ and variance $\sigma^2$, where $\mu^\star$ and $v^\star$ are the mean and the variance of the local predictor (given the generating graph for the regime process, \cref{app:oracle}). For a fixed Gaussian predictor, they sum to its excess loss relative to the Gaussian family. For the fitted models, which are normal mixtures, they compare the moments only. \Cref{tab:moments} reports the two losses. The corrections reduce the variance loss substantially, e.g., on the warped Gaussian process from $0.134$ for the base model to at most $0.029$, whereas a mean loss of a few hundredths remains on the heteroscedastic, the warped Gaussian, and the transformed Gaussian process. The direct regressions on the inputs of the corrections (\cref{app:diagmodels}) predict the log variance ratio $\log(v^\star/(S^0)^2)$ well, but the deviation of the mean of the local predictor from the kriging mean, $(\mu^\star-M^0)/S^0$, only partly on these three processes and hardly on the others (\cref{tab:moments-r2}). Even a Gaussian predictor with the regressed moments keeps about half or more of the mean loss of the scale correction, whose mean is the kriging mean, and the fitted mean and scale corrections reduce this loss by at most about a quarter. The conditional mean is thus harder to learn than the variance. Where it depends on information that the neighbors do not contain, e.g., on a hidden generating ordering, no local model can learn it. For the processes without a hidden generating ordering, it is a function of the values and locations of the neighbors and can be learned in principle. Intuitively, its deviation from the kriging mean is harder to learn than the variance because it depends on the weight of every individual neighbor, whereas the variance depends mainly on the level of the field, which the kriging mean summarizes.

\paragraph{Size of the mixture family.}\label{app:family-size} We use $K=3$ components for the normal mixture family, which keeps the number of parameters small when learning from one realization. For the normal mixture family with $K\in\{2,3,5\}$ components and $m=20$, we also compute the approximation gaps and the model gaps of the mean and scale correction of $(M^0,\log S^0)$, fitted on the field that is predicted, and \cref{tab:family-gaps} reports them for blocked splits (results for random splits not tabulated). The approximation gaps are small for all sizes, except on the blocked splits of the transformed and the warped Gaussian process, where three and five components reduce them compared with two. The model gaps differ by at most $0.02$ between the sizes, except on the blocked splits of the transformed Gaussian process, where two components are worse by $0.03$ to $0.04$. The default size of three components is thus adequate, and the results of \cref{sec:exp-gap} do not depend on it.

\begin{table}[ht!]
\centering\scriptsize
\setlength{\tabcolsep}{2.5pt}
\caption{Decomposition for random splits (mean $\pm2$ standard errors over fields, in nats): (a) locality gap, approximation gaps of the Gaussian and the normal mixture family, and excess loss of the scale and mean+scale corrections with inputs $(M^0,\log S^0)$, fitted on the field that is predicted; (b) for $m=20$, excess loss of the mean+scale correction, NVP-mixture, and NVP-kernel-free, fitted on the field that is predicted (same) or on 16 independent fields. The excess loss is relative to the pointwise family oracle of the normal mixture family. Hidden order: generated in a random ordering of the locations.}
\label{tab:decomposition-random}
\begin{subtable}{\linewidth}
\centering
\caption{}
\adjustbox{max width=\linewidth}{\input{tables/decomposition_random.tex}}
\end{subtable}

\medskip
\begin{subtable}{\linewidth}
\centering
\caption{}
\adjustbox{max width=\linewidth}{\input{tables/decomposition_random_b.tex}}
\end{subtable}
\end{table}

\begin{table}[htp!]
\centering\scriptsize
\setlength{\tabcolsep}{2.5pt}
\caption{Warped Gaussian process with varying effective range and noise standard deviation ($m=20$, random splits; mean $\pm2$ standard errors over 10 fields): locality gap, approximation gaps, and model gaps of fitted models (same field).}
\label{tab:sweep}
\adjustbox{max width=\linewidth}{\input{tables/sweep.tex}}
\end{table}

\begin{table}[htp!]
\centering\scriptsize
\setlength{\tabcolsep}{2.5pt}
\caption{Blocked splits ($m=20$; mean $\pm2$ standard errors over fields, in nats): approximation gaps of the Gaussian family and of the normal mixture family with $K$ components, and model gaps of the mean and scale correction of $(M^0,\log S^0)$ with $K$ components, fitted on the field that is predicted.}
\label{tab:family-gaps}
\adjustbox{max width=\linewidth}{\input{tables/family_gaps_blocked.tex}}
\end{table}

\begin{table}[htp!]
\centering\scriptsize
\caption{Summary gap $I(Y_i;Y_N\mid\Psi_i)$ of \cref{prop:summary} ($m=20$, random splits; mean $\pm2$ standard errors over fields, in nats), estimated from above by the expected log score of a summary predictor, fitted on 100 or 300 independent fields, minus that of the local predictor.}
\label{tab:summary-gap}
\adjustbox{max width=\linewidth}{\input{tables/summary_gap.tex}}
\end{table}

\begin{table}[htp!]
\centering\scriptsize
\caption{Mean loss and variance loss in \eqref{eq:gaussian-split} relative to the moments of the local predictor ($m=20$, random splits; mean $\pm2$ standard errors over fields): the fitted models, fitted on the field that is predicted (computed with their mean and variance), and Gaussian predictors whose mean and variance are regressions of the moments of the local predictor on the inputs of the corrections. Extended: the extended summary of \cref{app:ablation}; neighborhood: $(M^0,\log S^0)$ and the offsets, standardized residuals, and absolute kriging weights of the neighbors sorted by distance. Hidden order: generated in a random ordering of the locations.}
\label{tab:moments}
\adjustbox{max width=\linewidth}{\input{tables/moments.tex}}
\end{table}

\begin{table}[ht!]
\centering\scriptsize
\caption{Out-of-fold $R^2$ of cross-fitted gradient-boosted regressions of the moments of the local predictor ($m=20$, random splits) on the inputs of the corrections (as in \cref{tab:moments}).}
\label{tab:moments-r2}
\adjustbox{max width=\linewidth}{\input{tables/moments_r2_random.tex}}
\end{table}

\FloatBarrier
\subsection{Real-world applications}

\Cref{tab:real-ls} reports the log scores of all models on all real-world data sets and splits. \Cref{tab:real-main} in \cref{sec:exp-real} is an excerpt of it. \Cref{tab:real-metrics} reports the root mean squared error of the predictive mean. For random splits, the central 90\% predictive intervals of NVP-mixture cover between 87\% and 91\% of the test values, those of GP Vecchia between 88\% and 94\%, and those of the other models between 85\% and 96\%. For blocked splits, the artist splits of the Song data, and the cloud mask of the MODIS data, the intervals of most models cover less: between 79\% and 90\% for NVP-mixture, between 77\% and 92\% for GP Vecchia, and between 72\% and 95\% for the other models (results not tabulated, without NNnGP).

\paragraph{Additional covariates as inputs of the networks.} \Cref{tab:real-ls} reports the log scores of NVP-mixture with the additional covariates as inputs of its networks, and \cref{tab:ablation} those without them. As inputs of the networks of the NVP-mixture model (\cref{sec:exp-real}), the additional covariates improve it on the house prices of Lucas County, where they act nonlinearly, and make it slightly worse on the small Jura data and for random splits of the North American rainfall data. Averaged over the three data sets and both types of splits, NVP-mixture is better with them by $0.03$, mostly through the blocked splits of the Lucas County data.

\paragraph{Fit times.} \Cref{tab:real-runtime} reports the fit times. They are measured in a separate run, in which NGBoost and the models based on \texttt{GPBoost} and the R packages run on AMD EPYC 9554 processors with four threads per fit (the R package \texttt{nnmp} supports only one thread), and the neural models and NNnGP on NVIDIA RTX PRO 6000 Blackwell GPUs in machines with AMD EPYC 9654 processors, with one fit per GPU. A fit is repeated if the load of its machine exceeds the number of physical cores or another user's job shares its GPU. The fit times of the boosted GP are those of the runs of \cref{tab:real-ls}, which satisfy the same conditions. \Cref{sec:exp-cost} compares the computational cost on simulated data.

\begin{table}[htp!]
\centering\scriptsize
\setlength{\tabcolsep}{2.5pt}
\caption{Real-world data: log score (mean and, below it, $\pm2$ standard errors over splits) of all models, with the number of observations $n$ and the input dimension $d$ of every data set. First part: the baselines; second part: GP Vecchia for reference, the base model, and the NVP models. ``--'': not run (\cref{app:baselines}). $^{\ast}$: fitted without the time limit.}
\label{tab:real-ls}
\adjustbox{max width=\linewidth}{\input{tables/real_nlpd.tex}}
\end{table}

\begin{table}[p]
\ContinuedFloat
\centering\scriptsize
\setlength{\tabcolsep}{2.5pt}
\caption{(continued) Real-world data: log score of GP Vecchia, the base model, and the NVP models.}
\adjustbox{max width=\linewidth}{\input{tables/real_nlpd_b.tex}}
\end{table}

\begin{table}[p]
\centering\scriptsize
\setlength{\tabcolsep}{2.5pt}
\caption{Real-world data: root mean squared error of the predictive mean; means over splits; otherwise as \cref{tab:real-ls}.}
\label{tab:real-metrics}
\adjustbox{max width=\linewidth}{\input{tables/real_metric_rmse.tex}}

\medskip
\adjustbox{max width=\linewidth}{\input{tables/real_metric_rmse_b.tex}}
\end{table}

\begin{sidewaystable}
\centering\scriptsize
\caption{Real-world data: median fit time in seconds over all splits (NGBoost and the models based on \texttt{GPBoost} and the R packages: CPU with four threads per fit; neural models and NNnGP: GPU). Top: the baselines; bottom: GP Vecchia for reference, the base model, and the NVP models. For the models that choose the smoothness (\cref{sec:exp-real}), the time is the sum of the fits with the three values of the smoothness among which they choose, for Jura and SIC97 including the fits of the 4-fold cross-validation. Boosted GP: its tuning (100 trials, including the choice of the smoothness) and the final fit, without a time limit. The fit times of the residual NVP models include the fit of their base model alone, and, for the higher-dimensional data sets, those of the kernel-free models and the neural kriging model the three rounds of the learned input scales. $^*$: in some splits, a fit reaches the time limit and counts as four hours in the median. ``--'': not run.}
\label{tab:real-runtime}
\adjustbox{max width=\textheight}{\input{tables/real_runtime.tex}}

\medskip
\adjustbox{max width=\textheight}{\input{tables/real_runtime_b.tex}}
\end{sidewaystable}

\FloatBarrier
\subsection{Replicated fields}
\label{app:replicates}

In this section, the models are fitted to several realizations of a process, for three tasks: the density of new realizations on common locations of simulated data (\cref{sec:exp-replicates}) and of real-world data, and prediction at unobserved stations of the three replicated real-world data sets of \cref{tab:realdata}. All Mat\'ern covariance functions have the smoothness $\nu=3/2$, also on the real-world data.

\paragraph{Simulated data on common locations.} \Cref{tab:shrinktm} compares the models with ShrinkTM \citep{chakraborty2026} and with the transport map of \citet{katzfuss2024} for the joint density of new realizations (\cref{sec:exp-replicates}). The $n=900$ or $n=10{,}000$ common locations are uniformly distributed on the unit square, the larger set includes the smaller one, and every setting is repeated 10 times. The NVP models hold out 10\% of the locations of every training realization for early stopping, whereas the transport maps and GP Vecchia use all locations.

\begin{table}[ht!]
\centering\scriptsize
\caption{Negative log density per location of held-out realizations for $D$ training realizations on $n$ common locations (mean $\pm2$ standard errors over 10 repetitions). ShrinkTM \citep{chakraborty2026} and the transport map of \citet{katzfuss2024} use $m=30$, all other models $m=10$. GP Vecchia: covariance parameters shared by the training realizations and estimated by the Vecchia likelihood, exact Gaussian density of the held-out realizations.}
\label{tab:shrinktm}
\adjustbox{max width=\linewidth}{\input{tables/shrinktm.tex}}
\end{table}

\paragraph{Real-world data on common locations.} \Cref{tab:tm-real} reports the same comparison for the GHCN and the ozone data of \cref{tab:realdata}. The common locations are the stations without missing values, 67 for the ozone data and 3{,}204 for the GHCN data. The GHCN stations are thinned to a minimum distance of approximately 2 km, which leaves 3{,}151 stations. The days are the replicates, and every day is standardized by its spatial mean and standard deviation. The models are fitted to $D\in\{1,4,16,64\}$ randomly chosen days and scored by the negative log density per location of 50 (GHCN) or 25 (ozone) held-out days, with 5 repetitions. As for the simulated data, the NVP models hold out 10\% of the stations of every training day for early stopping.

\paragraph{Prediction at unobserved stations.} This comparison uses all three replicated data sets of \cref{tab:realdata}. For each of 10 splits, the stations are divided at random into 60\% training, 20\% validation, and 20\% test stations, and this division is shared by all replicates (days or years). A random subset of $D$ replicates is used, the test set consists of the test stations on these replicates, and every replicate is standardized with the mean and standard deviation of its training stations. The replicates are treated as independent realizations. GP Vecchia is fitted either with covariance parameters that are shared by all replicates (pooled) or separately for every replicate, and the other models share their parameters across replicates. For the Colorado and GHCN data, elevation is used as an additional covariate: it enters the mean of all models that have one, and the NVP-mixture model and the kernel-free models also receive it as an input of their networks, as on the data of \cref{sec:exp-real}. \Cref{tab:real-replicates} reports the log scores for the replicated data sets with $D$ training replicates. On the GHCN temperatures, the three models that can use elevation nonlinearly, NVP-mixture, NVP-kernel-free, and NVP-kernel-free-Gaussian, are better than all other models for every $D$.

\begin{table}[ht!]
\centering\scriptsize
\caption{Real-world data on common locations: negative log density per location of held-out days for $D$ training days (mean $\pm2$ standard errors over 5 repetitions). All models except the transport maps use $m=20$; otherwise as \cref{tab:shrinktm}. A superscript gives the number of repetitions if a model failed on some.}
\label{tab:tm-real}
\adjustbox{max width=\linewidth}{\input{tables/tm_real.tex}}
\end{table}

\begin{table}[ht!]
\centering\scriptsize
\caption{Replicated real-world data: log score at the test stations for $D$ training replicates (mean $\pm2$ standard errors over 10 station splits). GP Vecchia is fitted separately for every replicate (per repl.) or with covariance parameters shared by all replicates (pooled).}
\label{tab:real-replicates}
\adjustbox{max width=\linewidth}{\input{tables/real_replicates.tex}}
\end{table}

\FloatBarrier
\subsection{Optimization settings, network architectures, and bounds of the corrections}
\label{app:robustness}

\Cref{tab:robustness,tab:robustness-arch} report the log scores when one setting of the training protocol (\cref{sec:estimation,app:density}) or of the networks (\cref{app:networks}) is changed at a time ($n=10{,}000$, 10 data sets per setting). \Cref{tab:robustness} reports the paired differences for NVP-mixture and NVP-kernel-free on the warped Gaussian and the heteroscedastic process, for random and blocked splits. Its setting ``1{,}600 / 160 epochs'' allows at most 1{,}600 instead of 400 epochs, with early stopping after 160 instead of 40 epochs without improvement. \Cref{tab:robustness-arch} changes the architecture of the NVP-kernel-free and NVP-mixture models on the heteroscedastic, the warped heteroscedastic, and the regime process for random splits.

\begin{table}[htp!]
\centering\scriptsize
\caption{Optimization settings ($n=10{,}000$, $m=20$, 10 data sets): log score of the default and paired difference, variant minus default ($\pm2$ standard errors). Default: the training protocol of \cref{sec:estimation,app:density}, with weight decay $10^{-4}$, $L_2$ penalty $10^{-3}$ on the weights of the output networks, gradient clipping at norm 10, and four attention heads (NVP-kernel-free only). For random splits, the differences of the first five settings are relative to a separate fit of the default. ``--'': not applicable.}
\label{tab:robustness}
\adjustbox{max width=\linewidth}{\input{tables/robustness.tex}}
\end{table}

\begin{table}[ht!]
\centering\scriptsize
\caption{Log score for different network architectures, changing one choice at a time ($n=10{,}000$, random splits, $m=20$; mean $\pm2$ standard errors over 10 data sets). Default: two hidden layers of width 32 and the GELU activation (\cref{sec:estimation}). Narrower and wider: width 16 and 64.}
\label{tab:robustness-arch}
\adjustbox{max width=\linewidth}{\input{tables/robustness_arch.tex}}
\end{table}

The residual NVP models are insensitive to these settings, except that three hidden layers and the ten times larger $L_2$ penalty make NVP-mixture worse. NVP-kernel-free is also insensitive to most settings, including a smaller learning rate, except for the following cases. With the learning rate multiplied by $3$, its training ends in a poor solution on 4 of the 10 data sets of the warped Gaussian process and on 1 of the heteroscedastic process, with higher log scores. Three hidden layers make it worse, and the ten times larger $L_2$ penalty and narrower layers make it slightly worse. No setting improves it consistently. We therefore use the default settings for all models. \Cref{app:hpo} chooses the width and the learning rate per fit by the validation log score. For the learned input scales, which are trained with ten times the learning rate of the networks (\cref{app:kernelfree-models}), the factors 1, 3, and 30 change the log score of NVP-kernel-free by at most $0.021$ on three of the higher-dimensional data sets (Kin40K, Protein, and Power; 5 random splits each), whereas the factor 30 makes the neural kriging model worse by about $0.04$ on the Kin40K and Protein data (results not tabulated).

\paragraph{Bounds of the corrections.} With the scale bound $b_S=4$ or without a bound instead of $b_S=2$, NVP-scale changes by at most $0.003$ on the heteroscedastic, the warped heteroscedastic, and the warped Gaussian process, whereas $b_S=1$ is too restrictive for NVP-scale on the warped heteroscedastic process, where the conditional variance varies most (random splits, results not tabulated). With the mean bound $b_M=0.5$ or $b_M=2$ or without a bound instead of $b_M=1$, NVP-mixture changes by at most $0.003$ on random splits of the warped Gaussian, the kriging-departure, the attention-average, and the upwind process and of the water vapor data. On the blocked splits of the water vapor data and the cloud mask of the MODIS data, the differences reach $0.05$ and have no consistent sign, and none exceeds two standard errors (10 data sets or splits each, results not tabulated).

\paragraph{Recursive simulation.}
\label{app:recursive}
\Cref{prop:bounded} bounds the second moments of residual NVP models with bounded corrections relative to those of their base model. To check empirically whether the fitted models remain stable, we simulate fields from them recursively, every location given the values already simulated at its nearest predecessors, i.e., exactly from their joint distributions. We fit models with $m=10$ to five fields of $2{,}500$ locations each of the heteroscedastic, the warped Gaussian, and the attention-average process of \cref{tab:generators} and simulate 18 fields from every fitted model with up to $96{,}000$ locations under an increasing domain and under infill. We call a simulated field unstable if it contains non-finite values or if its largest absolute value exceeds ten times that of a field simulated from the true process at the same locations. Of the $1{,}620$ fields simulated from the fitted models whose scale correction is bounded ($b_S\le2$), among them NVP-scale and scale corrections of the inputs (ii) and (iii), none is unstable (results not tabulated). Without a bound, 4\% of the fields simulated from a scale correction given by a Deep Sets network of the inputs (iii) are unstable, and 6\% of those from a correction of the base-model summary with a sinh-arcsinh shape. With the bound $b_S=3$, no field simulated from the former is unstable. Without a bound, the scale correction turns large simulated values into larger scales of the conditional distributions of the following locations.

\FloatBarrier
\subsection{Absolute locations as inputs}
\label{app:absloc}

So far, the networks of the NVP models have not received absolute locations as inputs, although the definition in \cref{sec:triangular} allows for this. To check this choice, we fit NVP-mixture and NVP-kernel-free with the locations of the target and of the neighbors as additional inputs of their networks, but not of the mean of the base model, to the eight simulated processes of \cref{tab:generators} (20 data sets, random and blocked splits) and to the spatial real-world data sets of \cref{sec:exp-real} (all splits). The locations are centered and scaled with the training locations, and all other settings are those of \cref{sec:exp-main,sec:exp-real}. On the MODIS data, whose coordinates enter the mean as a linear trend (\cref{app:realdata}), the networks receive these coordinates in addition. \Cref{tab:absloc} reports the paired differences of the log scores with minus without the locations.

\begin{table}[ht!]
\centering\scriptsize
\caption{Absolute locations added to the inputs of the networks of NVP-mixture and NVP-kernel-free ($m=20$; simulated processes: $n=10{,}000$, 20 data sets; real-world data: the splits of \cref{sec:exp-real}): paired difference $\Delta$ of the log score with minus without the locations ($\pm2$ standard errors).}
\label{tab:absloc}
\adjustbox{max width=\linewidth}{\input{tables/absloc.tex}}
\end{table}

On the simulated processes, whose generating rules are the same at all locations, the locations make NVP-kernel-free worse on most processes for random splits and change NVP-mixture little. A network that receives the locations can use them to fit the single training realization location by location, which does not generalize to the test locations. On the real-world data, the locations make the two models better in 9 of the 38 combinations of model, data set, and split, by up to $0.20$ for NVP-mixture (blocked splits with an exclusion buffer of the North American rainfall data) and $0.18$ for NVP-kernel-free (blocked splits of the 3D road data), worse in one, and change them by less than two standard errors in the others.

On replicated data, a network can learn features that are specific to every location from several realizations instead of from a single one. On the replicated data of \cref{app:replicates}, the locations as additional inputs of the networks improve the density of new realizations of the GHCN data with 16 or 64 training days, but the gap to the transport maps remains (results not tabulated). They change the predictions at unobserved stations little, except that they make NVP-kernel-free worse on the ozone data with 4 and 64 training days.

The neural kriging model also sees the neighbors through their offsets (\cref{app:kernelfree-models}), whereas in the experiments of \citet{cao2026}, its set networks receive the locations of the target and of the neighbors, which allow a nonstationary covariance kernel, and the mean contains a mean function of the location. We therefore fit two variants of the neural kriging model. In the first, `neural kriging (locations)', the element of neighbor $j$ in the set networks is $(u(s_j),u(s_i))$ instead of its offset, distance, and log distance, where $u$ scales every coordinate to $[0,1]$ with the minimum and the maximum over the training locations, as in \citet{cao2026}. The second, `neural kriging (locations, mean function)', further replaces the intercept by a mean function $\mu$ of the location, so that its mean is $M_i=\mu(s_i)+\sum_{j\in N(i)}w_j\{y_j-\mu(s_j)\}$, where $\mu$ is a network of $u(s)$ with two hidden layers of width 32 that is estimated jointly with the other networks. \Cref{tab:nk-inputs} reports the paired differences of the two variants minus the neural kriging model, fitted on the same data sets and splits with the settings of \cref{sec:exp-main,sec:exp-real}.

\begin{table}[ht!]
\centering\scriptsize
\caption{Absolute locations instead of the offsets as inputs of the networks of the neural kriging baseline ($m=20$; simulated processes: $n=10{,}000$, 20 data sets, random splits; real-world data: random splits and, for the MODIS data, the cloud mask of \cref{sec:exp-real}): paired difference $\Delta$ of the log score of neural kriging (locations) and neural kriging (locations, mean function) minus neural kriging ($\pm2$ standard errors). Longer training: at most 1{,}600 epochs with early stopping after 160 epochs without improvement.}
\label{tab:nk-inputs}
\adjustbox{max width=\linewidth}{\input{tables/nk_inputs.tex}}
\end{table}

The locations instead of the offsets make neural kriging clearly worse on most simulated processes and real-world data sets, also with the mean function and, on the simulated processes, with longer training. The exception is the North American rainfall data, presumably because the dependence of rainfall differs between regions of the continent, which the locations allow the networks to represent. On these data, neural kriging (locations) remains clearly worse than NVP-mixture (\cref{tab:real-main,tab:nk-inputs}). Intuitively, with the locations instead of the offsets, the networks have to learn the rule that applies to the same configuration of neighbors at every location from a single realization.

\FloatBarrier
\subsection{Initialization of the networks}
\label{app:init}

The initial weights of the output layers of all networks are drawn from the uniform distribution on $[-cH^{-1/2},cH^{-1/2}]$ with $c=0.01$ (\cref{app:networks}). To check this choice, we fit NVP-mixture and NVP-kernel-free with $c\in\{0,0.1,1\}$, where $c=1$ gives the weights of the default initialization of \texttt{PyTorch}, and with $c=0.01$ and three further random initializations of all weights, while the data, the split, the order of the training locations, and the mini-batches remain unchanged. All other settings are those of \cref{sec:exp-main} (the eight processes of \cref{tab:generators}, 20 data sets, random and blocked splits). \Cref{tab:init} reports the results.

\begin{table}[ht!]
\centering\scriptsize
\caption{Initialization of the networks ($n=10{,}000$, $m=20$, 20 simulated data sets): log score (LS) with the scale $c=0.01$ of the initial weights of the output layers, paired difference $\Delta_c$ with scale $c\in\{0,0.1,1\}$ minus $c=0.01$ ($\pm2$ standard errors), and standard deviation (SD) of the log score over four random initializations with $c=0.01$, averaged over the data sets ($\pm2$ standard errors).}
\label{tab:init}
\adjustbox{max width=\linewidth}{\input{tables/init.tex}}
\end{table}

With $c=0$, the components of the normal mixtures of the NVP-mixture and NVP-kernel-free models start identical and remain identical (\cref{app:networks}), which makes both models worse on most processes. With $c=0.1$ and $c=1$, they change little.

Over the four initializations with $c=0.01$, the log score of NVP-kernel-free varies somewhat more than that of NVP-mixture, since its training occasionally ends in a worse solution, which the validation log score also shows. Choosing $c$ per fit by the validation log score improves NVP-kernel-free slightly, but choosing the best of four initializations with $c=0.01$, which needs the same number of training runs, improves it about as much, so that the gain comes almost entirely from choosing among several training runs. For NVP-mixture, both choices change the log score by at most $0.001$ on average. We therefore use $c=0.01$ and one initialization.

\FloatBarrier
\subsection{Training rounds of the learned input scales}
\label{app:scalerounds}

\Cref{tab:scalerounds} compares the three training rounds of the learned input scales of the NVP-kernel-free model (R3; \cref{sec:estimation,app:kernelfree-models}) with NVP-kernel-free without learned scales (R0), with one, two, and five rounds (R1, R2, and R5), and with one training run in which the neighbors are recomputed after the epochs $1,2,4,8,\ldots$ (P2), as \texttt{GPBoost} recomputes the neighbors of its models with automatic relevance determination in the iterations whose number is a power of two \citep{gyger2026vif}. The data are the Gaussian and the heteroscedastic process of \cref{sec:exp-dim} with $d\in\{2,5,20,100\}$ inputs (5 data sets each) and the six real-world data sets with higher-dimensional inputs of \cref{sec:exp-real} other than Song and Buzz (5 random splits each). All other settings are those of the main experiments. The fit times are measured on GPUs of one type, with one fit per GPU at a time.

With one round, whose conditioning sets are those of the unscaled inputs, NVP-kernel-free improves little on the model without scales, whereas with two or three rounds, it is better for $d\ge20$ and on five of the six real-world data sets. The benefit of the learned scales thus comes mainly from selecting the nearest neighbors in the scaled inputs as conditioning sets, and little from the features of the network, which can weight the neighbors by their offsets also without them. For $d\le5$, all variants are within their standard errors. Two rounds give most of the improvement, and the third round improves further on a few data sets. Five rounds do not improve on three rounds beyond the standard errors and take $1.5$ times as long. The recomputation after the epochs whose number is a power of two takes about half as long as three rounds and is about as good for $d\le20$ and on the six real-world data sets, but worse for $d=100$, with a much larger standard error for the heteroscedastic process. As for the learning rate and the width in \cref{app:hpo}, we also choose the number of rounds per fit by the validation log score, among two to five rounds, for NVP-kernel-free and the neural kriging model on the six real-world data sets with higher-dimensional inputs. This choice improves neither NVP-kernel-free nor the neural kriging model by more than two standard errors (results not tabulated). We therefore use three rounds.

\begin{table}[ht!]
\centering\scriptsize
\setlength{\tabcolsep}{2.5pt}
\caption{Training rounds of the learned input scales of NVP-kernel-free: log score (mean $\pm2$ standard errors over 5 simulated data sets with $n=10{,}000$ or 5 random splits) without learned scales (R0), with one, two, three (default), and five rounds (R1, R2, R3, R5), and with the neighbors recomputed after the epochs $1,2,4,8,\ldots$ (P2). Top: the Gaussian and the heteroscedastic process of \cref{sec:exp-dim} with $d$ inputs; middle: the real-world data sets with higher-dimensional inputs; bottom: the median fit time relative to R3, averaged over the rows, and the mean correlation of the learned with the true log relevances for the simulated data sets with $d>2$.}
\label{tab:scalerounds}
\adjustbox{max width=\linewidth}{\input{tables/scale_rounds.tex}}
\end{table}

\FloatBarrier
\subsection{Learning rate and width chosen on validation data}
\label{app:hpo}

All neural models are trained with the learning rate $3\cdot10^{-3}$ and networks with hidden layers of width 32 (\cref{sec:estimation,app:density}). To check whether a choice of the learning rate and the width per fit improves the models, we fit NVP-mixture, NVP-mixture-T, NVP-kernel-free, and the neural kriging model with the learning rates $10^{-3}$ and $3\cdot10^{-3}$ and the widths 32 and 64 of all hidden layers, and we choose for every data set and split the configuration with the best validation log score (for Jura and SIC97, the cross-validated log score of \cref{app:realdata}). Since the choice selects the best of four training runs with random initializations, it can improve the test log score even if the four configurations are equally good on average. We therefore also fit the default configuration with three further random initializations of all weights, as in \cref{app:init}, and choose the best of these four runs by the validation log score. The data are the eight processes of \cref{tab:generators} ($n=10{,}000$, $m=20$, 20 data sets, random and blocked splits) and the eight spatial and six of the higher-dimensional real-world data sets of \cref{sec:exp-real} (all but Song and Buzz) with their splits. All other settings are those of the main experiments. On the real-world data, the smoothness is chosen by the validation log score (\cref{sec:exp-real}) for every configuration and initialization.

\Cref{tab:hpo} summarizes the paired differences of the test log score $\Delta_{\mathrm{val}}$, per-fit choice minus default configuration, and $\Delta_{\mathrm R}$, best of the four initializations of the default minus default. On the real-world data, the standard error of their mean over the 25 combinations of data set and split is $(\sum_k\mathrm{SE}_k^2)^{1/2}/25$, with the standard errors $\mathrm{SE}_k$ of the combinations. The residual NVP models are insensitive to the learning rate and the width, with mean and median differences of at most $0.007$ in absolute value, except the mean $\Delta_{\mathrm{val}}$ of NVP-mixture on the real-world data ($-0.012$), which comes from a single blocked split of the small SIC97 data. On the simulated data, NVP-kernel-free gains the most, but the best of four initializations of the default gains as much, so that this gain comes from the selection among several training runs and not from the learning rate or the width. On the real-world data, the mean differences $\Delta_{\mathrm{val}}$ of all models are within two standard errors of zero. For the neural kriging model, the differences on the real-world data are dominated by single fits with very poor test log scores, in both directions. We therefore use the learning rate $3\cdot10^{-3}$ and the width 32 for all models.

\begin{table}[ht!]
\centering\scriptsize
\caption{Learning rate and width chosen per fit on validation data: paired difference of the test log score $\Delta_{\mathrm{val}}$, the configuration with the best validation log score among the learning rates $10^{-3}$ and $3\cdot10^{-3}$ and the widths 32 and 64 minus the default ($3\cdot10^{-3}$, width 32), and $\Delta_{\mathrm R}$, the best of four initializations of the default by the validation log score minus the default ($\pm2$ standard errors). Simulated data: pooled over the eight processes, both types of splits, and 20 data sets. Real-world data: mean and median over the 25 combinations of data set and split. Last column: share of the fits on the simulated and the real-world data for which the default configuration is chosen.}
\label{tab:hpo}
\adjustbox{max width=\linewidth}{\input{tables/hpo_summary.tex}}
\end{table}

\FloatBarrier
\subsection{Single and double precision}
\label{app:precision}

All neural models and their base models use double precision (\cref{app:density}). To check how much this matters, we also fit NVP-mixture, NVP-mixture-T, and NVP-kernel-free in single precision. The base model is first fitted alone in double precision, as in the main experiments, and the networks, the joint estimation of the base model with them, the validation, and the prediction are then in single precision. The data are those of \cref{sec:exp-main} (the eight processes of \cref{tab:generators}, 20 data sets, random and blocked splits) and the real-world data sets of \cref{sec:exp-real} except Song and Buzz, with their splits, on which the smoothness is chosen in each precision.

\Cref{tab:precision} reports the paired differences of the test log score, single minus double precision. On the simulated data, the two precisions give virtually the same results. On the spatial real-world data, NVP-mixture and NVP-mixture-T differ by more than $0.1$ in 10\% of their fits and NVP-kernel-free in 20\%, in both directions, with medians of about zero. Note that a new random initialization changes the results of NVP-mixture, NVP-mixture-T, and NVP-kernel-free on the spatial real-world data more than single precision does. For the four initializations of the default configuration in \cref{app:hpo}, which are in double precision, the test log scores of two initializations differ by more than $0.1$ in 17\% (NVP-mixture), 20\% (NVP-mixture-T), and 40\% (NVP-kernel-free) of the pairs on the same data sets and splits. On the higher-dimensional data sets, the mean differences between the two precisions are at most $0.007$ in absolute value.

On the GPU of \cref{app:cost}, single precision makes the training epochs of NVP-kernel-free about 3.4 and 4.5 times as fast for $n=10^5$ and $n=10^6$, and those of NVP-mixture about 1.8 and 2.8 times as fast.

\begin{table}[ht!]
\centering\scriptsize
\caption{Single and double precision: paired difference of the test log score, single minus double precision, per group of data sets: mean $\pm2$ standard errors over the paired fits, median, and the number of fits that differ by more than $0.1$, out of the number of paired fits. Simulated data: the eight processes of \cref{tab:generators} (20 data sets, $n=10{,}000$, $m=20$); real-world data: the data sets of \cref{tab:real-ls} except Song and Buzz, with their splits. NVP-kernel-free is not fitted in single precision on the MODIS data.}
\label{tab:precision}
\adjustbox{max width=\linewidth}{\input{tables/precision.tex}}
\end{table}